\documentclass[aps,pre,reprint,superscriptaddress]{revtex4-2}
\usepackage{graphicx}%
\usepackage{dcolumn}%
\usepackage{bm}%
\usepackage{amsmath}
\usepackage{color}
\usepackage{hyperref}
\usepackage{xurl}%
\hypersetup{%
  breaklinks = {true},
  citecolor = {blue},
  colorlinks = {true},
  linkcolor = {red},
}
\graphicspath{{figures/}}

\newcommand{\mbf}{\mathbf}
\newcommand{\Eqref}[1]{Eq.~\eqref{#1}}
\newcommand{\Fref}[1]{Fig.~\ref{#1}}
\newcommand{\Sref}[1]{Sec.~\ref{#1}}
\newcommand{\kstr}[1]{\nolinkurl{#1}}%

\newcommand{\Dc}{\ensuremath{\Delta_{\rm c}}}
\newcommand{\Fc}{\ensuremath{F_{\rm c}}}
\newcommand{\dz}{\ensuremath{\delta_0}}

\begin{document}

\title{KiriSMILES: a line notation and open platform for kirigami design, simulation, and AI agents}

\author{Paul~Z.~Hanakata}
\affiliation{Independent Researcher, Boston, Massachusetts, USA}

\date{\today}

\begin{abstract}
  Kirigami metamaterials, thin sheets architected with patterns of
  cuts, display a wide range of mechanical properties and have found
  many applications. Their designs, however, are typically shared as
  figures, design-specific parameters, or cut files, which makes them hard to compare, reuse, or collect
  into data sets. Motivated by the role of line notations such as
  SMILES in chemistry, we introduce KiriSMILES (kirigami simplified metamaterial-input
  line-entry system), a framework that encodes a kirigami cut pattern
  as a short string and computes its mechanical
  response from that string. In analogy with a crystal described by a
  Bravais lattice and a basis, a string describes a pattern as a motif
  of cuts repeated on a lattice, or as pieces combined by symmetry
  operations; every string maps to a well-defined finite pattern that
  can be checked for validity and assigned a canonical identity. We
  also introduce an open, end-to-end platform that writes and checks
  strings, generates figures and meshes, runs finite element
  simulations with FEniCSx through a job scheduler, exports designs to
  physics engines such as MuJoCo, and exposes these
  tools to AI agents through the Model Context Protocol (MCP). To
  demonstrate the framework, we encode 20 representative published
  designs, from single slits to hierarchical cuts, kirigami skins,
  multistable metamaterials, and kirigami shells, as strings, and show
  that their simulated responses are consistent with published
  experiments and simulations. KiriSMILES and its platform give
  researchers and engineers a common language for describing, storing,
  and simulating kirigami designs, and provide a foundation for
  surrogate modeling and inverse design.
\end{abstract}

\maketitle

\section{Introduction}
\label{sec:intro}
Over the last decade, there has been growing interest in architected
materials, whose mechanical response is set by their geometry rather
than by what they are made of~\cite{bertoldi-NatRevMater-2-17066-2017,
  holmes-COCIS-40-118-2019}. Advances in additive manufacturing now
allow such materials to be built with complex
architectures~\cite{lu-Engineering-17-44-2022}, and data-driven methods
are increasingly used to search their large design spaces, from
hierarchical composites~\cite{gu-MaterHoriz-5-939-2018} to spinodoid
metamaterials~\cite{kumar-npjCM-6-73-2020}. Thin sheets are especially
appealing building blocks because they bend far more easily than they
stretch, so that a small change in geometry, or even in
temperature~\cite{yllanes-NatCom-8-1-2017, hanakata-EML-44-101270-2020,
  hanakata-PRL-128-075902-2022}, can change their response completely.
For example, the same polymer film can behave as a stiff plate, a soft
spring, or a mechanism, depending only on how it is shaped and
patterned.

Kirigami, the art of paper cutting, is perhaps the simplest way to
exploit this design freedom. A pattern of cuts allows a flat sheet to
transform, under load, into complex two-dimensional (2D) and
three-dimensional (3D) shapes~\cite{callens-MT-2017, zhang2015rogers,
  choi2019programming, tao2022engineering}. Beyond shape, the cuts give
the sheet properties that the uncut material lacks: extreme
stretchability~\cite{blees2015graphene, shyu-NatMat-14-785-2015,
  isobe2016initial, hanakata-Nanoscale-8-458-2016}, an auxetic
response~\cite{grima2000rotating, cho2014fractal}, out-of-plane
deformations triggered by buckling~\cite{rafsanjani2017buckling,
  moshe-PRL-122-048001-2019, tang2017kirikirigami}, and
multistability~\cite{yang2018multistable}. Because these responses are
encoded in the cut pattern rather than in the material, kirigami has
found applications across length scales. At the nanoscale, these
include graphene springs, hinges, and stretchable
transistors~\cite{blees2015graphene}, and chiral and reconfigurable optical
nanostructures~\cite{liu-SciAdv-4-eaat4436-2018,
  chen-NatCommun-12-1299-2021}; at the micro- and millimeter scales,
3D mesostructures~\cite{zhang2015rogers}, stretchable
electronics~\cite{shyu-NatMat-14-785-2015}, sun-tracking solar
cells~\cite{lamoureux2015solar}, soft
actuators~\cite{dias-sm-48-9087-2017}, robotic
crawlers~\cite{rafsanjani-SR-3-7555-2018}, and
grippers~\cite{yang2021grasping}; and at the scale of buildings, it
has been proposed for adaptive canopies that ventilate urban
spaces~\cite{steinmontalvo-JWEIA-246-105667-2024}.

Exciting though these applications are, our understanding of the
underlying mechanics remains fragmented. Analytical theories exist for
a single cut~\cite{dias-sm-48-9087-2017, sadik2021bistable}, for a
periodic array of identical cuts~\cite{rafsanjani2017buckling,
  isobe2016initial, isobe2019prr}, and for a single
hole~\cite{moshe-PRL-122-048001-2019}, but each is tied to its own
geometry, and a unifying picture across different kinds of cuts has
yet to emerge. Data-driven approaches, in which a neural network serves
as a surrogate model, can in principle bypass the need for such a
theory~\cite{hanakata-PRL-121-255304-2018, hanakata-PRR-2-042006-2020,
  alderete2022ml3d, ma2023activelearning}. In practice, however, each
model has been trained to predict a few targets, such as the
stretchability, on the particular family of cuts chosen for that study,
so that what is learned does not carry over to other designs. Whether a pattern is
designed forward, by proposing a cut pattern and computing or
measuring its response, or inversely, by fixing a target response and
searching for a pattern that achieves it, two ingredients are needed:
a description of the pattern that is exact, compact, and shared, and a
reliable way to compute its response. For kirigami, neither is
standard, and as a result no general framework exists for its inverse
design.

Lessons on what such a framework requires can be drawn from other fields. The
success of AlphaFold in predicting protein
structures~\cite{jumper-Nature-596-583-2021} rested on decades of data
deposited in a single, standardized format in the Protein Data
Bank~\cite{berman-NAR-28-235-2000}. In materials science, the Materials
Project~\cite{jain-APLMater-1-011002-2013} made the computed properties
of known inorganic materials openly available in a common database,
and has become a cornerstone of materials informatics. Open data of
this kind also make fast surrogates of expensive solvers possible: a
foundation model of interatomic forces, trained on a public data set of
moderate size, runs stable molecular dynamics across solids, liquids,
gases, and interfaces, and reaches first-principles accuracy after
fine-tuning on a few additional calculations~\cite{batatia-JCP-163-184110-2025}.
In chemistry,
the same role is played by a common representation: the simplified
molecular-input line-entry system (SMILES)~\cite{weininger1988smiles}
turns every molecule into a short
string, so that molecules can be stored, searched, and fed directly to
machine-learning models. Recurrent neural networks trained on SMILES
strings generate libraries of candidate drug
molecules~\cite{segler-ACSCentSci-4-120-2018}, and variational
autoencoders map the strings to a continuous space in which molecules
can be optimized for a target
property~\cite{gomezbombarelli-ACSCentSci-4-268-2018}. In each case, a
shared representation and open data came first, and the models
followed.

Machine learning is now widely used in mechanics as
well~\cite{guo-MaterHoriz-8-1153-2021, gu-MaterHoriz-5-939-2018,
  kumar-npjCM-6-73-2020, hanakata-PRL-121-255304-2018}, and benchmark data sets such
as Mechanical MNIST have been
established~\cite{lejeune-EML-36-100659-2020}. For three-dimensional
architected materials such as truss and plate lattices, MetaGen pairs
a domain-specific language for the designs with a database of more
than 150\,000 of them and their simulated elastic
properties~\cite{makatura2025metagen}. No comparable effort exists
for kirigami. Published designs are described by figures and
prose, each study uses its own parametrization, and results can rarely
be compared or reused. An open repository of kirigami designs and their
responses would supply the training data that such methods need:
surrogate models that predict the response of a design without
simulating it~\cite{hanakata-PRL-121-255304-2018, gu-MaterHoriz-5-939-2018,
  kumar-npjCM-6-73-2020, hanakata-PRR-2-042006-2020,
  forte-AFM-32-2111610-2022}, physics-informed neural networks that accelerate or replace
the finite element solve~\cite{raissi-JCP-378-686-2019}, and inverse
design, which searches the space of designs with these models.

Here, we develop a framework that unifies the description and the
simulation of kirigami patterns, with the goal that it can serve as a
common standard for the community, whether for data-driven approaches,
for developing analytical theories, or simply for applications.
Because a design written in this framework can be checked for validity
at once and simulated with open software, the framework also makes
kirigami a test bed in which designs proposed by people, by
optimization algorithms, or by AI agents are verified automatically, by
the same checks and the same engine.

Our contributions are as follows.
\begin{enumerate}
\item A line notation, in which a cut pattern is written as a short
  string with a canonical identity and a validity check.
\item A corpus of 20 published designs written in that notation.
\item An open simulation engine that takes a string and returns the
  deformation of the sheet and the force on it.
\item A platform that joins the notation and the engine with a job
  queue and a store of results indexed by the identity of each design,
  and that people and AI agents use through the same operations.
\item An export of any design to the MuJoCo physics engine used in
  robotics, with a quantitative comparison of its sheet model against
  our FEniCSx engine.
\end{enumerate}
In Sec.~\ref{sec:notation} we
introduce the notation, which we call KiriSMILES, the kirigami
simplified metamaterial-input line-entry system, named after the SMILES
notation for molecules~\cite{weininger1988smiles}. We describe its
grammar, a canonical form that gives every design an identity, and the
validity checks that rule out patterns that cannot be cut or clamped,
such as crossing cuts or pieces that fall out of the sheet. In
Sec.~\ref{sec:corpus} we test the notation against the literature by
writing 20 representative designs, from single slits to hierarchical
rotating squares, whose kinematics we check against the original
work. In
Sec.~\ref{sec:model} we describe the simulation engine, which solves
the F\"oppl--von K\'arm\'an plate and Kirchhoff--Love shell equations
with the finite element method under clamped, roller, biaxial, and
in-plane loading. Together with a job queue and a store of results
indexed by the identity of each design, the notation and the engine
form a platform that people and AI agents use through the same
operations, from writing and checking a design to running simulations
and retrieving their results (\Sref{sec:model-server}). The present
version is designed to run locally on a researcher's own computer, and
its scheduler can be extended to launch many jobs on a high-performance
computing cluster; we also discuss what a shared service for the
community would require. We then validate the engine against known results,
in order of increasing complexity: a sheet with a single cut
(Sec.~\ref{sec:single-cut}), the lift, pitch, roll, and yaw actuators
of Ref.~\cite{dias-sm-48-9087-2017} (Sec.~\ref{sec:actuators}), the
rotating-squares pattern~\cite{grima2000rotating, cho2014fractal}
(Sec.~\ref{sec:rotating-squares}), the multistable star pattern of
Ref.~\cite{yang2023transformable} (Sec.~\ref{sec:star}), and a
kirigami shell rolled from a triangular pattern~\cite{rafsanjani2019popups}
(Sec.~\ref{sec:shell}). Finally, we export a design to
MuJoCo~\cite{todorov2012mujoco}, a simulator widely used for robot
learning, and compare its sheet with that of our FEniCSx engine
(Sec.~\ref{sec:mujoco}).

For a single cut, we recover the critical force of
Ref.~\cite{dias-sm-48-9087-2017} and its post-buckling scaling,
$(\dz/b)^2=\beta_1(\Delta-\Dc)/W$, where $\dz$ is the largest
deflection, $b$ the length of the cut, $W$ the width of the sheet,
$\Delta$ the applied displacement, and $\Dc$ its value at the buckling
threshold. We show that the prefactor $\beta_1$ at the onset of
buckling follows from a weakly nonlinear analysis that needs only
linear solves, and that the nonlinear simulations approach it for
every cut length, thickness, and sheet length that we simulated. For a sheet
with the proportions used in Ref.~\cite{dias-sm-48-9087-2017}
($L/W=1.82$, with $L$ the length of the sheet), we find that the
prefactor at the onset is 0.70 for all cut lengths from $b/W=0.3$ to
0.8. In the plate model, the thickness enters only as a scale, so
that results for different thicknesses collapse by construction, and
the critical force becomes independent of the sheet length for
$L/W\gtrsim2$, as the scaling argument assumes. For the multi-cut actuators, we find that changing a
single number in the string, the length of a cut, switches a pitch
cell from lifting to rotating, and that a pitch cell and a roll cell
placed in series deploy in sequence, the roll cell first. For rotating squares, where the sheet
can open either by in-plane rotation of its panels or by buckling out
of plane, narrower hinges bring the in-plane response closer to the
ideal mechanism of rigid squares, and the competition with buckling is
set by the ratio of the sheet thickness to the hinge width: a sheet
about as thick as its hinges rotates its panels in plane before it
buckles, while thinner sheets tilt them out of plane from the start.
For the star pattern, simulated with a neo-Hookean membrane as in the
original work, the triangles turn by nearly the same angle for every
hinge width, while narrower hinges lower the force more. For the
kirigami shell, for which we extend the shell model to a cylinder that
carries the prestress of rolling, clamped shells shorter than the
experimental one show the peak, drop, and plateau of the stress seen in
the experiment, with pop-ups that start at one end and spread along
the shell. In MuJoCo, an uncut sheet stretches exactly as in our
FEniCSx engine, but its bending model lacks the Poisson coupling of a Kirchhoff
plate, which makes the sheet up to twice too stiff in twisting; on the
alternating pattern of slits, MuJoCo reproduces the buckling strain and
the pattern of tilted flaps, while its force after buckling is about
25\% higher.

We conclude in Sec.~\ref{sec:conclusions} by discussing the limitations
of the current engine and notation, and the prospects for using the
framework for data-driven inverse design. Convergence tests, a
comparison between the two plate models, further analysis of the single
cut, the full grammar, the import and export of designs and meshes,
the MuJoCo model and its comparison on an uncut sheet, and the
software are given in the Appendices.

\section{KiriSMILES notation}
\label{sec:notation}
In this section we introduce the notation in which every design of
this work is written. Because its central idea, a motif of cuts
repeated on a lattice, is borrowed from the way crystals are
described, we begin with this analogy and then build the notation step
by step.

\subsection{Lattice description of cut patterns}
\label{sec:notation-lattice}
In solid state physics, the positions of the atoms in a crystal are
described compactly by a Bravais lattice and a
basis~\cite{ashcroft-mermin-1976}. In two dimensions, a Bravais
lattice is the set of points
\begin{equation}
  \mbf{R}=n_1\mbf{a}_1+n_2\mbf{a}_2,
  \label{eq:bravais}
\end{equation}
where $n_1$ and $n_2$ are integers and the primitive vectors
$\mbf{a}_1$ and $\mbf{a}_2$ span the plane. The basis lists the atoms
attached to each lattice point and their positions relative to it. A
crystal of $10^{23}$ atoms is thus specified by two vectors and a
short list, rather than by $10^{23}$ coordinates. In two dimensions
there are only five distinct Bravais lattices: oblique, rectangular,
centered rectangular, square, and hexagonal.
Real crystals depart from this ideal through defects, vacancies, and
edges, but these are naturally described relative to the underlying
lattice.

A similar picture applies to kirigami. A cut, or a hole, is the
\emph{absence} of material, and one can think of the elements removed
from a sheet as occupying ``sites,'' in the same way that atoms occupy
the sites of a crystal. Indeed, this is how kirigami has been
parametrized in data-driven studies, where the sheet is partitioned
into a grid of sites and each site is either cut (0) or not cut
(1)~\cite{hanakata-PRL-121-255304-2018, hanakata-PRR-2-042006-2020}. A
pattern is then a binary vector with one entry per site, much like a
black-and-white image with one pixel per site, which can be fed
directly to a convolutional neural
network~\cite{hanakata-PRL-121-255304-2018}. Such a representation
works well for a coarse grid; a $3\times5$ grid of allowed cuts in a
graphene sheet, for example, has only $2^{15}$ configurations, which
can be enumerated~\cite{hanakata-PRL-121-255304-2018}. It becomes
prohibitive, and in fact unnecessary, as the number of sites (pixels)
grows. Resolving the cuts of a $120\times60$~mm sheet to 0.1~mm already
requires $7.2\times10^5$ pixels, and the number of binary
configurations grows as $2^N$ with the number of pixels $N$. Yet
almost all of these pixels are uncut, and the information they carry
is highly redundant: a straight slit that occupies hundreds of pixels
is fully specified by its direction, its length, and the position of
its center. Moreover, a pixel grid ties the smallest feature to the
pixel size, so that cuts of zero width, or cuts at arbitrary positions
and angles, can only be approximated.

A better way to represent a cut is therefore as a geometric object
with a few attributes, placed at a position in the sheet, in the same
way that an atom is specified by its element and position rather than
by the occupation of every point of space. Most kirigami metamaterials
then allow a further reduction: a single motif of cuts, the analog of
the basis, is repeated on a lattice~\cite{shyu-NatMat-14-785-2015,
  rafsanjani2017buckling, cho2014fractal}, and much of their response
comes from that repetition. A pattern of hundreds of cuts is then
specified by a lattice and a motif of a few cuts.

The analogy extends to the mechanics, where holes behave like charges
in electrostatics. In two-dimensional elastic solids, an applied
stress polarizes circular holes and inclusions into elastic
multipoles, which interact with one another and, near a boundary,
with their images~\cite{sarkar-PRE-103-053003-2021,
  sarkar-PRE-103-053004-2021}; beyond this linear response, a
nonlinear theory of geometric charges describes porous metamaterials
up to and past the onset of their
instability~\cite{barsinai-PNAS-117-10195-2020}. In thin sheets,
which can also bend out of plane, a hole buckles to relieve stress,
which is described by strain-dependent image charges, and the
interactions between such charges have been proposed as a design
principle for kirigami~\cite{moshe-PRL-122-048001-2019}. The same
picture emerges from data: for graphene kirigami with cuts on a grid
of sites, a model linear in its coefficients, with single-site terms
and pairwise couplings between the cut variables, as for interacting
spins, predicts the yield stress obtained from molecular dynamics
with a coefficient of determination of
0.93~\cite{hanakata-PRL-121-255304-2018}. In all of these pictures a
cut or hole is a localized object with a position and a few
attributes, like an atom on a lattice site.

If cuts can be placed on sites like atoms, then a cut pattern can be
written down the way chemists write down molecules. SMILES encodes a
molecule as a
short string of atoms and bonds, from which the structure is
regenerated by software~\cite{weininger1988smiles}; ethanol, for
example, is written \texttt{CCO}. Extensions such as
BigSMILES~\cite{lin-ACSCentSci-5-1523-2019} and
SELFIES~\cite{krenn-MLST-1-045024-2020}, together with identifiers
such as the InChIKey~\cite{heller-JCheminf-7-23-2015}, have made
these strings the common currency of chemical databases and
machine-learning models. We borrow this idea, a short line of text
that fully specifies the object, for kirigami, and call the result
KiriSMILES, the kirigami simplified metamaterial-input line-entry
system (\emph{kiri} is Japanese for ``cut''). The name
acknowledges the inspiration, but KiriSMILES is not an extension of
SMILES: its syntax, the objects it describes, and the rules that make
a string valid are its own. The classic alternating pattern, for
example, is \kstr{P5x45S1/2O0[V42@0,0]N18E3}: a 42~mm slit repeated on
a staggered lattice with a $5\times45$~mm cell. The ideas we borrow
from chemistry, and what they become for kirigami, are summarized in
Table~\ref{tab:chemistry}.

\begin{table*}
\caption{Ideas borrowed from chemical line notations and their
  counterparts in KiriSMILES. Only the ideas carry over, while the
  syntax and the objects described are different.}
\label{tab:chemistry}
\begin{ruledtabular}
\begin{tabular}{ll}
Chemistry & KiriSMILES \\
\hline
atoms and bonds & pieces: slits, cuts, cracks, holes, solids \\
branches in parentheses & groups in parentheses, with symmetry operations \\
conditions (solvent, temperature) & context (sheet size, thickness, material) \\
canonical SMILES, InChIKey & canonical string, geometry key \\
SELFIES (every string valid) & repair map for lattices (future work) \\
\end{tabular}
\end{ruledtabular}
\end{table*}

\subsection{Design principles}
\label{sec:notation-principles}
Existing descriptions of kirigami designs each serve a different
purpose. A figure shows what a pattern looks like, but not its exact
dimensions. Family parameters, such as the slit length, gap, and
spacing of the alternating pattern, place a design within one family
but are meaningless outside of it. A cut file (SVG or DXF) specifies
exactly what to cut, but does so with hundreds of unrelated
coordinates, which hide the fact that the pattern is a single slit
repeated on a lattice; two files can thus describe the same pattern
without anyone noticing. A generator function in code reproduces a
family, but only for whoever has that code. Our own reproduction of
Ref.~\cite{dias-sm-48-9087-2017} illustrates the problem on a small
scale. Before KiriSMILES, its eight configurations required eight
generator functions, each with its own parameters, e.g., the slit
length $b$, gap $g$, spacing $d$ and number of rows for the alternating
pattern, or the panel size $a$, hinge parameter $t$ and number of panels
for rotating squares. The same letter even changed meaning between
them: $b$ is a slit length in three of the functions and the semi-axis
of an ellipse in the yaw cell. None of these descriptions is at the
same time short, exact, readable by people, parsable by software, and
independent of a particular design family.

A line notation for kirigami must also differ from SMILES in essential
ways. A molecule is a graph: its atoms come from a finite set of
elements, its bonds follow valence rules, and its identity does not
depend on where it sits in space. A cut pattern is a geometric object:
its pieces have continuous lengths and positions, its identity depends
on where the cuts sit relative to the clamped ends and free edges, and
whether it is valid is a question of geometry (do cuts cross, does a
piece fall out) rather than of chemistry. Symmetry operations and
lattices, which are central to kirigami metamaterials, have no
counterpart in SMILES.

We therefore designed KiriSMILES around the following principles.
\begin{itemize}
\item \emph{Geometry only.} The string describes what is cut, not
  how the sheet behaves or what it is made of. Sheet size, thickness,
  material, and loading are context, kept out of the string as
  reaction conditions are kept out of a chemical formula.
\item \emph{Composable.} A group of pieces with its symmetry
  operations can stand wherever a single piece can, so that larger
  patterns are built by nesting smaller ones.
\item \emph{Written the way designers think.} Symmetry operations,
  lattices, and coordinates measured from the edges let a string say
  ``this cut, mirrored'' or ``3~mm below the top edge,'' rather than
  listing where every copy ends up.
\item \emph{Exact meaning, validity checked separately.} Every string
  that parses describes one definite pattern; whether that pattern can
  be cut and clamped is a separate check.
\item \emph{One identity per design.} However a design is written, it
  has a single identity, so that equal designs can be found and
  counted.
\end{itemize}

We emphasize that the main benefit of a string is not a smaller file.
For a design without symmetry or repetition, the free-form string is
essentially a list of cut coordinates, comparable in size to the same
coordinates in a vector file. What the string adds is structure. A cut
file is a collection of unrelated line segments, and nothing in it
records that a pattern is one slit repeated on a lattice, that one half
is the mirror image of the other, or that two files describe the same
design. The string records exactly this information, which in turn
makes several other properties possible: a canonical identity, so that
a database can recognize a design that has already been simulated; a
parametrized design space, in which changing a single number, say the
hinge width of rotating squares, moves along a family of designs, as
needed for optimization and data-driven search; a validity check
before fabrication or simulation; a form that people can read, edit,
and compare; and a sequence that machine-learning models developed for
molecular strings can take as input. A substantial reduction in size
does follow when a design is regular, since a lattice of hundreds of
cuts can be written in a few tens of characters, comparable to the
SMILES strings of small drug-like molecules.

\subsection{Overview of the notation}
\label{sec:notation-tour}
Before building the notation piece by piece, we list in
Table~\ref{tab:tour} a few strings and how they read. A string takes
one of two forms. The \emph{free form} places pieces (slits, polyline
cuts, cracks, holes, and solids) directly in the sheet and can copy
them with symmetry operations, whereas the \emph{lattice form}, which
starts with \texttt{P}, repeats a motif of pieces on a lattice. We
first introduce the free form
(Secs.~\ref{sec:notation-sheet}--\ref{sec:notation-pitch}) and then
the lattice form (\Sref{sec:notation-lattice-form}).

\begin{table*}
\caption{A first look at KiriSMILES. Each string is read in words on
  the right. Lengths are in mm, and the sheet is pulled along $x$.}
\label{tab:tour}
\begin{ruledtabular}
\begin{tabular}{ll}
String & Reads as \\
\hline
\kstr{V80@0,0} & one 80~mm slit across the pull, at the center of the sheet \\
\kstr{(V40@6,0){mx}} & a 40~mm slit at $x=6$, plus its mirror image at $x=-6$ \\
\kstr{(C(8,4;24,4;24,14)){mx}{my}} & an L-shaped cut, mirrored left--right, then top--bottom: four cuts \\
\kstr{(V20@0,0){t10x5}} & five 20~mm slits, 10~mm apart, centered \\
\kstr{R30:24@0,0} & a 24~mm slit at $30^\circ$ to the pull \\
\kstr{K15@25;K15@-25t} & 15~mm cracks from the bottom edge at $x=25$ and from the top edge at $x=-25$ \\
\kstr{C(-20,-8;-20,8;20,8;20,-8)k1.5} & a U-shaped cut, removed as a 1.5~mm wide slot \\
\kstr{P5x45S1/2O0[V42@0,0]N18E3} & a 42~mm slit on a staggered $5\times45$~mm lattice, 18 columns \\
\end{tabular}
\end{ruledtabular}
\end{table*}

\subsection{Sheet and coordinate system}
\label{sec:notation-sheet}
\begin{figure}
\includegraphics[width=8.6cm]{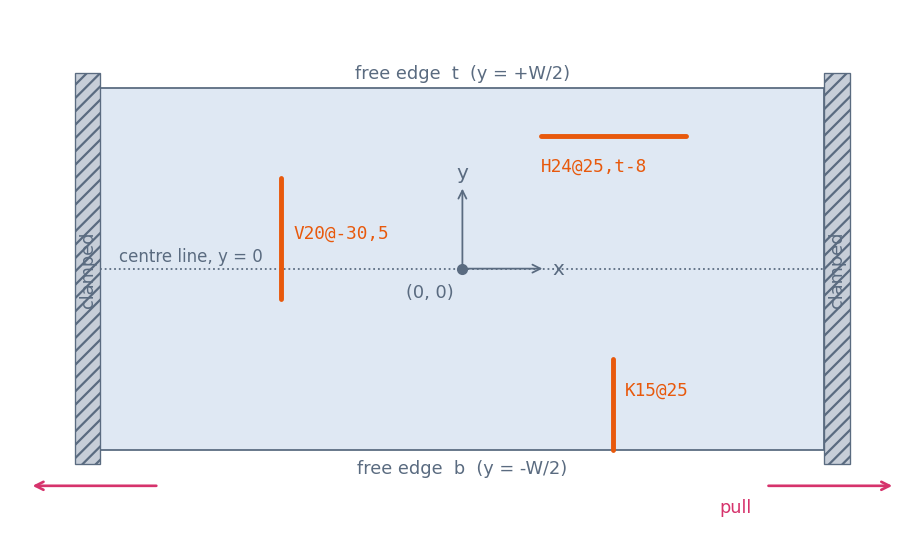}
\caption{Coordinates of the free form on a $120\times60$~mm sheet.
  The ends (hatched) are clamped and pulled apart along $x$; the top
  ($t$) and bottom ($b$) edges are free. Positions are measured from
  the center of the sheet, and $y$ may also be measured from a free
  edge: \kstr{H24@25,t-8} is a slit along the pull 8~mm below the top
  edge. \kstr{V20@-30,5} is a slit across the pull, and \kstr{K15@25}
  a crack 15~mm long that runs in from the bottom edge.}
\label{fig:coordinates}
\end{figure}

Throughout this paper, the sheet has size $L\times W$, is clamped at
$x=0$ and $x=L$, and is pulled along $x$, while the edges at $y=0$ and
$y=W$ are free (\Fref{fig:coordinates}). Lengths in a string carry no
unit; as discussed below, the unit is set by the context, and in this
paper it is the millimeter. In the free form, $x$ is measured from the
middle of the sheet and $y$ from its center line, so that the point
\texttt{0,0} is the center of the sheet and remains the center when the
sheet size changes. The $y$ coordinate can also be measured from a free
edge: \texttt{b+2.9} is 2.9~mm above the bottom edge, \texttt{t-3.5} is
3.5~mm below the top edge, and \texttt{b} and \texttt{t} denote the
edges themselves. A feature written in this way stays on its edge when
$W$ changes. Similar to the conditions of a chemical reaction, the
sheet size, thickness, material, and loading are context and are not
part of the string, so that the same string can be cut into sheets of
different sizes and materials; the same holds for the unit of length.
Spaces are ignored, so that a long string can be broken up for
readability.

Note that KiriSMILES is not tied to a particular length scale.
Kirigami has been made from graphene sheets about ten micrometers
across~\cite{blees2015graphene} up to canopies proposed for city
streets~\cite{steinmontalvo-JWEIA-246-105667-2024}, and since a string
describes only the geometry of the cuts, the same string can stand for
any of these once a unit of length is given. The unit is therefore
part of the context, like the size and material of the sheet. The
designs in this paper are centimeter-scale sheets of paper, polymer,
and similar materials, and all of their strings are written in
millimeters, so that a string can be cut directly, for example by a
laser cutter. Within continuum mechanics, the mechanics of thin sheets
depends on ratios of lengths rather than on the lengths themselves;
the scaling laws of \Sref{sec:single-cut}, for instance, involve
$h^2/b$ and $\Delta/W$, where $h$ is the thickness of the sheet. A
string can therefore be expressed equally well in dimensionless form,
by dividing every length by a reference length. Natural choices are
the smallest distance between cuts, such as the width of a hinge or
ligament, or, for a mesh-based description, the spacing between the
nodes of the finite element mesh, with the sheet dimensions $L$ and $W$
measured in the same unit. Rescaling is straightforward because the
numbers in a string are of only three kinds: lengths, which scale;
angles and counts (e.g., the number of columns or copies), which do
not; and fractions of a lattice cell, which are already dimensionless.
What does depend on the scale is the model of the sheet. The
simulation engine of \Sref{sec:model-equations} treats the sheet as a
continuum plate or shell, as is appropriate for the designs considered
here, whereas at the nanoscale an atomistic description may be
required, even though the string describing the cuts remains the
same.

\subsection{Construction of a string}
\label{sec:notation-free}
\begin{figure*}
\includegraphics[width=17.8cm]{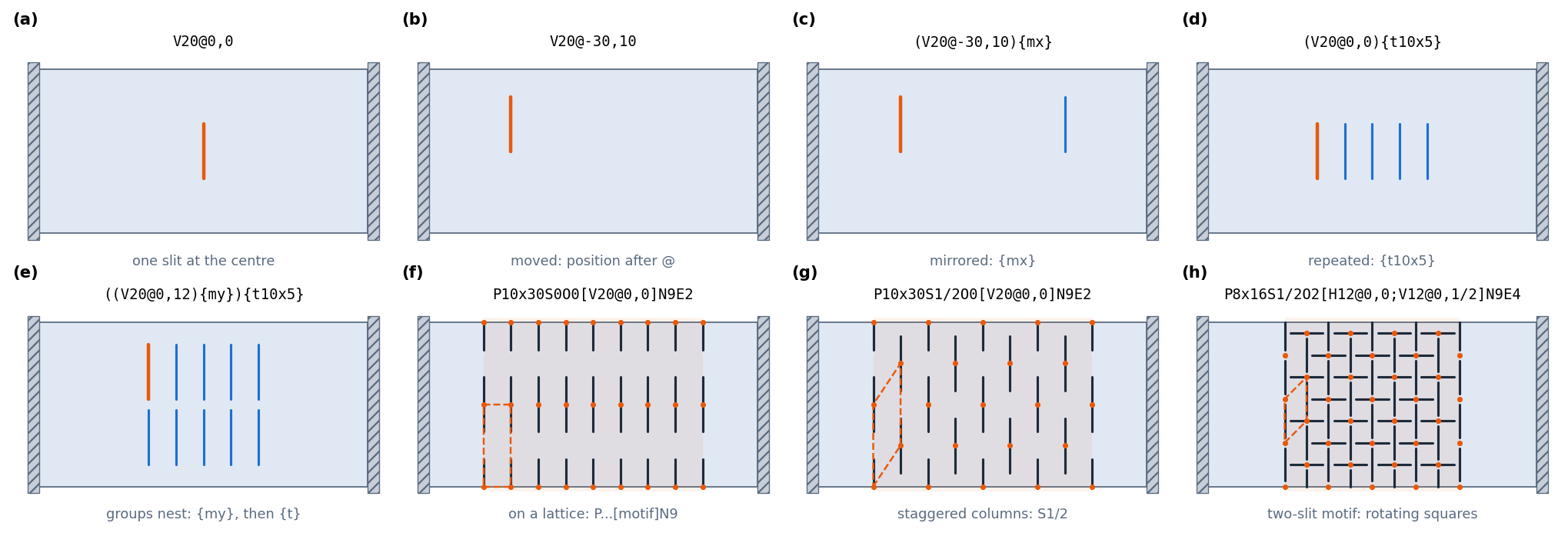}
\caption{Building a KiriSMILES string step by step on a
  $120\times60$~mm sheet. Each panel is drawn by the parser from the
  string above it; the hatched bars are the clamped ends, and the
  sheet is pulled along $x$. In (a)--(e), the piece that is written is
  shown in orange and the copies generated by an operation in blue.
  (a)~A single 20~mm slit at the center. (b)~The same slit translated.
  (c)~A mirror operation \texttt{\{mx\}} adds its image. (d)~Repetition
  \texttt{\{t10x5\}} makes five copies 10~mm apart. (e)~Operations nest:
  a mirror \texttt{\{my\}}, then repetition. (f)--(h)~Lattice form.
  Orange dots are lattice points, the dashed parallelogram is one cell
  spanned by $\mbf{a}_1$ and $\mbf{a}_2$, and the shaded region is the
  band of columns. (f)~A rectangular lattice ($s=0$) with a one-slit
  motif. (g)~Staggered columns ($s=1/2$), a centered rectangular
  lattice. (h)~A two-slit motif, horizontal and vertical slits on the
  two sublattices, gives rotating squares.}
\label{fig:buildup}
\end{figure*}

We now build the notation step by step, starting from a single cut
and adding one ingredient at a time (\Fref{fig:buildup}).

\emph{A single cut.} The simplest pattern is one straight slit. It is
written by a letter for its direction, its length, and, after
\texttt{@}, the position of its center. The string \kstr{V20@0,0} is a
20~mm slit across the pull (\texttt{V}, along $y$) at the center of
the sheet [\Fref{fig:buildup}(a)].

\emph{Translation.} Moving the cut changes only its position:
\kstr{V20@-30,10} is the same slit, 30~mm to the left of and 10~mm
above the center [\Fref{fig:buildup}(b)].

\emph{Symmetry.} Most designs are symmetric, and it is natural to
write a cut once together with its symmetry, rather than every copy.
Parentheses make a \emph{group}, which may be followed by operations.
The mirror \texttt{\{mx\}} ($x\to-x$) keeps the original slit and adds
its image, so \kstr{(V20@-30,10){mx}} is a symmetric pair of slits
[\Fref{fig:buildup}(c)].

\emph{Repetition.} The operation \texttt{\{t<p>x<n>\}} makes $n$
copies spaced $p$ apart along $x$, centered on the original:
\kstr{(V20@0,0){t10x5}} is a row of five slits 10~mm apart
[\Fref{fig:buildup}(d)]. This is a one-dimensional translation, the
first step towards a lattice.

\emph{Nesting.} A group with its operations can stand wherever a
single piece can, so operations compose by nesting.
\kstr{((V20@0,12){my}){t10x5}} first mirrors a slit across the
center line and then repeats the pair, giving two rows of five slits
[\Fref{fig:buildup}(e)]. Larger patterns are built in this way from
smaller ones. Panels (f)--(h) of \Fref{fig:buildup} preview the
lattice form of \Sref{sec:notation-lattice-form}. In the next three
subsections we look at each ingredient of the free form in turn: the
pieces, the operations, and how they combine into an actuator cell.

\subsection{Cuts, holes, and solids}
\label{sec:notation-pieces}
\begin{figure*}
\includegraphics[width=17.8cm]{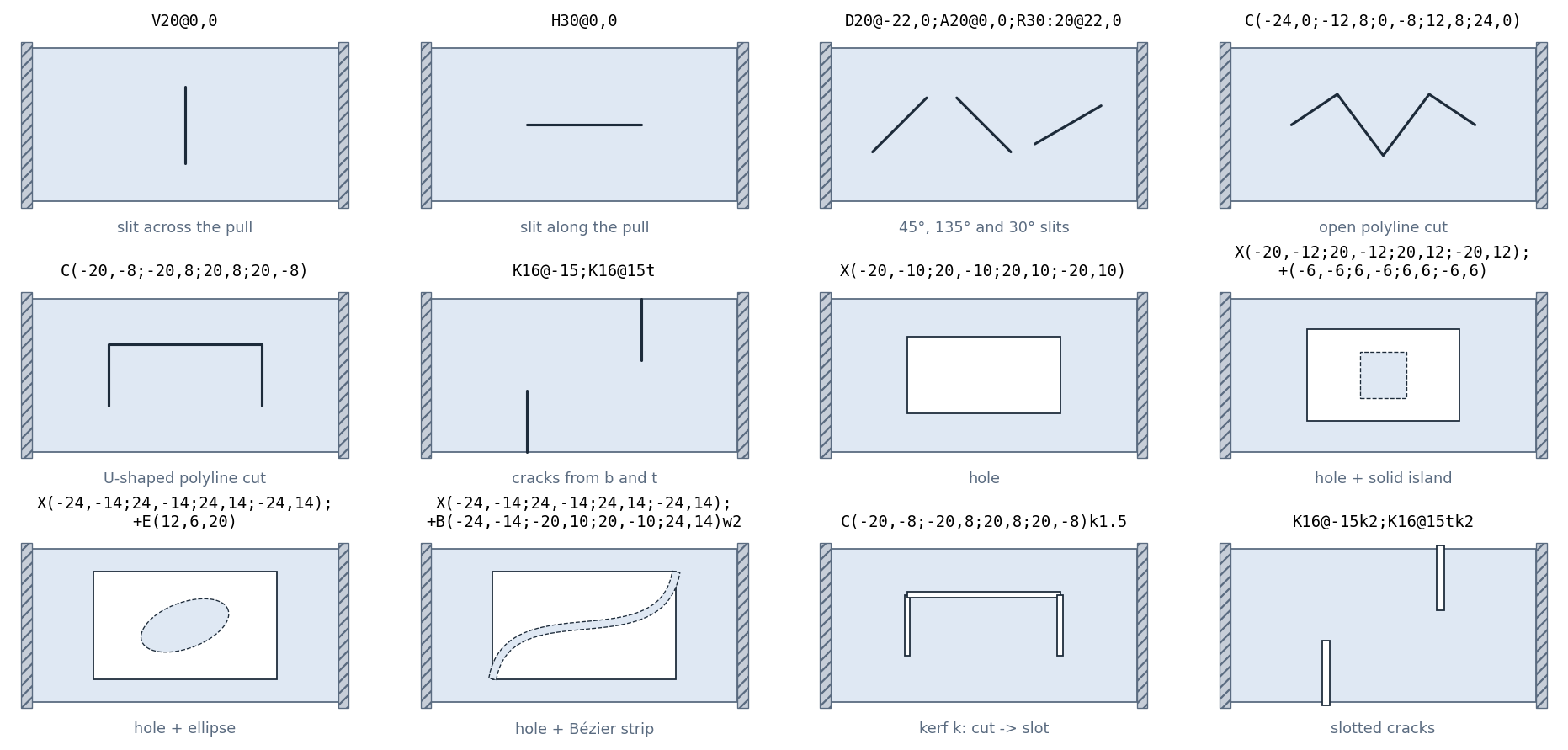}
\caption{The building blocks of the free form, each drawn by the
  parser from the string above it on an $80\times40$~mm sheet. Cuts
  are dark lines, holes are white, and solids added back inside holes
  have dashed outlines. Top row: slits across and along the pull,
  slits at $45^\circ$, $135^\circ$ and $30^\circ$, and an open polyline
  cut. Middle row: a U-shaped polyline cut, cracks from the bottom and
  top edges, a rectangular hole, and a hole with a square solid island.
  Bottom row: a hole with an ellipse, a hole with a B\'ezier strip, and
  the U-shaped cut and the cracks turned into slots by a kerf
  \texttt{k}.}
\label{fig:pieces}
\end{figure*}

Pieces are joined by semicolons, and there are three kinds of
pieces (\Fref{fig:pieces} and Table~\ref{tab:pieces}). \emph{Cuts}
have zero width: straight slits, polyline cuts, and cracks that run in
from a free edge. \emph{Holes} remove a polygon of material.
\emph{Solids} add material back after all holes are cut. Straight
slits are written by a direction letter: \texttt{V} across the pull,
\texttt{H} along it, \texttt{D} and \texttt{A} at $45^\circ$ and
$135^\circ$, and \kstr{R<deg>:} at any whole angle in degrees, the
colon ending the angle.

\begin{table*}
\caption{The pieces of the free form. Coordinates $x,y$ are in mm from
  the center of the sheet; $y$ may also be written from a free edge
  (\texttt{b}, \texttt{t}).}
\label{tab:pieces}
\begin{ruledtabular}
\begin{tabular}{ll}
Piece & Meaning \\
\hline
\kstr{V80@x,y} & straight slit of length 80 centered at $(x,y)$, across the pull (along $y$) \\
\kstr{H80@x,y} & the same, along the pull (along $x$) \\
\kstr{D80@x,y}, \kstr{A80@x,y} & the same, at $45^\circ$ and at $135^\circ$ \\
\kstr{R<deg>:<len>@x,y} & the same, at any whole angle: \kstr{R30:24@0,0} is a 24~mm slit at $30^\circ$ \\
\kstr{C(x,y;x,y;...)} & cut along the polyline through the points \\
\kstr{K<len>@x}, \kstr{K<len>@xt} & crack running \texttt{len} mm in from the bottom (or top) edge at $x$ \\
\kstr{X(x,y;...)} & hole: the polygon is removed \\
\kstr{+(x,y;...)} & solid: the polygon is added back after the holes \\
\kstr{+E(a,b,deg)@x,y} & ellipse with semi-axes $a$ and $b$, rotated by \texttt{deg}, added back (at the center if \texttt{@x,y} is omitted) \\
\kstr{+B(p0;p1;p2;p3)w<w>} & strip of width $w$ along the cubic B\'ezier curve with control points $p_0,\dots,p_3$, added back \\
\kstr{k<w>} after a cut or group & kerf: the cuts become slots of width $w$ \\
\end{tabular}
\end{ruledtabular}
\end{table*}

\emph{Cuts or slots.} A plain cut has no width, which is how
simulations usually treat a thin slit. Adding \texttt{k<w>} turns each
straight segment into a slot of width $w$ with square ends, which is
what a laser actually removes; a slot that starts at a free edge
starts 1~mm outside it, so that it opens the edge cleanly. A kerf
after a group applies to every cut inside it that does not have its
own kerf. Slots may meet and cross, but zero-width cuts may not, since
two zero-width cuts that cross leave the material at the crossing
undefined (\Sref{sec:notation-validity}).

\emph{Islands.} A solid inside a hole is an island of material. It is
connected to the sheet only if something joins it, such as the
B\'ezier strips of the yaw cell of Ref.~\cite{dias-sm-48-9087-2017}
(\Fref{fig:paper-strings}); otherwise the validity check reports a
loose piece.

\subsection{Symmetry operations and repetition}
\label{sec:notation-ops}
A group may end with any number of operations, which are applied from
left to right (Table~\ref{tab:ops}). Each mirror or inversion keeps
the pieces of the group and adds their images, so it doubles the
number of pieces; a piece that is its own image, such as a slit on the
mirror axis, is kept once. All operations act about the center of the sheet,
the origin of the free-form coordinates.

\begin{table}
\caption{Operations on a group. Each acts on every point of every
  piece in the group.}
\label{tab:ops}
\begin{ruledtabular}
\begin{tabular}{lll}
Operation & Effect on each point & Copies \\
\hline
\texttt{\{mx\}} & mirror left--right, $x\to-x$ & $\times2$ \\
\texttt{\{my\}} & mirror top--bottom, $y\to-y$ & $\times2$ \\
\texttt{\{i\}} & inversion, $(x,y)\to(-x,-y)$ & $\times2$ \\
\texttt{\{t<p>x<n>\}} & $n$ copies, $p$ apart along $x$ & $\times n$ \\
\end{tabular}
\end{ruledtabular}
\end{table}

\begin{figure*}
\includegraphics[width=17.8cm]{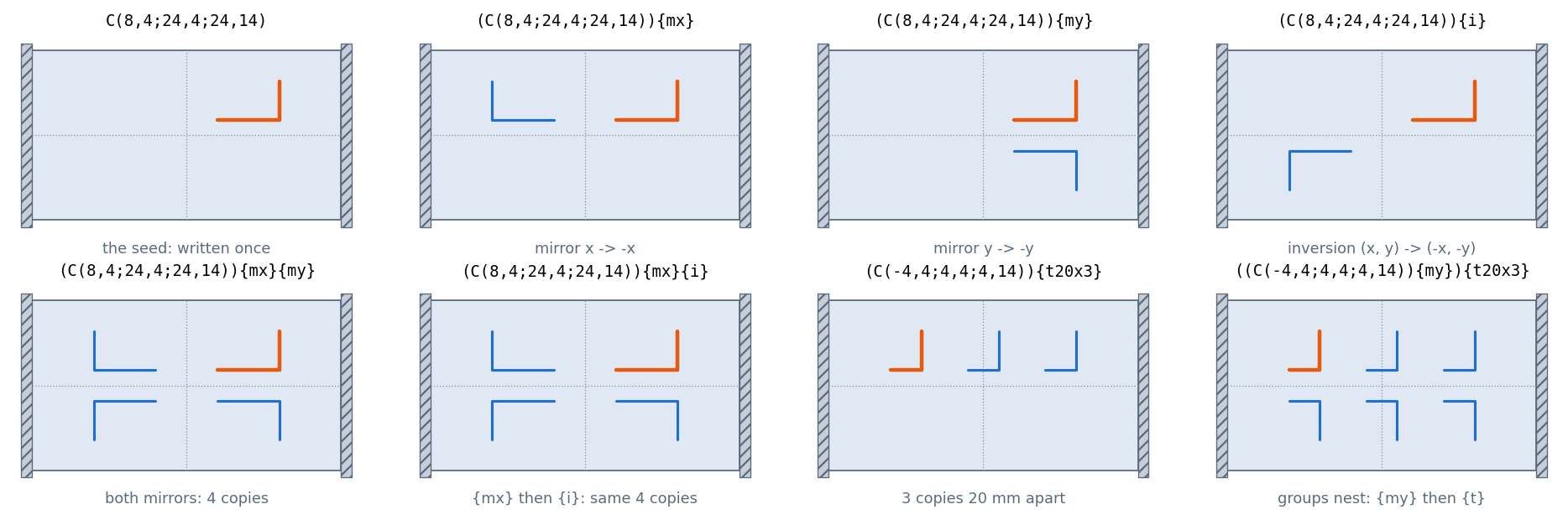}
\caption{Symmetry operations and repetition, applied to an L-shaped
  cut with no symmetry of its own. Orange is the piece as written and
  blue the copies generated by the operations; dotted lines are the
  mirror axes of the sheet. Top row: the cut as written, the mirror
  \texttt{\{mx\}} ($x\to-x$), the mirror \texttt{\{my\}} ($y\to-y$), and
  the inversion \texttt{\{i\}} [$(x,y)\to(-x,-y)$]. Bottom row: both
  mirrors give four copies; \texttt{\{mx\}} followed by \texttt{\{i\}}
  gives the same four; \texttt{\{t20x3\}} makes three copies 20~mm
  apart (the leftmost copy is drawn in orange); and nested groups apply
  \texttt{\{my\}} first and then the repetition.}
\label{fig:symmetry}
\end{figure*}

\Fref{fig:symmetry} shows the operations on an L-shaped cut, chosen
because it has no symmetry of its own. This makes it easy to tell the
mirror images, which are reversed, from the inversion, a half turn,
which only turns the cut around. A few properties follow.
\emph{Operations compose:} \texttt{\{mx\}\{my\}} gives four copies,
and so does \texttt{\{mx\}\{i\}}, since a mirror in $x$ followed by
the inversion is a mirror in $y$; the two strings have the same
geometry key (\Sref{sec:notation-identity}). Under \texttt{\{my\}}, a
crack from the bottom edge becomes a crack from the top edge.
\emph{Repetition is centered:} \texttt{\{t20x3\}} puts copies at
$-20$, 0 and $+20$~mm from where the piece was written, so a piece
written at $x=0$ is the middle copy. \emph{Groups nest:} in
\texttt{((...)\{my\})\{t20x3\}} the inner operation is applied first,
and the mirrored pair is then repeated. Symmetries keep strings short
and also closer to unique: the pitch cell of
Ref.~\cite{dias-sm-48-9087-2017} is one U-shaped cut and one crack,
each mirrored; the roll cell is half a cell with \texttt{\{mx\}}; and
the yaw cell is half of its S-shaped strips with \texttt{\{i\}}.

\subsection{Example: pitch actuator cell}
\label{sec:notation-pitch}
\begin{figure*}
\includegraphics[width=12cm]{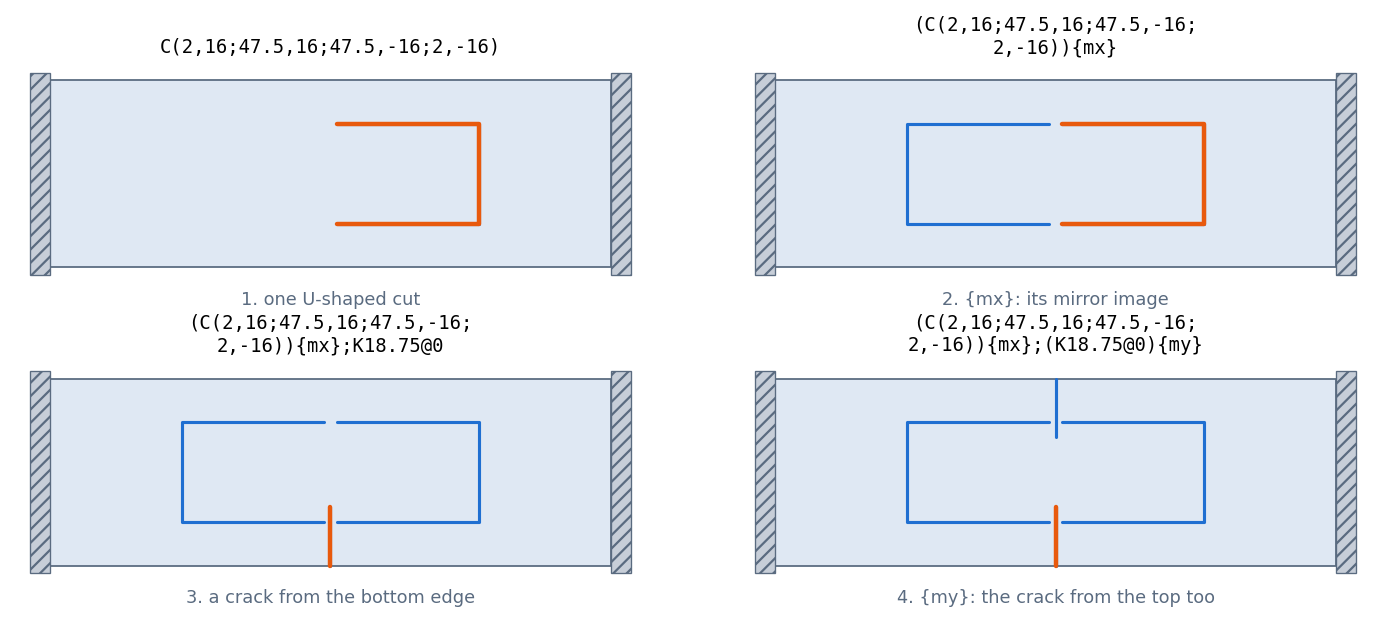}
\caption{The pitch actuator cell of Ref.~\cite{dias-sm-48-9087-2017}
  written in four steps on a $180\times60$~mm sheet. In each step the
  piece just written is orange and the pieces from earlier steps, or
  generated by an operation, are blue. (1)~One U-shaped polyline cut.
  (2)~\texttt{\{mx\}} adds its mirror image, leaving two 4~mm
  ligaments. (3)~A crack from the bottom edge. (4)~\texttt{\{my\}}
  mirrors the crack to the top edge.}
\label{fig:pitch}
\end{figure*}

To see how pieces and operations combine, we write the pitch actuator
of Ref.~\cite{dias-sm-48-9087-2017}, a ring of cuts with two cracks,
in four steps (\Fref{fig:pitch}):
\begin{enumerate}
\item \kstr{C(2,16;47.5,16;47.5,-16;2,-16)} is a U-shaped cut opening
  to the left. It starts 2~mm to the right of the center, so that the
  left and right halves will be 4~mm apart.
\item \kstr{(C(2,16;47.5,16;47.5,-16;2,-16)){mx}} adds its mirror
  image. The 4~mm gaps at the top and bottom are the ligaments that
  hold the cell together.
\item Adding \kstr{K18.75@0} places a crack 18.75~mm long, running in
  from the bottom edge at $x=0$ through the lower gap.
\item Writing the crack as \kstr{(K18.75@0){my}} mirrors it, so that a
  second crack runs in from the top edge.
\end{enumerate}
The result, \kstr{(C(2,16;47.5,16;47.5,-16;2,-16)){mx};(K18.75@0){my}},
is 51 characters long. Three such cells in a row make the pitch chain,
written either with the repetition \texttt{\{t125x3\}} or as a lattice
(\Sref{sec:notation-lattice-form}). The repetition gives exactly three
cells on a sheet of any width, while the lattice fills the width of the
sheet with rows, here a single one because its row spacing, 200~mm,
exceeds the 60~mm width. On the $415\times60$~mm sheet both strings cut
the same pattern and have the same geometry key
(\Sref{sec:notation-identity}). All configurations of
Ref.~\cite{dias-sm-48-9087-2017} written in this way are shown in
\Fref{fig:paper-strings}, and their strings are listed in
Appendix~\ref{app:corpus}.

\begin{figure*}
\includegraphics[width=17.8cm]{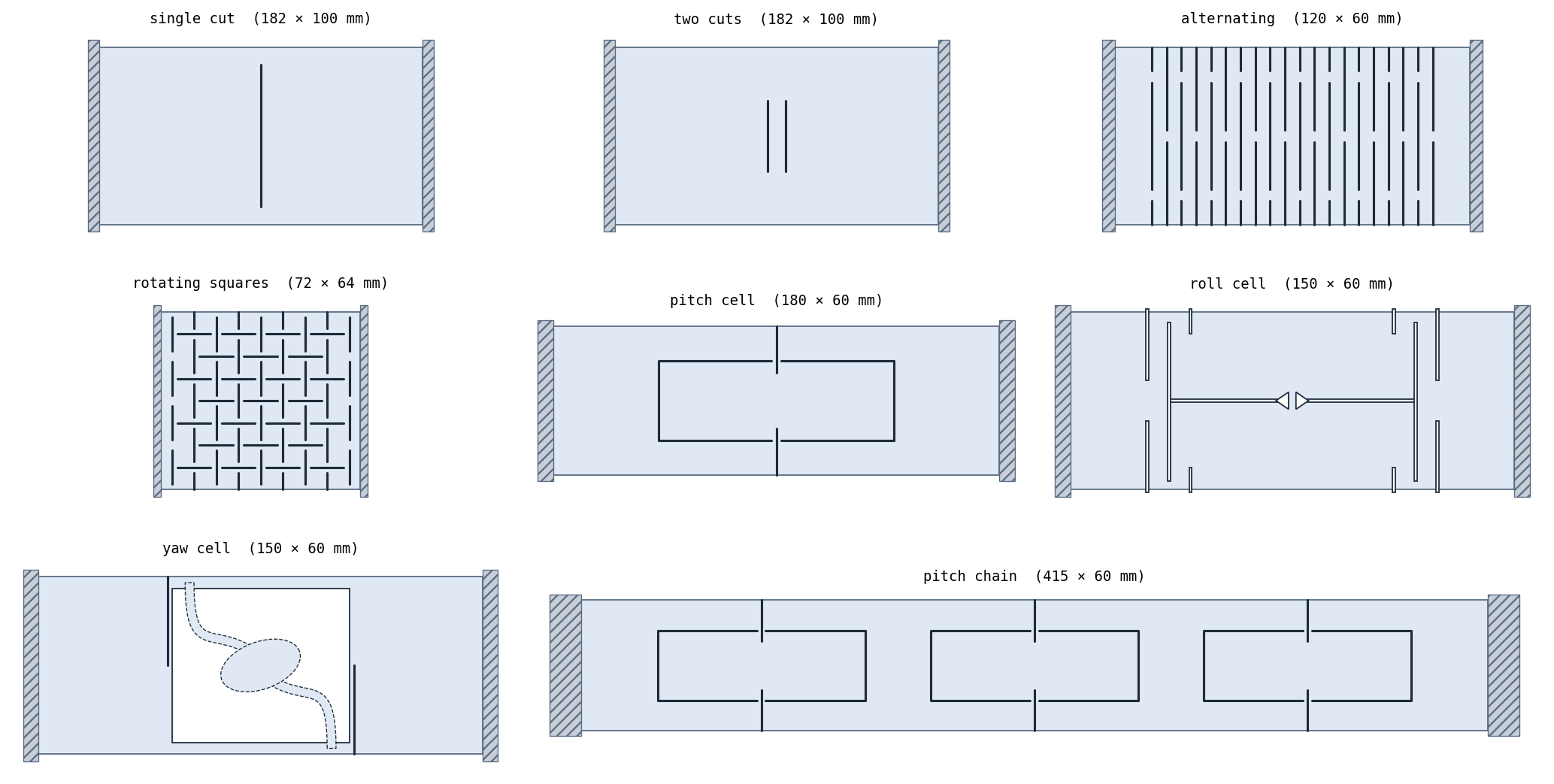}
\caption{The kirigami configurations simulated in this paper, after
  Ref.~\cite{dias-sm-48-9087-2017} and, for the rotating squares,
  Ref.~\cite{cho2014fractal}, each drawn by the parser from its
  KiriSMILES string, with the sheet size given above each panel. These
  are the geometries of the simulations of
  Secs.~\ref{sec:single-cut}--\ref{sec:rotating-squares}, with two
  variants not drawn: the convex pitch cell differs from the concave one
  shown only in its cracks (8 instead of 18.75~mm long), and the clamped
  rotating-squares runs use the same band of panels on a
  $120\times64$~mm sheet. Cuts are dark
  lines, holes (including the 1~mm slots of the roll cell) are white,
  and the solids of the yaw cell have dashed outlines. The strings are
  listed in Appendix~\ref{app:corpus}.}
\label{fig:paper-strings}
\end{figure*}

\subsection{Lattice form}
\label{sec:notation-lattice-form}
\begin{figure*}
\includegraphics[width=17.8cm]{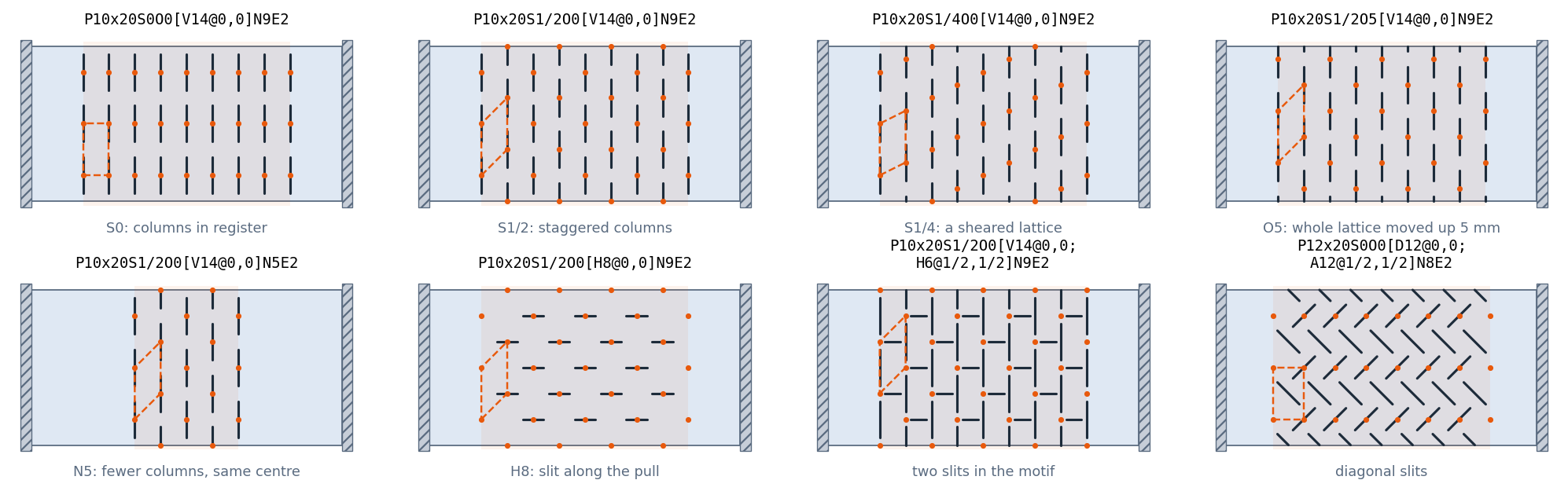}
\caption{The lattice form, changing one part of the string at a time
  on a $120\times60$~mm sheet. Orange dots are lattice points, the
  dashed parallelogram is one cell ($p_x$ wide, its right side shifted
  by $s\,p_y$), and the shaded region is the band of columns. Top row:
  columns in register (\texttt{S0}); staggered columns
  (\texttt{S1/2}); a sheared lattice (\texttt{S1/4}); and the whole
  lattice moved up by 5~mm (\texttt{O5}). Bottom row: fewer columns
  about the same center (\texttt{N5}); a slit along the pull
  (\texttt{H8}); a motif of two slits, the second at the center of the
  cell (\texttt{1/2,1/2}); and diagonal slits (\texttt{D}, \texttt{A})
  on a rectangular lattice.}
\label{fig:lattice}
\end{figure*}

Repetition and nesting already generate periodic patterns, but for a
pattern that fills the sheet, writing every row becomes tedious and
hides the periodicity. We therefore take the final step of
Sec.~\ref{sec:notation-lattice} and write the pattern as a lattice and
a basis. The string
\begin{equation*}
  \texttt{P}p_x\texttt{x}p_y\texttt{S}s\texttt{O}o\texttt{[}\text{motif}\texttt{]N}n\texttt{E}e
\end{equation*}
places the lattice points at
\begin{equation}
  x=x_0+i\,p_x,\qquad y=\frac{W}{2}+o+(i\,s+j)\,p_y ,
  \label{eq:lattice-points}
\end{equation}
for columns $i=0,\dots,n-1$ and every row $j$ that reaches the sheet,
where $x$ and $y$ are measured from the clamped end $x=0$ and the bottom
edge, and $x_0=[L-(n-1)\,p_x]/2$ centers the columns in the sheet. It
attaches a copy of the motif to each point. Comparing with
\Eqref{eq:bravais}, this is a Bravais lattice with primitive vectors
\begin{equation}
  \mbf{a}_1=(p_x,\,s\,p_y),\qquad \mbf{a}_2=(0,\,p_y),
  \label{eq:lattice-vectors}
\end{equation}
and the motif in brackets is the basis: $\mbf{a}_1$ steps from one
column to the next, $p_x$ along the pull and, when $s\neq0$,
$s\,p_y$ across it, while $\mbf{a}_2$ steps from one row to the next,
across the pull. For the alternating pattern \kstr{P5x45S1/2O0[V42@0,0]N18E3} of
\Sref{sec:notation-lattice}, for example, $\mbf{a}_1=(5,\,22.5)$~mm and
$\mbf{a}_2=(0,\,45)$~mm. The parts of the string are defined as follows:
\begin{itemize}
\item \kstr{P<px>x<py>}, the lattice cell: $p_x$ along the pull and
  $p_y$ across it;
\item \kstr{S<s>}, the column shift: column $i$ is shifted by
  $i\,s\,p_y$ along $y$, so that \texttt{S0} keeps the columns in
  register and \texttt{S1/2} staggers them;
\item \kstr{O<o>}, the $y$ offset of the lattice point of column 0
  from the center line;
\item \kstr{[motif]}, the pieces attached to every lattice point,
  joined by semicolons;
\item \kstr{N<n>}, the number of columns, which fill a band of length
  $(n-1)\,p_x$ centered in the sheet;
\item \kstr{E<e>}, the edge trim: every cut piece shorter than $e$ is
  dropped.
\end{itemize}
Note that only the number of columns is given. The rows have no
count, since the lattice fills the sheet across its width, much as a
crystal fills its sample. \Fref{fig:lattice} changes one part of the string at a time.

\emph{A rectangular lattice.} The string
\kstr{P10x30S0O0[V20@0,0]N9E2} puts the slit of
\Fref{fig:buildup}(a) on a lattice with a $10\times30$~mm cell, in nine
columns [\Fref{fig:buildup}(f)].

\emph{Staggered columns.} The column shift $s$ sets the obliqueness of
the lattice. With $s=0$ the columns are in register and the lattice is
rectangular (square for $p_x=p_y$). With $s=1/2$, each column is
shifted by half a cell, giving the centered rectangular lattice of the
staggered patterns used for stretchable
sheets~\cite{blees2015graphene, dias-sm-48-9087-2017}
[\Fref{fig:buildup}(g)]. Other values of $s$ give oblique lattices,
such as the sheared lattice \texttt{S1/4} of \Fref{fig:lattice}. The
offset $o$ shifts the whole lattice along $y$.

\emph{A basis with several elements.} Just as a crystal can have
several atoms per lattice point, the motif can contain several pieces.
Slits in the motif are written \kstr{<dir><length>@<u>,<v>}, with the
direction letters of the free form, but with the position $(u,v)$
given as a fraction of the cell, of $p_x$ and $p_y$, written as a
fraction such as \texttt{1/2}. Thus \kstr{V14@0,0;H6@1/2,1/2} puts a
vertical slit at each lattice point and a horizontal one at the center
of each cell. Placing a horizontal slit at each lattice point and a
vertical slit at the center of each cell,
\kstr{P8x16S1/2O2[H12@0,0;V12@0,1/2]N9E4}, puts the two orientations
on the two sublattices of a checkerboard and gives the rotating-squares
pattern~\cite{grima2000rotating, cho2014fractal}
[\Fref{fig:buildup}(h)]. In general, rotating squares with panels of
side $a$ and hinges of width about $t/2$ are written
\kstr{P<a>x<2a>S1/2O<o>[H<2a-t>@0,0;V<2a-t>@0,1/2]N<n>E<t>}, so the
hinge width enters only through the slit length and the trim.

\begin{figure*}
\includegraphics[width=17.8cm]{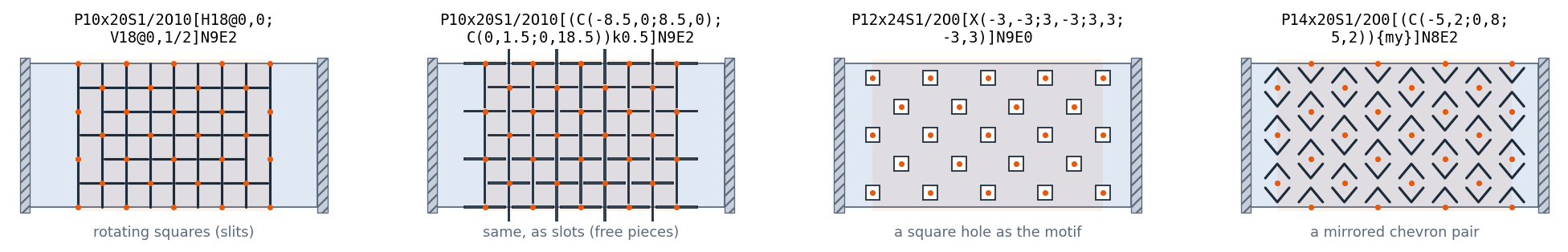}
\caption{Motifs with free-form pieces, whose coordinates are in mm
  from each lattice point (orange dots). From left to right: rotating
  squares written with slits; the same pattern cut as 0.5~mm slots,
  written with polyline cuts and a kerf; a square hole as the motif;
  and a chevron cut mirrored with \texttt{\{my\}}.}
\label{fig:motif}
\end{figure*}

\emph{Other pieces in a motif.} A motif may also hold any free-form
piece except cracks, with coordinates in mm from the lattice point
(\Fref{fig:motif}). Groups, symmetry operations and kerfs work as in
the free form, and each piece is copied to every lattice point. Cracks
and edge coordinates (\texttt{b}, \texttt{t}) are not allowed in a
motif, because a lattice point does not know where the edges are.
The rotating squares can, for example, be cut as 0.5~mm slots by
writing the two slits as polyline cuts with a kerf,
\kstr{P10x20S1/2O10[(C(-8.5,0;8.5,0);C(0,1.5;0,18.5))k0.5]N9E2}.

\begin{figure*}
\includegraphics[width=17.8cm]{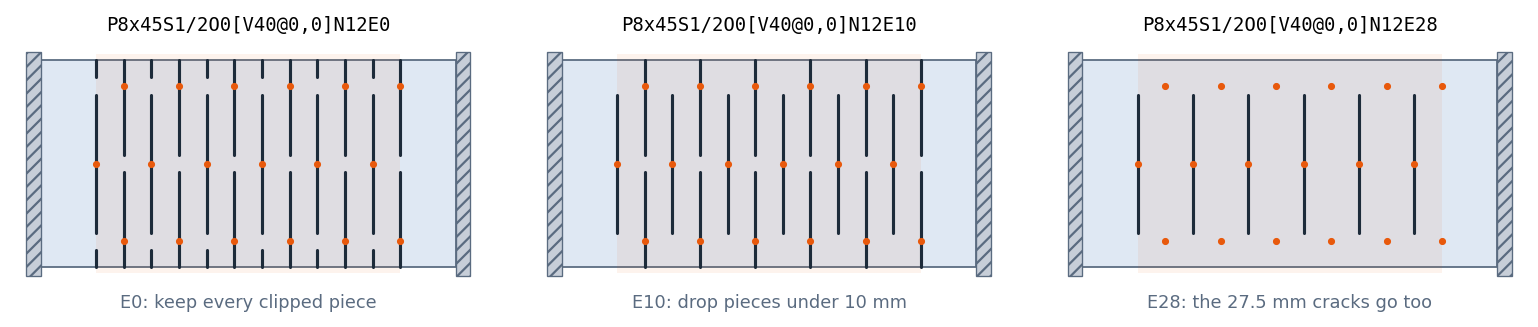}
\caption{Edge trim. Slits clipped by a free edge become edge cracks,
  and \texttt{E} drops those shorter than $e$. The lattice of
  \kstr{P8x45S1/2O0[V40@0,0]N12} on a $120\times60$~mm sheet clips its
  slits into pieces of 5 and 27.5~mm. \texttt{E0} keeps them all,
  \texttt{E10} drops the 5~mm stubs, and \texttt{E28} drops the
  27.5~mm cracks as well.}
\label{fig:trim}
\end{figure*}

\emph{Boundaries.} Two parameters have no analog in an infinite
crystal. The number of columns $n$ sets a band centered in the sheet,
so that solid pads remain at the clamped ends; a slit is kept only if
it lies within the band. Where a slit crosses a free edge it is
clipped, and the piece left inside the sheet becomes an edge crack,
such as the short cuts along the top and bottom of the alternating
pattern. The trim length $e$ drops such pieces when they are shorter
than $e$ (\Fref{fig:trim}). With a 45~mm cell and 40~mm slits on a
60~mm wide sheet, the clipped pieces are 5~mm and 27.5~mm long:
\texttt{E0} keeps all of them, \texttt{E10} drops the 5~mm stubs, and
\texttt{E28} also drops the 27.5~mm cracks, leaving only the uncut
40~mm slits. The trim applies to every cut piece, so $e$ must stay
below the shortest cut that is meant to remain. The free edges thus
play the role of the surfaces of the crystal.

\begin{figure*}
\includegraphics[width=17.8cm]{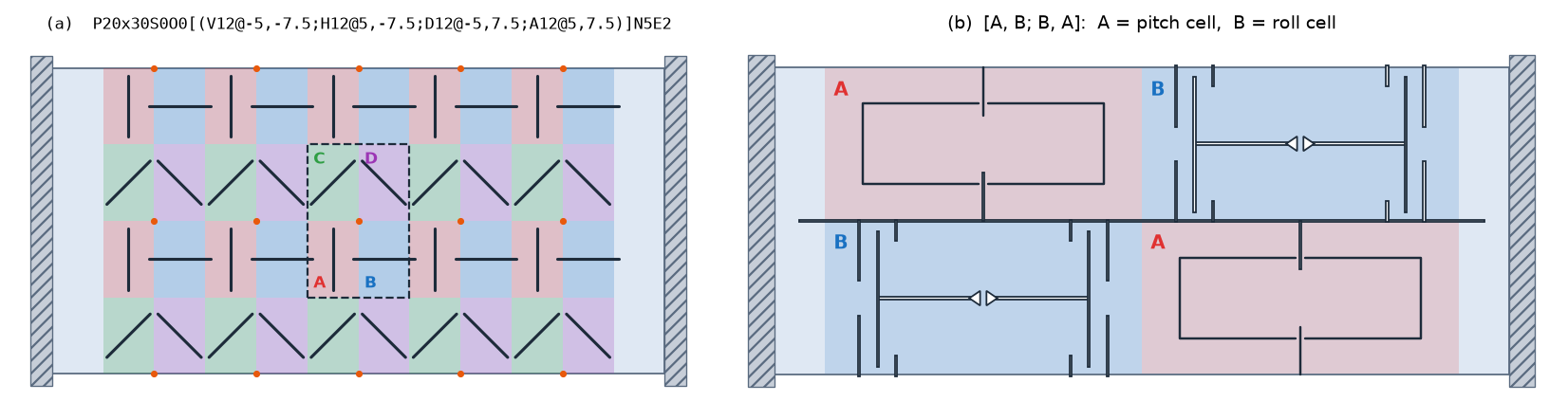}
\caption{Supercells, with each type of cell shaded in its own color.
  (a)~Four slits written as one group, so that each lattice point
  (orange dots) carries a $20\times30$~mm supercell of four
  $10\times15$~mm subcells A--D; one supercell is outlined. (b)~The
  $2\times2$ supercell $[\mathrm{A},\mathrm{B};\mathrm{B},\mathrm{A}]$
  of the pitch cell (A, red) and the roll cell (B, blue) on a
  $290\times121$~mm sheet, with a 1~mm slot between the two rows,
  written in the free form.}
\label{fig:supercell}
\end{figure*}

\emph{Supercells.} As in crystallography, a larger cell can hold
several different motifs, which we call a supercell. Since a group of
free-form pieces is copied whole to every lattice point, a supercell is
written by grouping its motifs, with their positions in mm from the
lattice point. For instance, the $20\times30$~mm cell of
\kstr{P20x30S0O0[(V12@-5,-7.5;H12@5,-7.5;D12@-5,7.5;A12@5,7.5)]N5E2}
holds four $10\times15$~mm subcells, with a slit across the pull (A),
a slit along the pull (B), and slits at $45^\circ$ (C) and $135^\circ$
(D) [\Fref{fig:supercell}(a)]. Note that writing the same four slits
with fractional positions, as \kstr{V12@0,0;H12@1/2,0;D12@0,1/2;A12@1/2,1/2},
gives the same interior but not the same ends: a slit is kept only if
it lies within the band, so the slits that reach beyond the first or
the last column are dropped, whereas a group is copied whole to every
column.

The actuator cells of \Sref{sec:actuators} cannot be motifs, since they
use edge cracks and edge coordinates. A supercell of such cells is
therefore written in the free form, by translating the pieces of each
cell to its place. As an example, \Fref{fig:supercell}(b) shows the
$2\times2$ supercell $[\mathrm{A},\mathrm{B};\mathrm{B},\mathrm{A}]$ of
the pitch cell (A) and the roll cell (B) of \Fref{fig:paper-strings} on
a $290\times121$~mm sheet; its response under stretching is computed in
\Sref{sec:actuators} (\Fref{fig:series}). Each cell was designed for a 60~mm strip
with two free edges. We therefore separate the two rows by a 1~mm slot
that stops 10~mm short of each clamped end, so that each row keeps its
own free edges, and write the cracks that meet the slot as 1~mm slots
that overlap it. The resulting string passes the validity check and is
generated by a short script in the repository
(\texttt{scripts/build\_pitch\_roll.py}), but it is 1474
characters long, as every piece is written out. Once written, however,
this string can itself serve as a motif, since it contains no cracks
or edge coordinates. With a cell taller than the sheet, so that the
rows do not repeat, \kstr{P250x200S0O0[(...)]N<n>E0} repeats the
supercell $n$ times along the pull, and $n=1$ gives the same geometry
key as the free-form string. This illustrates what
the notation still lacks: a way to name a cell and place it at a given
position, so that the design is written as two cells and their
arrangement (\Sref{sec:notation-limits}).

An important difference from crystals concerns translation symmetry.
In a crystal the lattice spacing is many orders of magnitude smaller
than the sample, so surfaces are a small correction and periodic
boundary conditions are a natural idealization. Typical kirigami
sheets are finite in this sense: the lattice spacing is not much
smaller than the size of the sheet. In the alternating pattern
\kstr{P5x45S1/2O0[V42@0,0]N18E3} on a $120\times60$~mm sheet, for
example, there are only 18 columns along the pull and little more
than one cell across the width, and the rotating-squares sheets of
\Sref{sec:rotating-squares} have eight panels along the pull. The
regions near the clamped ends and the free edges are therefore a
significant fraction of the sheet, and they can control its response.
For this reason, we do not assume translation symmetry. A lattice
string is expanded into the actual finite pattern, clipped at the free
edges and bounded by solid pads at the clamped ends, and it is this
finite pattern that is checked, identified by its geometry key, and
simulated. In other words, the lattice is only a compact way to
\emph{write} the pattern; it makes no assumption about how the sheet
deforms.

\subsection{Canonical string and geometry key}
\label{sec:notation-identity}
\begin{figure*}
\includegraphics[width=17.8cm]{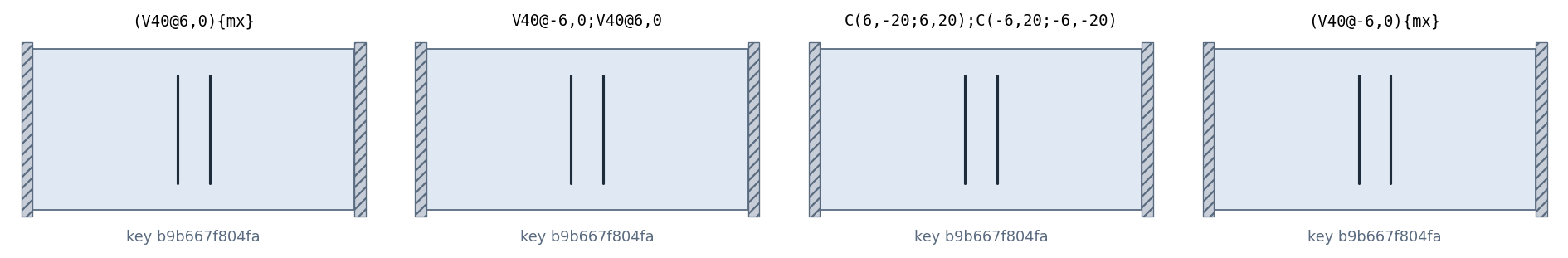}
\caption{Four strings, one design. The strings differ in how the two
  slits are written, but the cut geometry, and therefore the geometry
  key (\texttt{b9b667f804fa}, on a $120\times60$~mm sheet), is the same.}
\label{fig:identity}
\end{figure*}

As in chemistry, the same design can be written in many ways. We
therefore define two levels of identity. The \emph{canonical string}
rounds numbers to $1~\mu$m, reduces lattice positions, and sorts and
deduplicates the pieces of every group, so that printing a canonical
string again returns the same string; for example, \kstr{V40@6,0;V40@-6,0}
becomes \kstr{V40@-6,0;V40@6,0}. The \emph{geometry key}, the
analog of the InChIKey~\cite{heller-JCheminf-7-23-2015}, is a hash of
the cut geometry itself on a given $L\times W$ sheet, with coordinates
rounded to 0.01~mm. It does not depend on the order of pieces or
points, on the symmetry operations or the form (free or lattice) used
to write the design, on extra points along a straight cut, or on the
two mirror symmetries of the sheet, and it serves as the key of the
results database. Two designs that differ by less than the rounding are
not reliably told apart, and the key compares outlines, so that a hole
written as two overlapping polygons has a different key from the same
hole written as one. \Fref{fig:identity} shows four
strings of one design: a slit and its mirror image, the two slits
listed separately, the two slits written as polylines with one drawn
from top to bottom, and the mirror image of the first string. All
four have the same key on a $120\times60$~mm sheet. The key does
depend on the sheet: the same string on a sheet of a different size
cuts a different sheet, and has a different key.

\subsection{Validity checks}
\label{sec:notation-validity}
\begin{figure*}
\includegraphics[width=17.8cm]{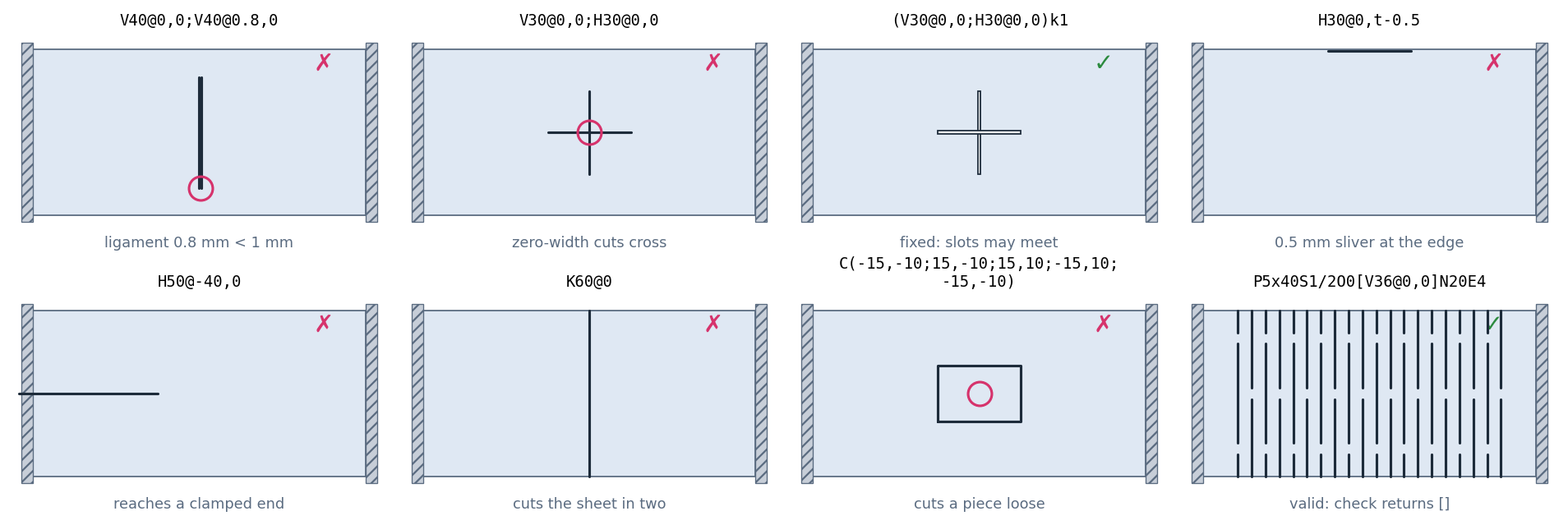}
\caption{The validity check on a $120\times60$~mm sheet. A cross marks
  a design that fails and a tick one that passes; red circles mark the
  location given in the message. Top row: a ligament of 0.8~mm, below
  the 1~mm minimum; zero-width cuts that cross; the same cuts as 1~mm
  slots, which may meet; and a 0.5~mm sliver at the top edge. Bottom
  row: a slit that reaches a clamped end; a crack that cuts the sheet
  in two; a closed cut that cuts a piece loose; and a valid alternating
  pattern.}
\label{fig:check}
\end{figure*}

Every string that parses describes a definite pattern, but not every
pattern can be cut and tested, just as a well-formed SMILES string can
describe a molecule that cannot exist. A separate check reports,
with locations (\Fref{fig:check}):
\begin{itemize}
\item a piece that reaches a clamped end, or a cut that leaves the
  sheet;
\item zero-width cuts that cross or touch, or a cut that runs into a
  hole; where cuts meet they must be slots, so
  \kstr{(V30@0,0;H30@0,0)k1} is valid while \kstr{V30@0,0;H30@0,0} is
  not;
\item a ligament narrower than a minimum width (1~mm by default),
  between two pieces or between a piece and a free edge that it does
  not open onto;
\item clamped ends that are no longer joined through material;
\item a piece cut loose from both clamped ends.
\end{itemize}
Connectivity is checked on a pixel grid of 0.1~mm, or finer when the
minimum width is below 0.4~mm, and each message gives a location, for
example \texttt{ligament of 0.80 mm < 1 mm between cuts[0] and cuts[1]
near (60.4, 10.0)}. For molecules, SELFIES makes every string
valid~\cite{krenn-MLST-1-045024-2020}; the analogous property for
kirigami, a repair map that adjusts slit lengths until the check
passes, is left for future work. The full grammar is given in
Appendix~\ref{app:grammar}.

\subsection{Limitations}
\label{sec:notation-limits}
The present notation has several limitations, most of which point to
natural extensions.
\begin{itemize}
\item \emph{Graded and irregular patterns.} A lattice repeats one motif
  unchanged, so a pattern whose slits grow longer along the sheet, or
  one with no repeat at all, can only be written piece by piece. A rule
  for variation across the sheet would be a new kind of object.
\item \emph{Named cells.} A group is copied to every lattice point, but
  it cannot be given a name, reused, or placed at a chosen position.
  A supercell of free-form cells, such as \Fref{fig:supercell}(b), must
  therefore be written piece by piece. A definition of named cells and
  of their arrangement, expanded by the parser into the full string,
  would make such designs as short as a lattice string.
\item \emph{Several bands.} A lattice fills one band. Different
  lattices side by side along $x$ could be written as a sequence of
  bands, which is not yet part of the notation.
\item \emph{Curved cuts.} Curves exist only as solids (\texttt{+B}),
  not as cuts. A curved cut is approximated by a polyline with many
  points, which the engine meshes like any other cut, but there is no
  compact way to write it yet.
\item \emph{Rectangular sheets.} The sheet is always an $L\times W$
  rectangle clamped at its short ends, so designs cut into a disk or
  another outline cannot be written yet. Holes can remove material
  inside the rectangle, but the outer boundary is not part of the
  string.
\item \emph{Canonical free form.} Writing a full cell, or half of it
  with \texttt{\{mx\}}, still gives two different canonical strings.
  They have the same geometry key, which is what identity rests on.
\item \emph{Flat sheets with through-cuts only.} Folds, partial-depth
  cuts, varying thickness, and sheets of several materials are outside
  the notation. Thickness and material are context, and folds belong to
  origami, which would need its own vocabulary.
\item \emph{Idealized fabrication.} A kerf is one width for the whole
  cut, and slots have square ends; the taper and rounded ends left by a
  laser are not described.
\item \emph{Whole-degree angles.} Angled slits take whole degrees;
  finer angles need a polyline cut.
\end{itemize}

\section{Literature corpus}
\label{sec:corpus}
\begin{figure*}
\centering
\includegraphics{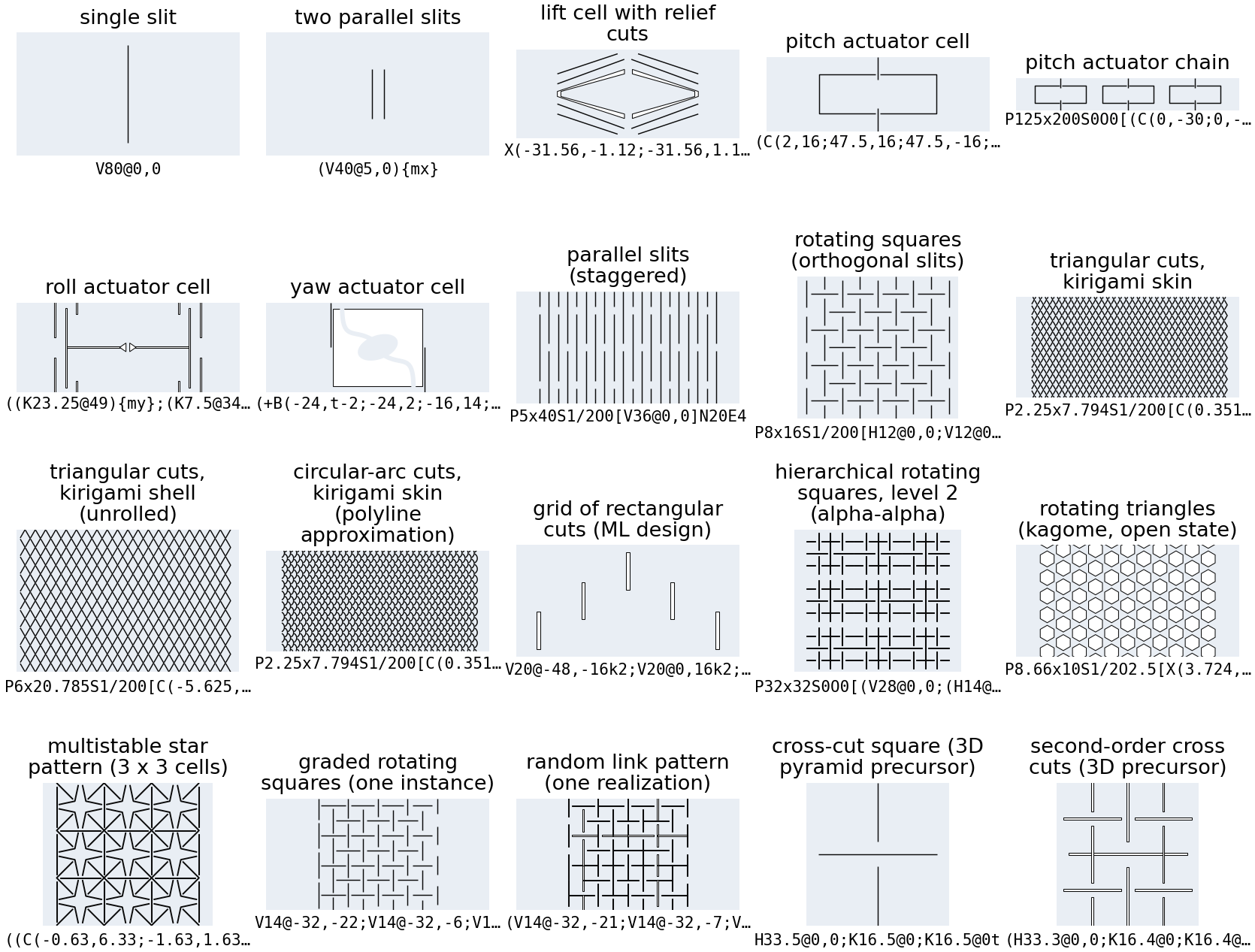}
\caption{The designs of the literature corpus written in
  KiriSMILES, each drawn by the parser from the string
  printed below the panel (long strings are truncated; the full
  strings are listed in Appendix~\ref{app:corpus}); see also
  Table~\ref{tab:corpus}.}
\label{fig:corpus}
\end{figure*}

A notation is useful only if it can describe the designs people
actually make. To test KiriSMILES against the literature, we collected
20 representative kirigami designs, ranging from the single slits and
actuator cells of Ref.~\cite{dias-sm-48-9087-2017} to lattices of
slits, kirigami skins, cut grids used for machine-learning design,
inverse-designed tessellations, multistable metamaterials, and precursors for 3D assembly, and
wrote each as a string. The corpus is listed in
Table~\ref{tab:corpus}, and the designs are
drawn from their strings in \Fref{fig:corpus}.

The purpose of the corpus is to show that the designs of the
literature can be represented in the notation, not to reproduce the
exact specimens of each study. The dimensions in the strings are
therefore chosen close to those of the cited papers where they are
reported, and are otherwise representative of each family; each study
of a family corresponds to different numbers in the same string. For
the configurations of Ref.~\cite{dias-sm-48-9087-2017}, which we
simulate in \Sref{sec:actuators}, the dimensions are those of our
reproduction, traced from the paper's schematics where the paper does
not give them, and we checked that each string regenerates the same
geometry as an independent script.

\emph{Lattices and cells.} The corpus (Table~\ref{tab:corpus}) includes
the configurations of
Ref.~\cite{dias-sm-48-9087-2017}: the single slit, two parallel slits,
the pitch, roll, and yaw actuator cells, a chain of pitch cells, and a
lift cell in which two chevron-shaped slots bound a diamond-shaped
plate, surrounded by relief cuts that give room for in-plane
compression. The string of the lift cell was taken directly from the
original vector design file of Ref.~\cite{dias-sm-48-9087-2017},
written as drawn. The patterns of parallel slits used across many
studies~\cite{shyu-NatMat-14-785-2015, blees2015graphene,
  isobe2016initial, lamoureux2015solar, yang2018multistable,
  dias-sm-48-9087-2017} form a single family; in its staggered form it
is \kstr{P5x40S1/2O0[V36@0,0]N20E4}, and each study corresponds to
different numbers in the same string, namely the slit length, the
spacings along and across the pull, and the offset between columns. Likewise, the rotating-squares
pattern of orthogonal slits~\cite{rafsanjani2017buckling,
  cho2014fractal, liu2021wallpaper} is one lattice string, in which the
panel size and hinge width are the only parameters. The triangular
pattern of kirigami shells~\cite{rafsanjani2019popups}, a chevron at
every node of a triangular lattice whose arms stop a hinge width short
of the next node, is \kstr{P6x20.785S1/2O0[C(-5.625,-9.743;0,0;-5.625,9.743)]N41E2},
with the lattice constant of 12~mm and hinges of 0.75~mm of that work;
the shell is written as its unrolled sheet, its curvature being
context. The kirigami skins of the same group~\cite{rafsanjani-SR-3-7555-2018}
use a triangular lattice with a lattice constant of 4.5~mm, on which
each cut runs between two points fixed by the hinge width; their
triangular cuts are written exactly, \kstr{P2.25x7.794S1/2O0[C(0.351,0.608;2.25,3.897;0.351,7.186)]N64E1},
and their circular cuts, arcs through the same three points, are
approximated by an eight-segment polyline. A configuration of the
binary cut grids used to train neural
networks~\cite{hanakata-PRL-121-255304-2018,
  hanakata-PRR-2-042006-2020} is written in the same way as the other
designs. Rotating triangles~\cite{grima2006rotating}
use the hexagonal Bravais lattice: equilateral triangles joined at
their vertices, with hexagonal holes between them, are a single
hexagonal hole on a triangular lattice with
$p_x=\sqrt{3}\,p_y/2$ and $s=1/2$, shrunk slightly to leave hinges
between neighboring triangles. We write this pattern in its open,
kagome-like state, with representative dimensions. The multistable star
pattern of Ref.~\cite{yang2023transformable} is a free-form string. In
each square cell of 14~mm, a four-pointed star and four diagonals from
the corners cut out eight triangles. The triangles are joined to the
star and to the neighboring cells by hinges of 0.55~mm, and the arms of
the star have an opening angle of $24^\circ$. The corner diagonals of
four cells cross, so the cuts are written as slots 0.2~mm wide, the cut
width used in the simulations of that work. The width of the star tips,
which that work does not give, is measured from its drawing. A
$3\times3$ sheet, as in their prototype, takes 342 characters
(Appendix~\ref{app:corpus}); most of the length comes from the cells at
the edges, which have no neighbors on one side.

Hierarchical rotating squares~\cite{cho2014fractal} show how the
notation handles a pattern built by recursion. Each level applies the
same motif, called $\alpha$, inside every square of the previous level:
a cut through the center of the square that stops short of two
opposite edges, with arms running out to the other two edges. At level
2, with the smallest square of 8~mm and hinges of 2~mm used in
Ref.~\cite{cho2014fractal}, the motif of a $32\times32$~mm cell
contains the level-1 cut and its arms together with the level-2 cuts
of its four quarters, and the whole pattern is the 93-character string
\kstr{P32x32S0O0[(V28@0,0;(H14@9,0){mx};(V12@8,8){mx}{my};(H12@0,8){my};(H6@13,8){mx}{my})k0.5]N3E2}.
Because the level-2 arms run into the level-1 cuts, the cuts are
written as narrow slots. We verified this reading of the motif against
the kinematics reported in Ref.~\cite{cho2014fractal}: treating the
squares as rigid units joined by point hinges, the number of
mechanisms that preserve the two mirror symmetries of the block is 1,
2, 6, and 22 for levels 1 to 4, which matches their count of
independent rotation angles, $F_N=(4^{N-1}+2)/3$, at every level.

\emph{Graded and random patterns.} Two families have no compact form,
because no single motif repeats. In non-uniform tessellations obtained
by inverse design~\cite{choi2019programming, dang2021theorem}, every
cut differs, and in the random link patterns of
Ref.~\cite{chen2020topology}, the hinges (links) between neighboring
squares of a rotating-squares sheet are each kept or cut at random,
which controls the connectivity and rigidity of the sheet through a
percolation transition. Any one member of these families can still be
written exactly, piece by piece. As instances, we write a
rotating-squares sheet whose hinge width is graded from about 1~mm to
3~mm along the pull, and one realization of rotating squares in which
each link is kept with probability 0.7; a cut link is written by
extending the end of the slit until it meets the perpendicular slit.
Some other realizations leave squares cut loose from the sheet, which
the validity check reports, as expected from the connectivity
percolation studied in Ref.~\cite{chen2020topology}. To check that
writing a lattice piece by piece loses nothing, we converted the
ungraded rotating-squares lattice into a free-form list of slits and
cracks; the two strings have the same geometry key. These instances
are not the specimens of the cited papers, and the inverse-designed
tessellations themselves, whose cuts are not aligned with the axes,
would be written as polylines. The present notation, however, lacks
a compact way to write the family itself, which would require a rule
for grading a motif across the sheet and a notation for stochastic
ensembles, similar to what BigSMILES provides for
polymers~\cite{lin-ACSCentSci-5-1523-2019}.

\emph{Length.} The strings range from 7 characters for the single slit
to 674 characters for the graded instance. Lattices of hundreds of
cuts take 25 to 132 characters, while patterns written piece by piece,
the lift cell and the two instances, take 387 to 674 characters. The
length of a string thus measures how much of a design is regular. A
configuration of the binary cut grids used for machine
learning~\cite{hanakata-PRL-121-255304-2018} takes 54 characters, since
each cut is a slit with a kerf and mirror-image pairs are written once.
Such configurations are arbitrary subsets of a fixed grid of sites, so
they are not periodic; a more compact form would be a lattice with an
occupancy mask, in which a binary string marks which sites are cut,
the representation used to train neural networks in
Refs.~\cite{hanakata-PRL-121-255304-2018, hanakata-PRR-2-042006-2020}.

\emph{Precursors for 3D assembly.} In compressive 3D
assembly~\cite{zhang2015rogers}, a flat precursor is bonded at selected
anchor points to a prestretched substrate, and releasing the prestretch
buckles it into a 3D mesostructure. The anchors and the substrate are
loading conditions, which, like the clamps of our tensile tests, are
context rather than part of the string, so the cut patterns of the
precursors can be written directly. We measured the layouts from the
top-view precursors given in the Supplementary Information of
Ref.~\cite{zhang2015rogers}. A square divided into four smaller squares
by a cross cut, which forms a pyramid, consists of one cut through the
center and two cracks running in from the anchored edges,
\kstr{H33.5@0,0;K16.5@0;K16.5@0t}. Adding second-order cuts at a
quarter of the side, some of which cross the first-order cut, gives a
90-character string in which the cuts are written as slots.

\emph{Current limitations.} The notation, in its current form,
describes cuts in a sheet with a rectangular outline. Designs whose
outer boundary is itself shaped, such as the circular precursors of
Ref.~\cite{zhang2015rogers} with arc-shaped or serpentine cuts, are
therefore not included in the corpus: their cuts could be written as
polylines, but their outline, a disk with anchor tabs, cannot. Writing
them would require an outline object, which, together with a compact
form for graded and random families, defines the next version of the
notation, discussed in \Sref{sec:conclusions}.

\begin{table*}
\caption{Literature corpus of kirigami designs written in KiriSMILES.
  Length is the number of characters of the string.
  Dimensions are chosen close to those of the cited papers where
  reported, and are otherwise representative of each family.}
\label{tab:corpus}
\begin{ruledtabular}
\begin{tabular}{lll}
Design & Refs. & Length \\
\hline
single slit & \cite{dias-sm-48-9087-2017} & 7 \\
two parallel slits & \cite{dias-sm-48-9087-2017} & 13 \\
lift cell with relief cuts & \cite{dias-sm-48-9087-2017} & 387 \\
pitch actuator cell & \cite{dias-sm-48-9087-2017} & 51 \\
pitch actuator chain & \cite{dias-sm-48-9087-2017} & 78 \\
roll actuator cell & \cite{dias-sm-48-9087-2017} & 106 \\
yaw actuator cell & \cite{dias-sm-48-9087-2017} & 92 \\
parallel slits (staggered) & \cite{shyu-NatMat-14-785-2015, blees2015graphene, isobe2016initial, lamoureux2015solar, yang2018multistable, dias-sm-48-9087-2017} & 25 \\
rotating squares (orthogonal slits) & \cite{rafsanjani2017buckling, cho2014fractal, liu2021wallpaper} & 34 \\
triangular cuts, kirigami skin & \cite{rafsanjani-SR-3-7555-2018} & 61 \\
triangular cuts, kirigami shell (unrolled) & \cite{rafsanjani2019popups} & 55 \\
circular-arc cuts, kirigami skin (polyline approximation) & \cite{rafsanjani-SR-3-7555-2018} & 132 \\
grid of rectangular cuts (ML design) & \cite{hanakata-PRL-121-255304-2018, hanakata-PRR-2-042006-2020} & 54 \\
hierarchical rotating squares, level 2 ($\alpha\alpha$) & \cite{cho2014fractal} & 93 \\
rotating triangles (kagome, open state) & \cite{grima2006rotating, liu2021wallpaper} & 86 \\
multistable star pattern ($3\times3$ cells) & \cite{yang2023transformable} & 342 \\
graded rotating squares (one instance) & \cite{choi2019programming, dang2021theorem} & 674 \\
random link pattern (one realization) & \cite{chen2020topology} & 602 \\
cross-cut square (3D pyramid precursor) & \cite{zhang2015rogers} & 26 \\
second-order cross cuts (3D precursor) & \cite{zhang2015rogers} & 90 \\
\end{tabular}
\end{ruledtabular}
\end{table*}

\section{Simulation engine}
\label{sec:model}
\subsection{Motivation}
\label{sec:model-why}
Having shown that the notation can write the designs of the
literature, we turn from describing a design to computing its
response. The notation describes what is cut, but not how the sheet
responds.
For a design to be useful, whether in an experiment, a theory, or a
data-driven search, its string must be paired with its mechanical
response: how stiff the sheet is, when it buckles, and how it deforms
as it is stretched. In the literature, these responses are computed
with different software, often commercial, with different element
types, meshes, boundary conditions and imperfections, and they are
reported in different forms. The finite element results of
Ref.~\cite{dias-sm-48-9087-2017}, for example, were computed with
COMSOL. Even when two studies simulate the same pattern, their results
are therefore difficult to compare or reuse.

\begin{figure*}
\centering
\includegraphics[width=17.8cm]{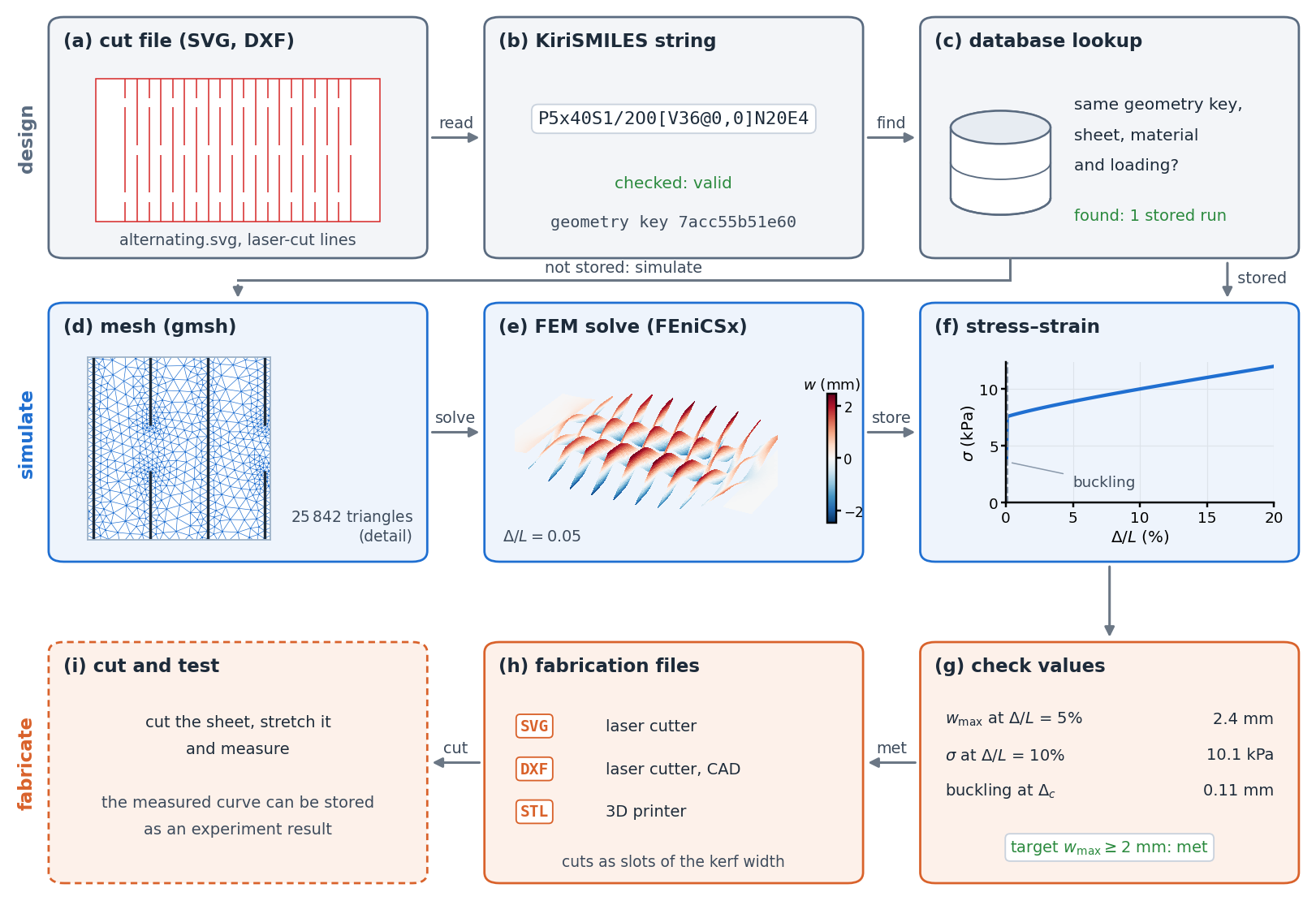}
\caption{The workflow of one design, here the alternating pattern
  \kstr{P5x40S1/2O0[V36@0,0]N20E4} on a $120\times60$~mm PET sheet
  ($h=0.127$~mm). Design (top row): (a)~a laser-cut file of the
  pattern, written by the exporter of the platform, (b)~is read back
  as a string, which is checked and receives its geometry key (the
  imported string lists every slit, but has the same key as the
  lattice form shown); (c)~the store of results is searched for a run
  of the same design, sheet, material and loading. Simulate (middle
  row), only when no such run is stored: (d)~the triangular mesh near
  a few slits, which are lines of duplicated nodes so that their two
  lips can separate (25\,842 triangles in the whole sheet); (e)~the
  deformed sheet at an applied strain $\Delta/L=0.05$, colored by the
  out-of-plane deflection $w$; (f)~the nominal stress $\sigma=F/(Wh)$
  on the pulled end against the applied strain; the flat sheet buckles
  at $\Dc=0.11$~mm (dashed line), after which the slits open out of
  plane and the stress rises slowly. The run is stored, and a later
  lookup returns it without a new solve. Fabricate (bottom row):
  (g)~the stored values are checked against a target, here an example,
  $w_{\max}\geq2$~mm at $\Delta/L=0.05$; (h)~a design that meets it is
  exported as cut files; (i)~the sheet is cut and tested in the
  laboratory (dashed, outside the platform), and the measured curve
  can be stored as an experiment result of the same specimen
  (\Sref{sec:model-database}).}
\label{fig:pipeline}
\end{figure*}

In addition to the notation, we therefore build an open simulation
engine that takes a string directly and returns the deformation of the
sheet. The engine plays the role of a \emph{forward model}: it maps a
design, together with its context (sheet size, thickness, material and
loading), to its physical response, computed in the same way for every
design. It is written with the open-source finite element library
FEniCSx~\cite{baratta-zenodo-10447666-2023}, so that every step, from
the string to the mesh, the equations and the solver settings, can be
inspected and rerun. Because results computed by an engine are only as
good as the engine itself, we validate it in
Secs.~\ref{sec:single-cut}--\ref{sec:shell} against known
results, from the scaling laws of a single cut to the motions of
kirigami actuators~\cite{dias-sm-48-9087-2017} and the pop-ups of a
kirigami shell~\cite{rafsanjani2019popups}. In this section we
describe what the engine does, following the steps of a single run
(\Fref{fig:pipeline}).

\subsection{Geometry and mesh generation}
\label{sec:model-mesh}
A run starts from a design \emph{spec}, a short JSON file that holds
the string together with its context: the sheet size $L\times W$, the
material (Young's modulus $E$, Poisson ratio $\nu$, and thickness $h$),
the mesh sizes, and the loading. The
string is first converted into its pattern of cuts, holes and solids
(\Sref{sec:notation}) and checked for validity
(\Sref{sec:notation-validity}). Only a valid design is meshed.

The sheet is then meshed with gmsh~\cite{geuzaine-IJNME-79-1309-2009}
into straight-sided triangles, using its Frontal--Delaunay algorithm.
The pieces of the pattern enter the mesh in two ways. Zero-width cuts
are embedded in the sheet as lines, so that triangle edges run exactly
along them, and the nodes on each line are then duplicated, one copy
for the triangles on each side, so that the two lips of the cut can
separate; the tips of interior cuts remain single nodes. Slots, holes
and windows are instead removed from the sheet as polygons, and solids
are added back. Slots are also used where cuts meet, for instance in
the T-junctions of rotating squares, where duplicating nodes would not
split the sheet. In both cases the lips of the cuts become boundaries
of the mesh, and they are therefore free (traction-free) edges
without any further condition.

The mesh is graded \emph{a priori}, from the geometry alone. The target
element size is $h_\mathrm{cut}$ along every cut and hole edge,
$h_\mathrm{cut}/2$ at every crack tip, and $h_\mathrm{far}$ elsewhere,
growing linearly between them over a prescribed distance. The fine
elements thus resolve the stress concentration at the tips, the
compressive zones next to the cuts, and the sharp bending at their
lips, while the nearly uniformly stretched sheet away from the cuts is
covered by large elements. Patterns whose pieces are joined by narrow
hinges need small elements only in the hinges, where the strain
concentrates, and not along the rest of each cut. For these, an optional
refinement finds the hinges from the geometry: wherever two features
(cuts, holes, or the edge of the sheet) come closer than a gap $g$
without touching, the midpoint of the neck between them marks a hinge,
and the target size is $h_\mathrm{hinge}$ within $g/2$ of it. For the
star pattern of \Sref{sec:star}, with $h_\mathrm{hinge}=0.1$~mm,
$g=0.8$~mm and $h_\mathrm{cut}=0.5$~mm, this finds 339 hinges and gives
$4.9\times10^4$ triangles, against $1.9\times10^5$ when every cut edge is
meshed at 0.1~mm. For the single cut of
\Sref{sec:single-cut}, with $h_\mathrm{cut}=0.35$~mm and
$h_\mathrm{far}=4$~mm, the graded mesh has about $1.7\times10^4$
triangles, where a uniform mesh of 0.35~mm elements would need about
$3\times10^5$. The mesh is made once, before any load is applied, and
is never changed during a run. The formulation is total Lagrangian:
the mesh describes the flat reference sheet, and the unknowns are the
displacements of its points.

\subsection{Plate and shell models}
\label{sec:model-equations}
We model the sheet as a thin elastic plate of thickness $h$, Young's
modulus $E$ and Poisson ratio $\nu$, with stretching rigidity $Y=Eh$
and bending rigidity $D=Eh^3/[12(1-\nu^2)]$~\cite{landau-lifshitz-elasticity-1986,
  audoly-pomeau-2010}. The engine provides two models of the same
sheet, which differ in how large the rotations may be, and an
alternative membrane law for rubbers.

\emph{F\"oppl--von K\'arm\'an plate.} For moderate rotations, the
unknowns are the in-plane displacement $\mbf{u}(x,y)$ and the
deflection $w(x,y)$. The total energy is
\begin{equation}
  \Pi=\frac12\int \mbf{N}:\bm{\varepsilon}\,dA
     +\frac12\int \mbf{M}:\bm{\kappa}\,dA ,
  \label{eq:fvk-energy}
\end{equation}
with the membrane strain and the curvature
\begin{equation}
  \bm{\varepsilon}=\tfrac12\left(\nabla\mbf{u}+\nabla\mbf{u}^{T}\right)
    +\tfrac12\nabla w\otimes\nabla w ,\qquad
  \bm{\kappa}=\nabla\nabla w ,
  \label{eq:fvk-strain}
\end{equation}
and the plane-stress constitutive laws
\begin{align}
  \mbf{N}&=\frac{Y}{1-\nu^2}\left[(1-\nu)\,\bm{\varepsilon}
           +\nu\,(\mathrm{tr}\,\bm{\varepsilon})\,\mbf{I}\right],\\
  \mbf{M}&=D\left[(1-\nu)\,\bm{\kappa}
           +\nu\,(\mathrm{tr}\,\bm{\kappa})\,\mbf{I}\right].
\end{align}
The in-plane displacement and the deflection are both approximated by
quadratic (P2) Lagrange elements.

\emph{Kirchhoff--Love shell.} The rotations of the multi-cut actuators
of \Sref{sec:actuators} reach tens of degrees, beyond the range of the
F\"oppl--von K\'arm\'an approximation. For these we use a geometrically
exact Kirchhoff--Love shell of the initially flat sheet. The unknown is
the full three-dimensional displacement $\mbf{u}$ of the reference
point $\mbf{X}=(x,y,0)$, which moves to $\bm{\varphi}=\mbf{X}+\mbf{u}$.
The membrane strain is the Green--Lagrange strain and the bending
strain is measured with the unit normal $\mbf{n}$ of the deformed
surface,
\begin{gather}
  \mbf{E}=\tfrac12\left(\nabla\bm{\varphi}^{T}\nabla\bm{\varphi}-\mbf{I}\right),\qquad
  K_{\alpha\beta}=\bm{\varphi}_{,\alpha\beta}\cdot\mbf{n},
  \label{eq:kl-strain}\\
  \mbf{n}=\frac{\bm{\varphi}_{,1}\times\bm{\varphi}_{,2}}
              {|\bm{\varphi}_{,1}\times\bm{\varphi}_{,2}|},
\end{gather}
and the energy and constitutive laws are those of
\Eqref{eq:fvk-energy}, with $\mbf{E}$ and $\mbf{K}$ in place of
$\bm{\varepsilon}$ and $\bm{\kappa}$, a St Venant--Kirchhoff material.
The displacement is again approximated by P2 elements.

\emph{Neo-Hookean membrane.} For rubber sheets modeled as neo-Hookean
in the original work, such as the star pattern of \Sref{sec:star}, the
membrane energy of the shell, and of its in-plane mode, can instead be
that of a compressible neo-Hookean material written in the in-plane
stretches,
\begin{equation}
  \psi=h\left[\frac{\mu}{2}\left(\mathrm{tr}\,\mbf{C}-2-2\ln J\right)
       +\frac{\lambda'}{2}\,(\ln J)^2\right],
  \label{eq:neo-hookean}
\end{equation}
where $\mbf{C}=\nabla\bm{\varphi}^{T}\nabla\bm{\varphi}$ is the
right Cauchy--Green tensor of the surface, $J=\sqrt{\det\mbf{C}}$ the
change of area, $\mu=E/[2(1+\nu)]$ the shear modulus, and
$\lambda'=E\nu/(1-\nu^2)$. With these constants the law reduces to the
plane-stress law above at small strain, and its energy grows without
bound as $J\to0$. The membrane stress is
$\mbf{S}=h\left[\mu\left(\mbf{I}-\mbf{C}^{-1}\right)+\lambda'\ln J\,\mbf{C}^{-1}\right]$.
It is a two-dimensional law, which does not follow the change of
thickness, rather than the plane-stress reduction of a three-dimensional
neo-Hookean solid. The bending energy is unchanged. On the star pattern
at $\Delta/L=0.02$, the two laws give forces within 1.5\% of each
other. The St Venant--Kirchhoff law remains
the default, and all runs except those of \Sref{sec:star} use it. On the single
cut, where both the plate and the shell apply, their largest
deflections agree to within 1\% up to $\dz\approx3$~mm and 4\% up to
$\dz\approx5.5$~mm, but the plate overestimates larger deflections as
the rotations grow: at $\Delta/W=0.1$ the shell deflects 38\% less
(Appendix~\ref{app:fvk-kl}).

\emph{Bending with Lagrange elements.} The bending energy contains
second derivatives of the deflection, so a conforming discretization
would need elements whose slopes are continuous across element edges.
Instead, we use the $C^0$ interior penalty
method~\cite{engel-CMAME-191-3669-2002, brenner-JSC-22-83-2005}, which
keeps the standard continuous elements and penalizes the jump of the
normal slope across every interior edge $e$. For the plate, the
bending energy becomes
\begin{multline}
  \frac12\sum_{T}\int_T \mbf{M}:\bm{\kappa}\,dA
  +\sum_{e}\int_e\Big(-\langle M_{nn}\rangle\,
     [\![\partial_n w]\!]\\
  +\frac{\alpha D}{2h_e}\,[\![\partial_n w]\!]^2\Big)\,ds ,
  \label{eq:cip}
\end{multline}
where $[\![\partial_n w]\!]$ is the jump of the normal slope,
$\langle M_{nn}\rangle$ the average normal bending moment, $h_e$ the
size of the elements next to the edge, and $\alpha=10$ the penalty
parameter. The shell uses the same construction, with the component of
the jump of the tangent vector $\partial_n\bm{\varphi}$ along the
surface normal, the kink between two elements, in place of the jump of
the slope. On the single cut, the critical force changes by
0.8\% when $\alpha$ is quadrupled (Appendix~\ref{app:convergence}). Since the cut lips are
boundaries of the mesh, no penalty acts across them, and the sheet can
fold freely along the cuts.

\subsection{Loading and boundary conditions}
\label{sec:model-loading}
The sheet is stretched by a displacement $\Delta$ along $x$. Three
loading modes are provided (Table~\ref{tab:loading}). In the default,
clamped mode, which follows the experiments and simulations of
Ref.~\cite{dias-sm-48-9087-2017}, the end $x=0$ is fixed, the end
$x=L$ is displaced by $(\Delta,0,0)$, and neither end may rotate. The
condition of no rotation, $\partial_n w=0$ for the plate and
$\partial_n\bm{\varphi}=\mbf{n}_\mathrm{ref}$ for the shell, where
$\mbf{n}_\mathrm{ref}$ is the in-plane unit normal of the end in the
flat sheet, involves a derivative of the unknown and is imposed weakly, with
Nitsche~\cite{nitsche-AMSUH-36-9-1971} terms of the same form as the
edge terms of \Eqref{eq:cip}. The roller mode lets the ends slide
across the pull and rotate, the analog of uniaxial stress, and the
biaxial mode stretches the sheet equally along $x$ and $y$. In each
mode the deflection can also be suppressed everywhere; the bending
energy is then dropped, and the model becomes a plane-stress membrane,
the analog of the in-plane calculations commonly used for
rotating-unit kirigami, which cannot buckle. These modes are compared
on rotating squares in \Sref{sec:rotating-squares}.

\begin{table*}
\caption{Loading modes of the simulation engine. The sheet is
  stretched by $\Delta$ along $x$; the free edges of the sheet and the
  lips of the cuts are traction free in every mode.}
\label{tab:loading}
\begin{ruledtabular}
\begin{tabular}{lll}
Mode & In plane & Out of plane \\
\hline
clamped (default) & $x=0$ fixed; $x=L$ displaced by $(\Delta,0)$
  & $w=0$ and no rotation at both ends \\
roller & ends move only along $x$, by 0 and $\Delta$; one point pinned in $y$
  & $w=0$ at both ends, free to rotate \\
biaxial & $x=0,L$ by $\mp\Delta/2$ along $x$; $y=0,W$ by $\mp\Delta W/(2L)$ along $y$
  & $w=0$ on all edges, free to rotate \\
in plane (any mode) & as above & $w=0$ everywhere, no bending energy \\
\end{tabular}
\end{ruledtabular}
\end{table*}

The force on the pulled end is computed from the virtual work of the
internal forces against the displacement field $\mbf{v}=(x/L,0)$,
which equals the reaction force at equilibrium. All quantities are in mm,
MPa and N. Unless stated otherwise, the material is the PET of
Ref.~\cite{dias-sm-48-9087-2017}, with $E=3.5$~GPa, $\nu=0.38$ and
$h=0.127$~mm.

\subsection{In-plane, buckling, and post-buckling analyses}
\label{sec:model-analyses}
A run proceeds in three steps, each of which is also available on its
own.

\emph{In-plane solve.} The linear plane-stress problem of the flat
sheet under a unit displacement gives the membrane stress
$\hat{\mbf{N}}$ and the initial stiffness $k$, the force per unit
$\Delta$. In a sheet with cuts, this stress is compressive in places,
for instance next to the middle of a slit.

\emph{Linear buckling.} The flat sheet buckles when the compressive
part of the membrane stress releases more energy than bending costs.
Since the stress is proportional to $\Delta$, the critical
displacements $\lambda$ are the eigenvalues of
\begin{equation}
  \mbf{K}_b\,\bm{\phi}=\lambda\,\bigl[-\mbf{K}_g(\hat{\mbf{N}})\bigr]\,\bm{\phi},
  \label{eq:buckling}
\end{equation}
where $\mbf{K}_b$ is the bending stiffness matrix of
\Eqref{eq:cip} and $\mbf{K}_g(\hat{\mbf{N}})$ the geometric stiffness
matrix, from $\int\hat{\mbf{N}}:(\nabla w\otimes\nabla\delta w)\,dA$.
The smallest positive eigenvalue is the buckling threshold $\Dc$, its
eigenvector $\bm{\phi}_1$, normalized so that its largest value is one,
is the buckling mode, and the critical force
is $\Fc=k\Dc$. \Eqref{eq:buckling} is solved with
SLEPc~\cite{hernandez-TOMS-31-351-2005}. This analysis takes seconds,
and gives a quick estimate of the stiffness and the threshold of a
design. It is always computed for the clamped plate; for the roller and
biaxial modes, the resulting threshold and mode serve only to start the
nonlinear solve.

\emph{Post-buckling.} The full nonlinear problem is then solved under
increasing $\Delta$. Past $\Dc$, a perfectly flat sheet stays on the
unstable flat branch, so the buckling mode is used to break the
symmetry: as a small geometric imperfection of amplitude $10^{-3}h$
for the plate, or as a small transverse load in the shape of the mode
for the shell. At the first step past $\Dc$, the solve is started from
the buckled shape $\frac12\sqrt{\ell(\Delta-\Dc)}\,\bm{\phi}_1$, the
amplitude suggested by the scaling of \Sref{sec:single-cut}, where
$\ell$ is a length of the pattern (the cut length $b$ for a single
cut). The displacement is applied in steps, with a first step at
$\Dc/2$ and then geometrically spaced steps from $1.05\,\Dc$ to the
largest displacement, or, for responses without a buckling threshold
such as in-plane mechanisms, in equal steps; each step is solved by Newton's method, with
the linear systems factorized by MUMPS~\cite{amestoy-SIMAX-23-15-2001}.
When Newton's method fails to converge, the step is halved. The first
buckling mode is used throughout. Its two signs, with the deflection up
or down, are equally valid, and the sign can be chosen in the spec.

\emph{Outputs.} Each run records the force against $\Delta$, the
largest deflection, and the full displacement field at every step,
from which the deformed sheet is drawn [\Fref{fig:pipeline}(e)] and
animations are made. Pairs of probe points written in the spec give the
tilt and the in-plane rotation of chosen parts of the sheet, such as
the leaf of a yaw actuator. A local material strain, the largest
principal membrane strain plus $h/2$ times the curvature, is computed
on every element. At the tips of cuts, where the elastic field is
singular, this strain depends on the mesh, so we use it to rank
designs rather than as a prediction of failure.

\subsection{Implementation}
\label{sec:model-software}
The engine is built on FEniCSx~0.9, the current generation of the
FEniCS Project. The energies are written in its Unified Form
Language~\cite{alnaes-TOMS-40-9-2014}, which FEniCSx compiles into
finite element code, and are assembled and solved with its core
library, DOLFINx~\cite{baratta-zenodo-10447666-2023}, using PETSc for
the linear algebra. The engine runs in the official
DOLFINx container, so that it can be installed with one command, and
it is driven by the same spec from a command-line interface, a Python
interface, a local web application, and the server of the platform
described next (\Sref{sec:model-server}). A typical run on a laptop takes seconds
for the buckling analysis and minutes for the post-buckling ramp, for
the meshes of $10^4$ to $2\times10^5$ triangles used in this paper.

Designs can also be exchanged with other tools. A string can be
exported as a laser-cut file (SVG or DXF) or a 3D-printing model (STL);
a cut file can be imported as a string, so that a design that exists
only as a file receives an identity and can be checked, stored, and
compared; and the mesh can be exported for other finite element codes,
so that the same design can be simulated elsewhere on the same
discretization (Appendix~\ref{app:io}), or as a model for the MuJoCo
robotics simulator, for robot learning and large studies
(\Sref{sec:mujoco}). Together with the store of results, these
exports close the loop from a design to a specimen
[\Fref{fig:pipeline}, bottom row]: the stored response of a design is
checked against a target, the design is exported for cutting, and the
measured response can be stored next to the simulated one.

\subsection{A platform for users and agents}
\label{sec:model-server}
\begin{figure}
\includegraphics[width=8.6cm]{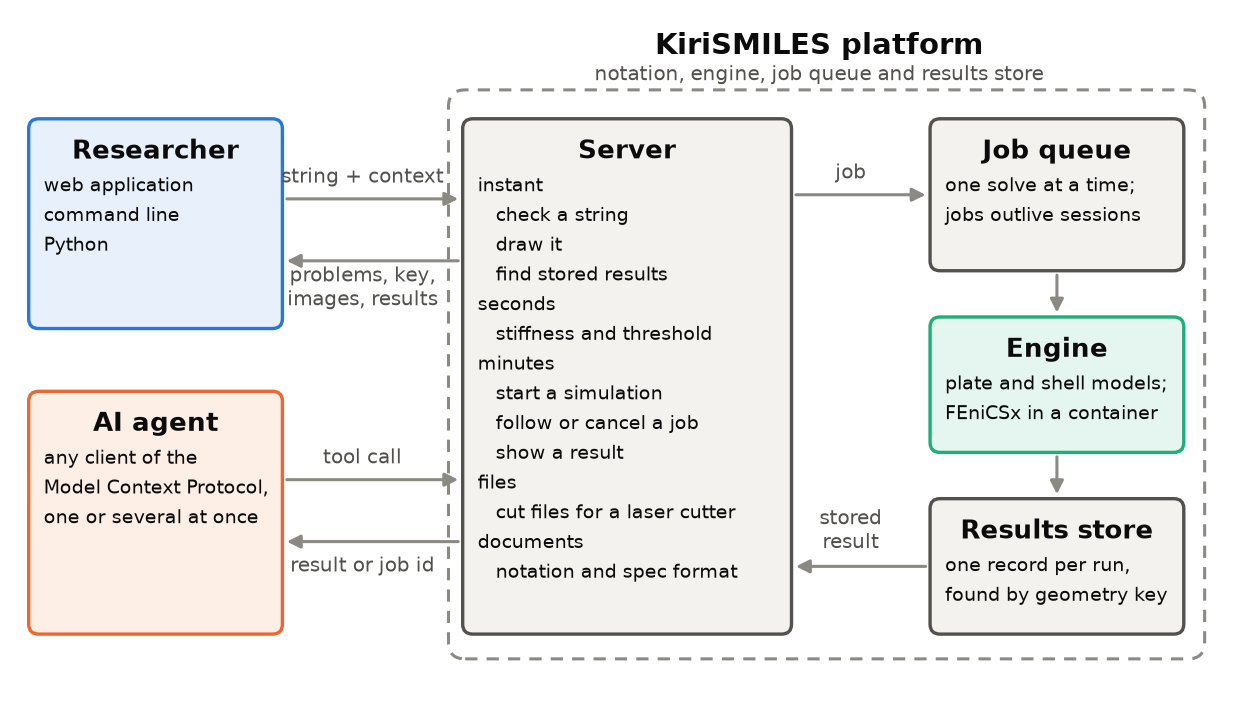}
\caption{The KiriSMILES platform (dashed frame). A researcher
  (through the web application, the command line or Python) or an AI
  agent (through the Model Context Protocol) sends a string with its
  context, namely sheet size, material and loading, to the server of
  the platform. Instant operations (checking and drawing a
  string, finding stored results) and the linear analysis are answered
  directly; a full simulation returns a job identifier, is queued, and
  is solved by the engine, one job at a time. Every run
  is stored and can be found by the geometry key of its design, so that
  a design that was already simulated is returned without a new solve.}
\label{fig:server}
\end{figure}

A string is short enough to be typed, and also short enough to be
written by a program. The notation and the engine, together with a job
queue and a store of results, therefore form a platform that people
and software, in particular AI agents built on large language models,
use through the same operations (\Fref{fig:server}). Its entry point is
a server, which follows the Model Context
Protocol~\cite{anthropic2024mcp}, an open standard for connecting such agents to external
tools, so that it is not tied to any one model or vendor. It can run as
a local process for a single client, or as a service on a trusted local
network that stays up and serves several clients at once.

The operations offered by the server are organized by their cost. Checking a
string, drawing it, and looking up stored results are instant. The
check returns the same located messages as in
\Sref{sec:notation-validity}, for example the position of a ligament
that is too narrow, together with the canonical string and the geometry
key, so that an agent can correct a design before any computation is
spent on it. The linear analysis, which gives the stiffness and the
buckling threshold, takes seconds and is answered directly. A full
simulation takes minutes; the server returns a job identifier at once,
and the client asks later for the state of the job and for its result.
Jobs are queued and solved one at a time, each is recorded on disk, and
a job keeps running if the client that started it disconnects. The
server also provides the description of the notation and of the spec
as documents, so that an agent can learn the notation from the server
itself.

Results are stored under the geometry key of the design
(\Sref{sec:notation-identity}). Before a simulation is queued, the
server looks for a completed run of the same design with the same
sheet, material, mesh, boundary conditions and loading, and returns it
if there is one. Two clients that write the same design in different
ways therefore share one computation; this is where the identity
defined in \Sref{sec:notation-identity} becomes useful in practice. We do not
evaluate agent-driven design in this paper; the platform is the
infrastructure on which such studies can be built.

\emph{Scope of the present version.} The platform is intended to run
locally: on a researcher's own computer, or on a machine shared by a
small group that trusts one another. Every user can do everything,
results are kept as files on one disk, and one machine both answers
questions and runs the simulations. These choices keep the software
simple to install and to inspect, but they do not suit a public
service. A shared platform for the whole community, in the spirit of
the Materials Project~\cite{jain-APLMater-1-011002-2013} or the
Protein Data Bank~\cite{berman-NAR-28-235-2000}, would need a different
design: accounts and roles that decide who may submit simulations,
contribute results, or curate them; a database built for many users,
with a record of where each result came from; separate machines for
answering queries and for running simulations, so that one does not
slow the other; and copies of the data, so that nothing is lost when a
machine fails. Such a service is a matter for an institution or a
consortium rather than for a single group. What it would share with
the present version, and what this work provides, are the notation,
the identity of a design, and the operations through which people and
agents use it.

\subsection{Records for a kirigami database}
\label{sec:model-database}
A store of runs keyed by design is enough for one group, but it is not
yet a database that others can query, add to, or learn from. For that,
what is cut, what it is cut from, and what was measured on it must be
kept apart, because each is shared differently: one design is cut from
many sheets, and one sheet is simulated and tested in many ways. We
therefore describe every entry by four kinds of record, each a JSON
document with a fixed and versioned schema (Table~\ref{tab:records}). The
split follows the one used by materials
databases~\cite{jain-APLMater-1-011002-2013}, in which a structure,
the calculations made on it, and the properties derived from them are
separate documents linked by identifiers.

\begin{table}
\caption{The four records of a KiriSMILES database. Arrows give the
  links between them; a design has many specimens, and a specimen many
  results. Only the design is free of units.}
\label{tab:records}
\begin{tabular}{@{}ll@{}}
\hline\hline
Record & Contents \\
\hline
Design & \parbox[t]{6.6cm}{\raggedright{}canonical string (or, for patterns the
  notation cannot yet write, a generator and its parameters); whether
  its cuts must be slots; references to the source} \\[2.4em]
Material & \parbox[t]{6.6cm}{\raggedright{}constitutive law, $E$, $\nu$, density, and
  the smallest physical length of the material, such as the lattice
  spacing of a 2D crystal} \\[2.4em]
Specimen & \parbox[t]{6.6cm}{\raggedright{}$\to$ design, $\to$ material; unit of
  length; flat sheet ($L\times W$) or cylinder; thickness $h$; kerf;
  geometry key; dimensionless descriptors} \\[2.4em]
Result & \parbox[t]{6.6cm}{\raggedright{}$\to$ specimen; simulation, experiment, or
  digitized curve; loading and boundary conditions; method, settings
  and code version; links to the raw data; properties, dimensional and
  dimensionless; provenance} \\[3.6em]
\hline\hline
\end{tabular}
\end{table}

The design record is the string alone. It carries no unit and no sheet,
in line with \Sref{sec:notation-sheet}, and its identifier is a hash of
the canonical string, so that the same design written twice receives
the same identifier. Everything that turns a design into an object
that can be cut and tested belongs to the specimen: the unit, the size
and shape of the sheet, its thickness and material, and the kerf. The
kerf plays a dual role. The width of a cut is part of the design when
it is chosen as geometry, as for the wide slots and holes of
\Sref{sec:notation-pieces}, and it stays in the string. The width left
by the cutting tool, by contrast, is a property of fabrication: the same
pattern can be cut by a laser that leaves 0.1~mm or by one that leaves
0.2~mm. A kerf shared by every cut is therefore moved from the string to
the specimen, and the design keeps only the fact that its cuts must be
slots, which is a matter of topology where cuts meet. The
specimen also stores dimensionless descriptors, such as $L/W$, the
ratio $h/\delta_{\min}$ of thickness to the width $\delta_{\min}$ of
the narrowest ligament, and $w_\mathrm{k}/\delta_{\min}$ for a kerf of
width $w_\mathrm{k}$. These ratios, rather than
lengths in millimeters, are what decide the mechanics
(\Sref{sec:notation-sheet}), and they are what makes records from
sheets of different sizes comparable.

A result is one simulation or one experiment on one specimen
(\Fref{fig:record}). It records the loading and the boundary conditions,
the method with its settings and the version of the code and of the
software environment, links to the raw data such as force--displacement
curves and deformed shapes, and the properties derived from them, each
with a unit and, where possible, in dimensionless form, for example the
effective modulus $E_\mathrm{eff}/E$ or the critical strain
$\Dc/L$. Curves digitized from published figures are results of
their own kind, marked as approximate and linked to the publication
and figure they come from, so that a comparison between a new
simulation and a published experiment is a query over two results of
the same design rather than a separate study.

Raw data are linked rather than stored in the records, since a
deformation history of a few tens of megabytes would dwarf the record
itself. Each link gives the path of the file, its size and SHA-256
checksum, so that a copy can be checked against the original, and, for
array files, the name, shape, data type, and meaning of every array,
so that the content is known without opening the file. A link can also
carry the address of an archived copy, so that the records keep
pointing to the data once they are published.

\begin{figure}
\footnotesize
\begin{verbatim}
specimen: {
 "specimen_id": "ks-d266167e50b9",
 "design_id":   "kd-7e68db590bb2",
 "unit": "mm",
 "geometry": {"type": "flat",
              "L": 50.0, "W": 42.0},
 "thickness": 2.3,
 "material_id": "km-c4d471530a36",
 "kerf": 0.2,
 "geometry_key": "c738dafd2343",
 "dimensionless": {"L_over_W": 1.19,
   "h_over_min_ligament": 4.22,
   "kerf_over_min_ligament": 0.37}}
result: {
 "result_id": "kr-2d1aaaf12bc8",
 "specimen_id": "ks-d266167e50b9",
 "kind": "simulation",
 "loading": {"type": "biaxial",
   "boundary": "biaxial", "in_plane": true,
   "max_strain": 0.5, "steps": 50},
 "method": {"engine": "kirigami",
   "model": "Kirchhoff-Love shell",
   "membrane_law": "neo_hookean",
   "mesh": {...}, "code_version": null},
 "data": {"history": {
   "path": ".../history.npz",
   "format": "npz", "bytes": 17727706,
   "sha256": "5de2543ee353...",
   "arrays": {
    "U": {"shape": [50, 27823, 3],
     "dtype": "float32",
     "description": "displacement
       of every node per step (mm)"},
    ...}}},
 "properties": {
   "stiffness": {"value": 0.0642,
                 "unit": "N/mm"},
   "strain_final": {"value": 0.5,
                    "unit": "1"}},
 "provenance": {"created": "2026-11-13",
   "approximate": false}}
\end{verbatim}
\caption{A specimen and one of its results, abbreviated: the
  multistable star of \Sref{sec:star}, cut from an elastomer sheet and
  stretched biaxially. The design they refer to holds only the canonical
  string, without the kerf of 0.2~mm; the material holds $E$, $\nu$ and
  the constitutive law. This run predates the recording of the code
  version, which is therefore missing. Identifiers are hashes of the
  content, so that rebuilding the database from the same sources gives
  the same identifiers.}
\label{fig:record}
\end{figure}

These records are designed with the two uses that motivate the notation in mind.
For a surrogate model, the input is a design, given as a string or as
descriptors computed from it, together with the dimensionless
parameters of the specimen, and the output is a set of dimensionless
properties. Because the design identifier does not depend on the sheet,
the thickness or the kerf, the data can be split for training and
testing by design, so that variants of one pattern never appear on both
sides of the split and inflate the apparent accuracy of the model. For
inverse design, the search runs over strings, while the specimen fixes
what is available: the sheets at hand, their material, and the kerf of
the cutting tool. In the present version, the records are produced by a
converter from the stored runs, written into one JSON file each and an
index in SQLite, and checked against the schema; their natural
extension is the shared service discussed above, with contributions
from experiments as well as simulations.

\section{Buckling and post-buckling of a single cut}
\label{sec:single-cut}
With the engine in place, we validate it against known results, in
order of increasing complexity, before using it on designs for which no
theory exists. The simplest test is a sheet with a single cut. A
straight cut of length $b$ is placed at the center of a sheet of length
$L$ and width $W$, parallel to the clamped ends, and the sheet is
stretched by $\Delta$ perpendicular to the cut. Although the sheet is
pulled, it buckles out of plane above a small threshold, and the cut
opens into a three-dimensional shape [\Fref{fig:snapshots-single}].
This problem was analyzed in Ref.~\cite{dias-sm-48-9087-2017}, which
derived two scaling laws, one for the buckling threshold and one for
the amplitude of the buckled shape, and tested them against
experiments on PET sheets, finite element simulations, and molecular
dynamics simulations of graphene. We first summarize the argument,
and then test it with the engine. The purpose of this section is to
verify the engine against a known result, and to show how editing a
string turns into a systematic study; the detailed analysis is given
in Appendix~\ref{app:single-cut}. Unless stated otherwise, the sheet
is $L\times W=182\times100$~mm, as in
Ref.~\cite{dias-sm-48-9087-2017}, which writes the width as $w$.

\subsection{Scaling theory}
\label{sec:single-cut-theory}
The argument of Ref.~\cite{dias-sm-48-9087-2017} has two steps: an
in-plane step, in which the sheet only stretches, and an out-of-plane
step, in which the compression along the cut is relieved by bending.

\emph{In-plane state.} Stretching opens the cut in mode~I. For a cut of
length $b$ in a plate under a uniform tension $T$, the stress intensity
factor is $K_I=T\sqrt{\pi b/2}$, and the stress at a distance $r$ from
the tip is $\sigma=K_I/\sqrt{2\pi r}$. Far from the cut, the tension
approaches its average value $T\sim E\Delta/W$, and the tip radius is of
the order of the thickness, $r\sim h$, so that
$\sigma\sim E(\Delta/W)(b/h)^{1/2}$. The stretching energy
$\mathcal{U}_s\sim h(\sigma^2/E)LW$ is then
\begin{equation}
  \mathcal{U}_s\sim E\,\frac{\Delta^2}{W}\,bL .
  \label{eq:sc-stretch}
\end{equation}
Minimizing $\mathcal{U}_s$ minus the work $E\gamma^{(0)}LW\Delta$ done
by the applied displacement, where $\gamma^{(0)}$ is the lateral strain
of the sheet, gives its lateral contraction,
\begin{equation}
  \Delta_\perp\equiv\gamma^{(0)}W\sim\frac{b\,\Delta}{W},
  \label{eq:sc-lateral}
\end{equation}
Physically, the stretched
sheet contracts sideways, and the material next to the cut, which
carries no tension across it, is compressed along the cut. This is the
lens-shaped compressive zone of \Fref{fig:single-cut}(a).

\emph{Buckling of the cut.} The compressed edge of the cut behaves like
a beam of length $b$. Treating it as one-dimensional, with arc length
$s$ along the cut and deflection $\delta(s)$, its energy is
\begin{equation}
  \mathcal{U}=\frac{bhE}{2}\int ds\left[\gamma^2+h^2\delta''^2\right],
  \qquad \gamma\approx\gamma^{(0)}+\frac{\delta'^2}{2},
  \label{eq:sc-beam}
\end{equation}
which balances the stretching and the bending of the edge. Minimizing it
gives an amplitude that grows from a threshold like that of an Euler
beam,
\begin{equation}
  \dz\sim\sqrt{b}\,\sqrt{\Delta_\perp-\Delta_\perp^{\rm c}},\qquad
  \frac{\Delta_\perp^{\rm c}}{b}\sim\frac{B}{b^2Y}=\left(\frac{h}{b}\right)^2 ,
  \label{eq:sc-amplitude}
\end{equation}
where $\dz$ is the largest deflection, and the critical compression
$\Delta_\perp^{\rm c}\sim h^2/b$ follows from the ratio of the bending rigidity $B\sim Eh^3$ to the
stretching rigidity $Y=Eh$. Inserting \Eqref{eq:sc-lateral} into
\Eqref{eq:sc-amplitude} gives
\begin{equation}
  \left(\frac{\dz}{b}\right)^2\sim\frac{\Delta}{W}
  -\mathcal{O}\!\left(\frac{h}{b}\right)^2 .
  \label{eq:sc-scaling}
\end{equation}
Far above the threshold, the amplitude of the buckled cut therefore
depends only on the geometry, $b$, $W$ and $\Delta$, and not on the
thickness or the material. This is why the same law describes PET
sheets and graphene, over six orders of magnitude in
thickness~\cite{dias-sm-48-9087-2017}. The two equations also give the
applied displacement $\Dc$ at which the sheet buckles: the compression
$\Delta_\perp\sim b\Delta/W$ reaches $\Delta_\perp^{\rm c}\sim h^2/b$ when
\begin{equation}
  \Dc\sim\frac{W}{b}\,\frac{h^2}{b} .
  \label{eq:sc-threshold}
\end{equation}
Ref.~\cite{dias-sm-48-9087-2017} normalized the critical force by the
characteristic force $Eh\,h^2/b$, writing $h^2/b$ as $\Delta_c$. We use
the same normalization for comparison, but keep $\Dc$ for the applied
displacement at buckling, as in \Sref{sec:model-analyses}, and return to
\Eqref{eq:sc-threshold} below.

\emph{Approximations of the argument.} The derivation above is a scaling
argument, and several of its steps are approximations, made explicitly
in Ref.~\cite{dias-sm-48-9087-2017}:
(i)~the stress intensity factor is that of a cut in an \emph{infinite}
plate under uniform tension, without the finite-width corrections that
become large as $b/W\to1$;
(ii)~the tension is estimated as $T\sim E\Delta/W$, assuming by
Saint-Venant's principle that the stress approaches its average within
a distance of order $W$ from the cut, so that the sheet length does not
enter;
(iii)~the radius of curvature at the tip of the cut is taken to be of
the order of the thickness, $r\sim h$;
(iv)~the stretching energy is estimated by assigning the stress near the
cut to the whole area $LW$ of the sheet, and the bending energy is
neglected in the in-plane step;
(v)~the out-of-plane step reduces the problem to the one-dimensional
buckling of the free edge of the cut, a beam of length $b$ with a single
compressive strain $\gamma^{(0)}$, with the bending rigidity written as
$B\sim Eh^3$ and the geometric nonlinearity kept to the order
$\delta'^2/2$ of moderate rotations;
(vi)~only the symmetric mode is considered.
Each relation therefore holds up to a numerical prefactor, which the
argument does not determine and which may depend on the aspect ratios
$b/W$ and $L/W$. The simulations below measure these prefactors.

\subsection{Simulation results}
\label{sec:single-cut-results}
\begin{figure*}
\centering
\includegraphics{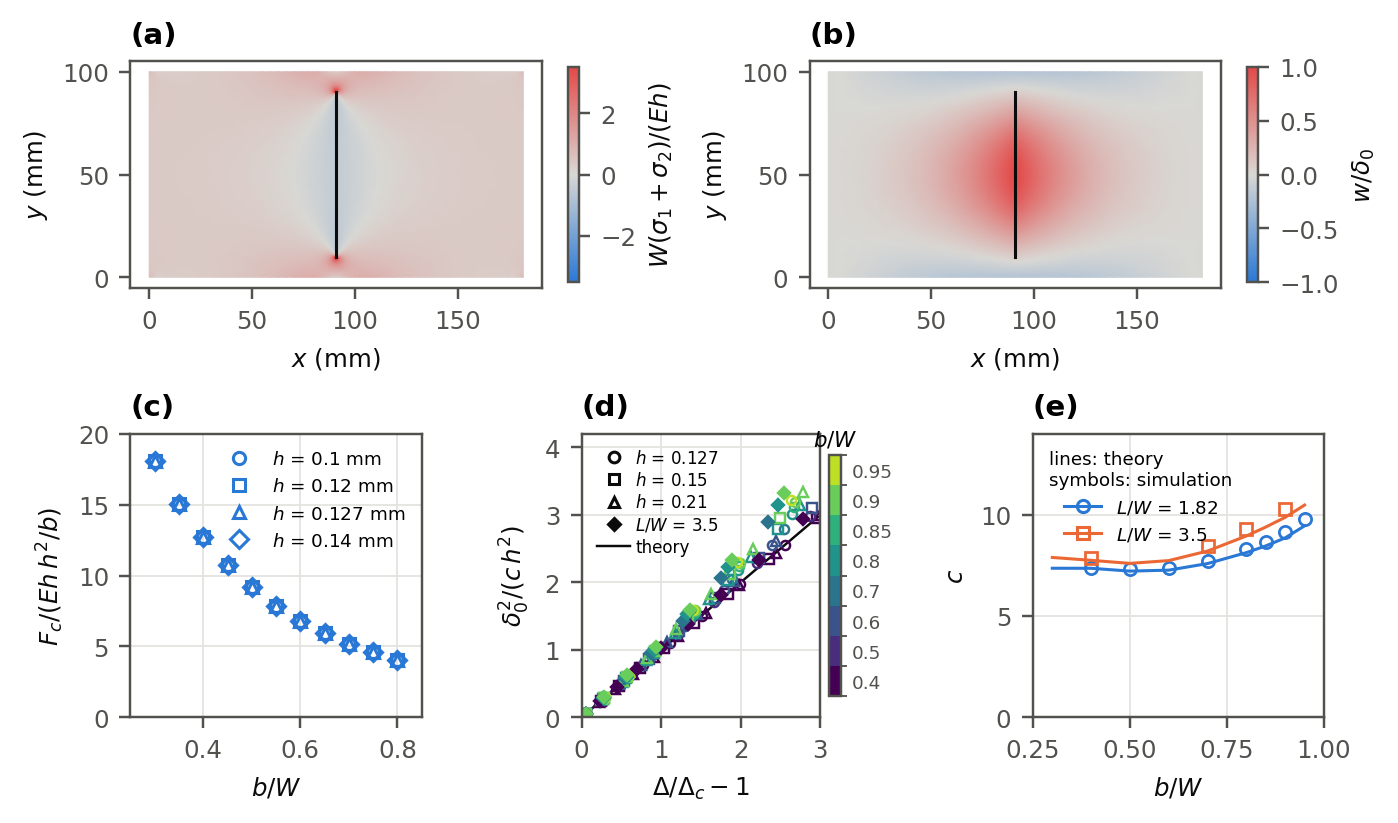}
\caption{A single cut of length $b$ in a PET sheet ($E=3.5$~GPa,
  $\nu=0.38$) of width $W=100$~mm under uniaxial stretching with clamped
  ends; the sheet length is $L=182$~mm ($L/W=1.82$) unless stated
  otherwise. (a)~In-plane stress
  before buckling for $b=80$~mm, $h=0.127$~mm: the sum of the
  principal stresses divided by the stress scale $E\Delta/W$ of
  \Sref{sec:single-cut-theory}, at $\Delta=h$. The cut (black line)
  carries a compressive zone (blue) on both sides and tension at its tips
  (red); the color range is clipped at $\pm3.5$, while the values at the
  tips reach $-7.7$ and $18$. (b)~The first buckling mode, normalized by
  its largest value $\dz$. Both sides of the cut deflect together, and
  the sheet deflects the opposite way, by up to $0.2\,\dz$, at the free
  edges beyond the tips. (c)~Critical force normalized by $Eh\,h^2/b$, as in
  Ref.~\cite{dias-sm-48-9087-2017}, for $h=0.1$, 0.12, 0.127 and
  0.14~mm and $b/W=0.3$ to 0.8 in steps of 0.05. (d)~Post-buckling
  amplitude of every run near the threshold, in the variables of
  \Eqref{eq:sc-koiter}: $\dz^2/(c\,h^2)$ against $\Delta/\Dc-1$, one
  symbol per load step for $\Delta\le4\Dc$, with the threshold $\Dc$ and
  the coefficient $c$ of each sheet computed from linear solves. The
  line is \Eqref{eq:sc-koiter}, without fitted parameters. Open symbols:
  $L/W=1.82$, with $b/W=0.4$, 0.5, 0.6, 0.7, 0.8, 0.85, 0.9 and 0.95
  (color) for $h=0.127$~mm and, for $b/W=0.4$, 0.6, 0.8 and 0.9, also
  $h=0.15$ and 0.21~mm. Filled diamonds: $L=350$~mm ($L/W=3.5$),
  $h=0.127$~mm, $b/W=0.4$, 0.7, 0.8 and 0.9. (e)~Theory against
  simulation for the coefficient $c$ of \Eqref{eq:sc-koiter}. Lines: $c$
  from the linear solves, for $L/W=1.82$ and 3.5 and $b/W=0.3$ to 0.95.
  Symbols: the nonlinear runs of (d) with $h=0.127$~mm, where $c$ is
  measured as $\dz^2/[h^2(\Delta/\Dc-1)]$ at $\Delta=1.3\,\Dc$.}
\label{fig:single-cut}
\end{figure*}

We simulate the single cut with the F\"oppl--von K\'arm\'an model,
whose rotations stay moderate here, using the PET of
Ref.~\cite{dias-sm-48-9087-2017} ($E=3.5$~GPa, $\nu=0.38$) and the
clamped loading of Table~\ref{tab:loading}. The mesh has
$h_\mathrm{cut}=0.35$~mm and $h_\mathrm{far}=4$~mm; the critical force
changes by less than 0.3\% when the elements are made finer
(Appendix~\ref{app:convergence}). We use the same ranges of thickness
and cut length as the simulations of Ref.~\cite{dias-sm-48-9087-2017}:
$h=0.1$ to $0.14$~mm and $b/W=0.3$ to $0.8$ for the buckling threshold,
and $h=0.127$, $0.15$ and $0.21$~mm for the post-buckling amplitude,
which we extend to cut lengths from $b/W=0.4$ to 0.95; all values are
listed in the caption of \Fref{fig:single-cut}.

\emph{In-plane state.} It can be seen from the stress field before
buckling [\Fref{fig:single-cut}(a)] that the two features assumed by
the theory are indeed present: tension concentrated at the tips of the cut, and a lens-shaped
compressive zone on both sides of it. The cut also softens the sheet:
for $b/W=0.8$ the initial stiffness is 51\% of that of the uncut sheet,
$EhW/L$, and for $b/W=0.3$ it is 94\%.

\emph{Buckling mode.} We find that the first buckling mode
[\Fref{fig:single-cut}(b)] is symmetric about the cut: both of its sides deflect in the same
direction, with the largest deflection at the middle of the cut, as
assumed in Ref.~\cite{dias-sm-48-9087-2017}. The second mode, in which
the two sides deflect in opposite directions, requires 1.60 times the
displacement of the first for $b/W=0.8$, so the symmetric mode is the
one selected under increasing load.

\emph{Critical force.} \Fref{fig:single-cut}(c) shows the critical
force normalized as in Ref.~\cite{dias-sm-48-9087-2017}. It decreases
from 18.1 at $b/W=0.3$ to 4.1 at $0.8$, close to the curve of that work,
which falls from about 20 to about 5 over the same range [read from
Fig.~2(c) of Ref.~\cite{dias-sm-48-9087-2017}]. As expected, the four thicknesses
fall on a single curve. Note, however, that in the plate model this
collapse is built in,
since the thickness enters only as a scale (Appendix~\ref{app:single-cut});
the content of the curve is its dependence on $b/W$. The critical force
also becomes independent of the sheet length for $L/W\gtrsim2$, as the
scaling argument assumes (Appendix~\ref{app:single-cut}).

\emph{Post-buckling amplitude.} Past the threshold, the largest
deflection grows as predicted by \Eqref{eq:sc-scaling}. Its correction
term, which matters near the threshold, is the buckling threshold
itself, which the engine computes for every run
(\Sref{sec:model-analyses}). We therefore measure the stretch from the
computed threshold $\Dc$ of each run, and write \Eqref{eq:sc-scaling} as
\begin{equation}
  \left(\frac{\dz}{b}\right)^2=\beta_1\,\frac{\Delta-\Dc}{W} ,
  \label{eq:sc-fit}
\end{equation}
where the scaling argument predicts the prefactor $\beta_1$ to be a
constant of order one.

Near the threshold, the prefactor can be computed rather than fitted. A
weakly nonlinear expansion of the plate equations about the flat state
(Appendix~\ref{app:single-cut}) gives
\begin{equation}
  \dz^2=c\,h^2\left(\frac{\Delta}{\Dc}-1\right),\qquad
  \beta_1^{(0)}=\frac{c\,h^2W}{b^2\Dc} ,
  \label{eq:sc-koiter}
\end{equation}
where $\beta_1^{(0)}$ is the value of $\beta_1$ at the threshold. The
coefficient $c$ depends only on the proportions of the sheet and on
$\nu$, and, like $\Dc$, it is obtained from linear solves.
In \Fref{fig:single-cut}(d) we plot every post-buckling run in these
variables. Remarkably, three thicknesses, eight cut lengths and two
sheet lengths all start on the line of \Eqref{eq:sc-koiter}, with no fitted parameter.
\Fref{fig:single-cut}(e) compares the one number that the theory
predicts, the coefficient $c$, with its value measured in the nonlinear
runs just above the threshold, at $\Delta=1.3\,\Dc$: the two agree to
within 5\% for every cut length and both sheet lengths. For a sheet
with the proportions used in Ref.~\cite{dias-sm-48-9087-2017},
$L/W=1.82$, we find that the prefactor at the threshold is
$\beta_1^{(0)}=0.70$ for every cut length from $b/W=0.3$ to 0.8, where
it varies between 0.697 and 0.713. This value is computed here; the
scaling argument does not give it. At the onset of buckling and at this
aspect ratio, the engine thus confirms both the form of the scaling law
and its prediction that the prefactor does not depend on the length of
the cut. The constancy belongs to this aspect ratio: on a sheet with
$L/W=3.5$, $\beta_1^{(0)}$ is smaller, because the threshold $\Dc$ grows
with the length of the sheet: the critical force stays the same, but a
longer sheet is more compliant, so more displacement is needed to reach
it. On this sheet $\beta_1^{(0)}$ also rises from 0.40 at $b/W=0.3$ to
0.57 at 0.85.

\emph{Beyond the onset.} Because each variant is a one-number edit, of
the cut length in the string or of the sheet size in its context, the
engine can also map where this result ends. Further above the threshold
the amplitude grows faster than \Eqref{eq:sc-koiter}, the more so for
long cuts and long sheets [\Fref{fig:single-cut}(d)]. Since the
threshold falls with the length of the cut, a given stretch places a
long cut much further above its threshold than a short one: at
$\Delta/W=10^{-3}$, $\Delta/\Dc$ is 9 for $b/W=0.4$ and 36 for 0.9, and
the prefactor measured there rises from 0.75 to 1.14. On a sheet twice as long, $L/W=3.5$, it
rises from 0.46 to 1.50 over the same range. This growth is accompanied
by a change of shape: the buckled region, which at the threshold is
confined to the neighborhood of the cut, lengthens along the pull until
it spans about half of the sheet (Appendix~\ref{app:single-cut}). The
prefactor is therefore a constant at the onset, as the scaling argument
predicts, and beyond it depends on the stretch and on both aspect
ratios of the sheet.

\begin{figure*}
\centering
\includegraphics{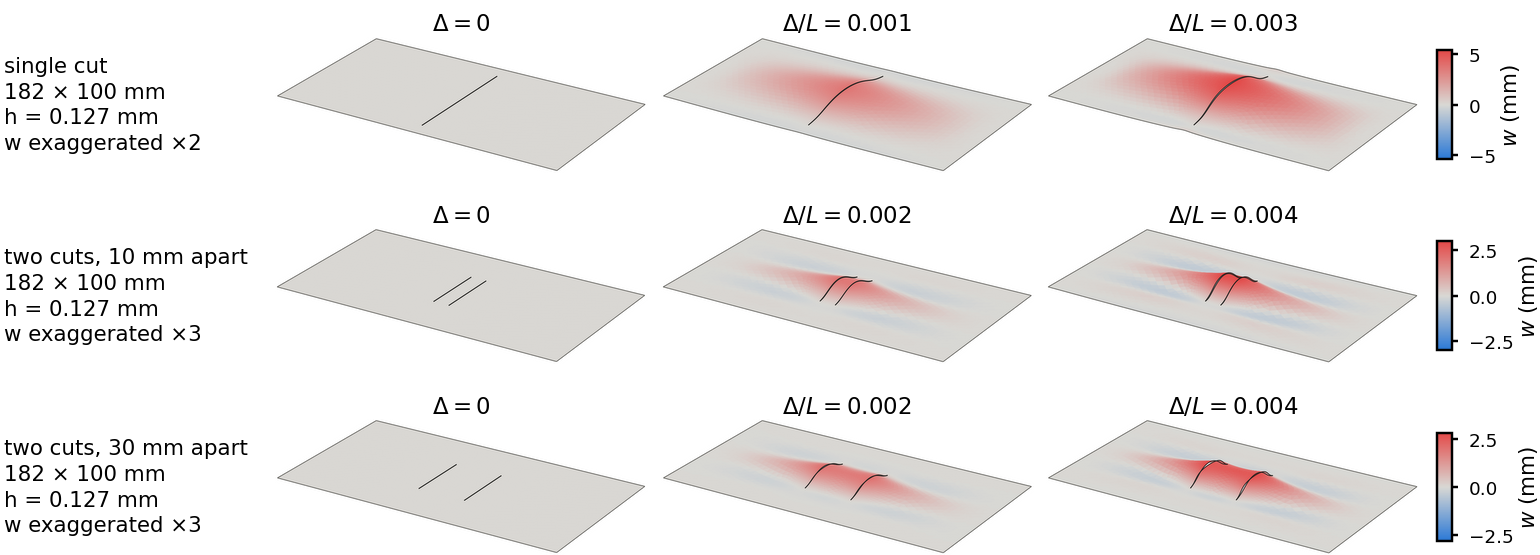}
\caption{Snapshots of sheets with one or two cuts under uniaxial
  stretching with clamped ends (Table~\ref{tab:loading}), on $182\times100$~mm PET sheets ($h=0.127$~mm). Top: a
  single 80~mm cut. Middle and bottom: two parallel 40~mm cuts, 10 and
  30~mm apart. Each row shows the flat sheet ($\Delta=0$), the computed
  step nearest to half of the largest applied displacement, and the last
  step. Color is the out-of-plane deflection $w$ (color bars in mm, true
  values), black lines are the cuts, and gray lines the edges of the
  sheet. The
  deflection is drawn exaggerated by the factor given on the left. The
  sign of $w$ is chosen so that the largest deflection at the last step
  points up; the mirror-image solution is equally valid.}
\label{fig:snapshots-single}
\end{figure*}

\emph{Summary.} In this section we have demonstrated how the framework
is used: each structure is written as a KiriSMILES string, its
response is computed by the engine, and
the results are verified against previous literature. Each design was
simulated from its geometry, and converting its string back to a
pattern reproduces that geometry to within $10^{-4}$~mm for every design
in this work; the conversion loses no information for patterns made of
straight cuts and polylines, and approximates curved cuts by polylines
to a chosen tolerance. The engine
recovers the critical force and the post-buckling scaling of
Ref.~\cite{dias-sm-48-9087-2017}, including its constant prefactor at
the onset of buckling, and, because the same string can be varied and
rerun at no extra effort, it also maps how the amplitude departs from
the scaling law further above the threshold.

\section{Multi-cut actuators}
\label{sec:actuators}
For a single cut, a scaling theory exists and the engine could be
checked against it. With several cuts, no such theory is available,
and the motion of the sheet is selected by how the cuts are arranged.
The configurations studied in this section follow the designs of
Ref.~\cite{dias-sm-48-9087-2017}. Apart from the single cut, however,
their dimensions and sizes are not exact: they were traced from the
schematics of that paper, and our aim is to capture similar behavior
and trends, such as which cut patterns lift, pitch, roll, or yaw,
rather than to reproduce each specimen quantitatively.

\begin{figure*}
\centering
\includegraphics{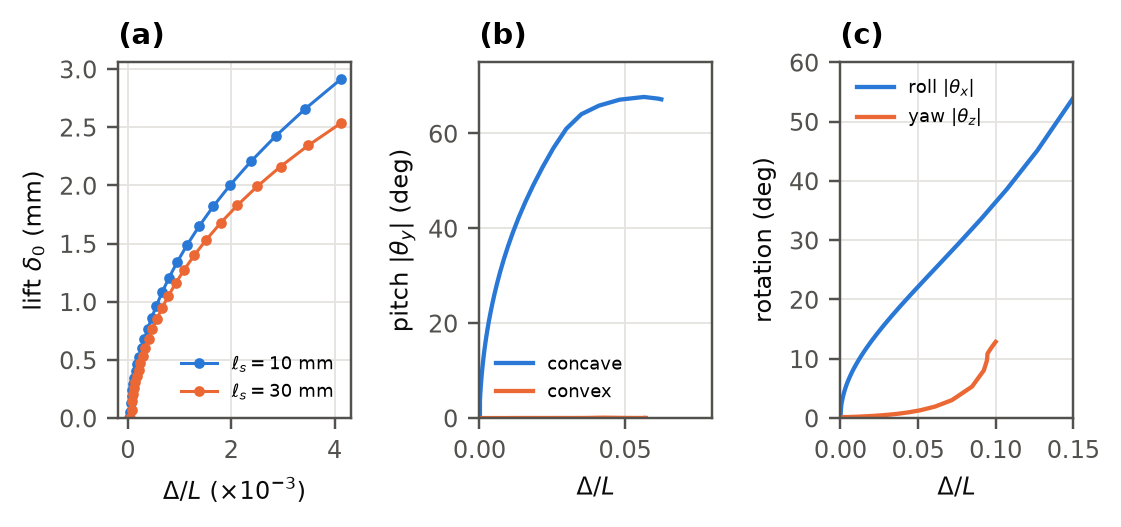}
\caption{Lift and rotations of the multi-cut configurations, computed
  with the Kirchhoff--Love shell. (a)~Lift of the middle of the strip
  between two parallel cuts, $\ell_s=10$ and 30~mm apart. (b)~Pitch of
  the inner ribbon for the concave ($L_c=18.75$~mm, elements of 0.4~mm
  at the cuts) and convex
  ($L_c=8$~mm) cells, which differ only in the length of the edge
  cracks. (c)~Roll of one half of the central panel of the roll cell,
  and yaw of the leaf of the yaw cell.}
\label{fig:actuators}
\end{figure*}

\begin{figure*}
\centering
\includegraphics{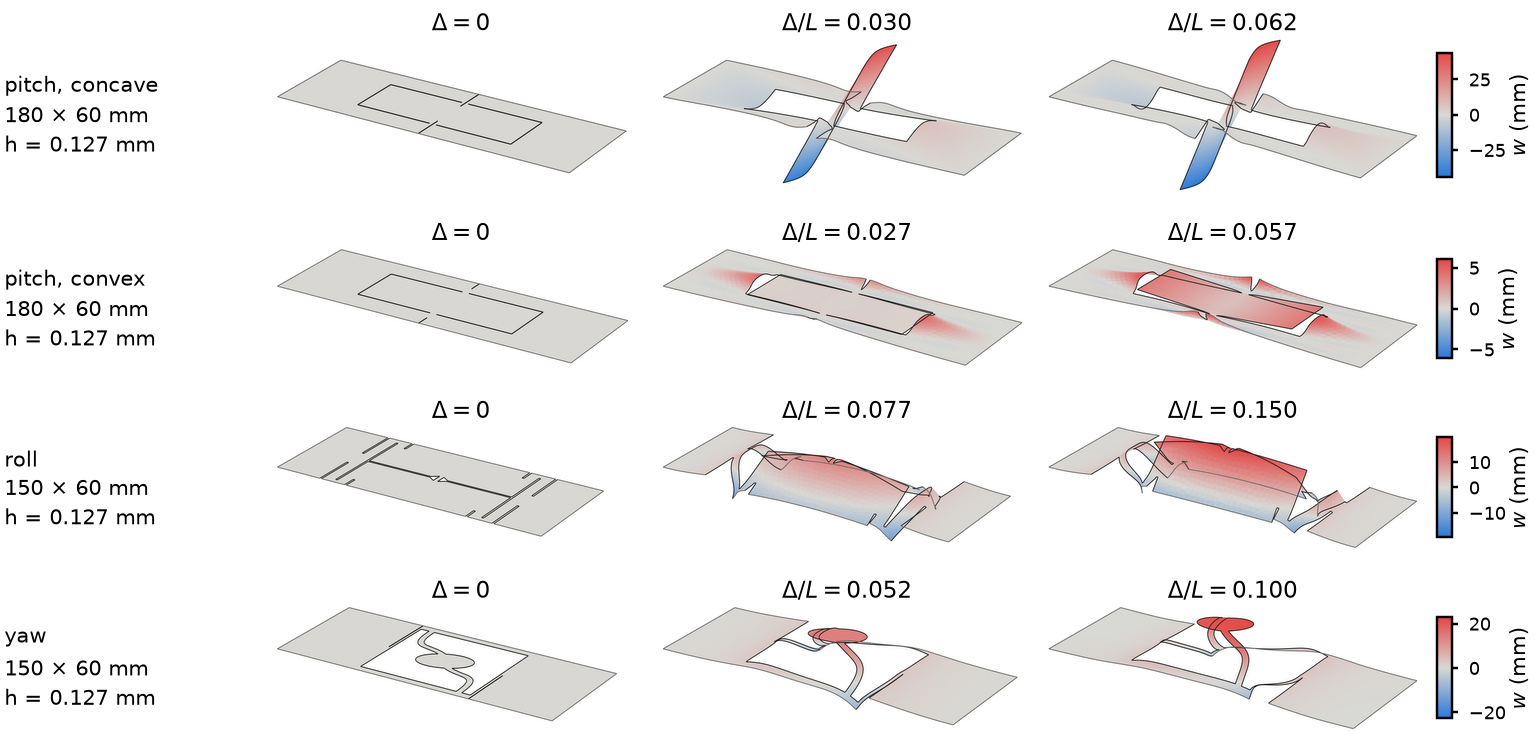}
\caption{Snapshots of the kirigami actuators of
  Ref.~\cite{dias-sm-48-9087-2017} under uniaxial stretching with clamped
  ends (Table~\ref{tab:loading}), computed with
  the Kirchhoff--Love shell on PET sheets ($h=0.127$~mm), from top to
  bottom: the concave and convex pitch cells, the roll cell, and the yaw
  cell; sheet sizes are given on the left. Each row shows the flat sheet ($\Delta=0$), the computed step
  nearest to half of the largest applied displacement, and the last
  step. Color is the out-of-plane displacement $w$, drawn to scale
  (color bars in mm), black lines are the cuts, and gray lines the edges
  of the sheet. The sign of $w$ is chosen so that the largest deflection
  at the last step points up.}
\label{fig:snapshots-actuators}
\end{figure*}

\begin{figure*}
\centering
\includegraphics{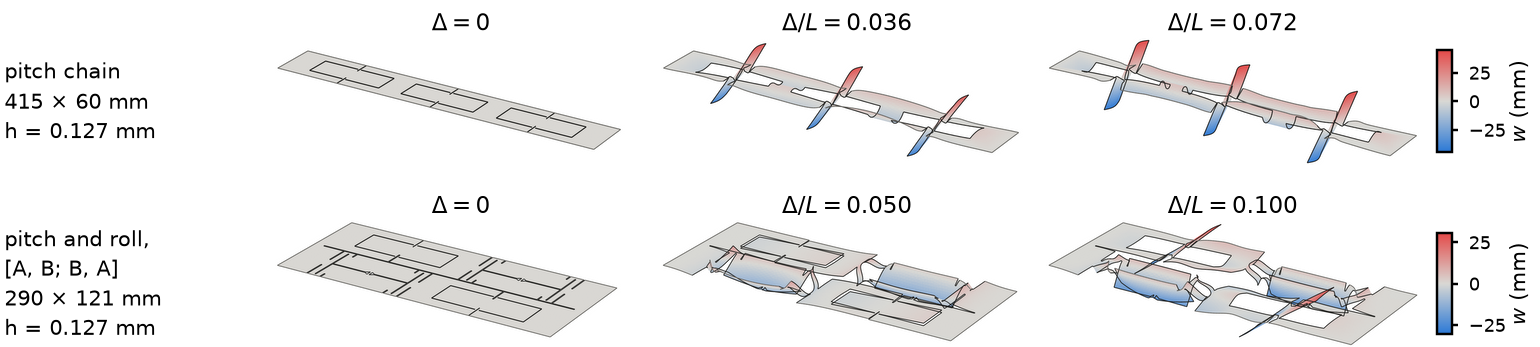}\\[4pt]
\includegraphics{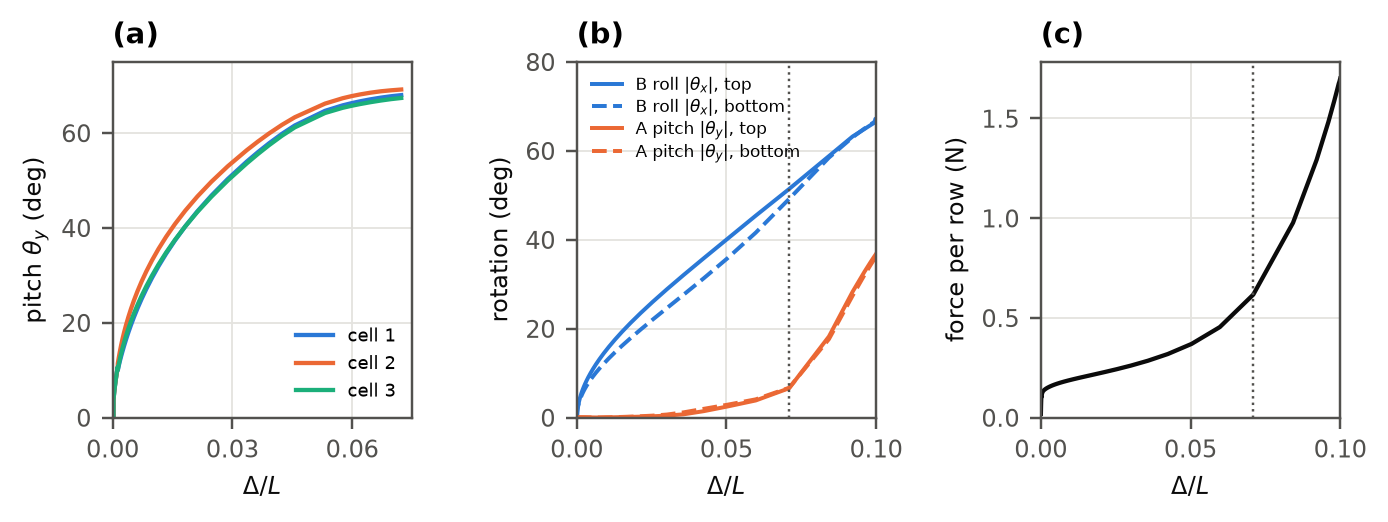}
\caption{Cells in series, computed with the Kirchhoff--Love shell on PET
  sheets ($h=0.127$~mm) under uniaxial stretching with clamped ends.
  Top: snapshots of the chain of three pitch cells and of the
  $[\mathrm{A},\mathrm{B};\mathrm{B},\mathrm{A}]$ supercell of
  \Fref{fig:supercell}(b), drawn as in \Fref{fig:snapshots-actuators};
  in the supercell, the roll cells (B) have opened at $\Delta/L=0.05$
  while the pitch cells (A) are still flat, and both have turned at
  $\Delta/L=0.10$. (a)~Pitch of the three ribbons of the chain, which
  turn in the same direction. (b)~Roll of the roll cells and pitch of
  the pitch cells of the supercell, in the top and bottom rows; the
  dotted line marks where the pitch cells have tilted by $5^\circ$.
  (c)~Force carried by each row of the supercell.}
\label{fig:series}
\end{figure*}

Each configuration is written as a string (\Fref{fig:paper-strings} and
Appendix~\ref{app:corpus}), meshed, and solved with the Kirchhoff--Love
shell of \Sref{sec:model-equations}, since their rotations reach tens of
degrees. All are PET sheets of thickness $h=0.127$~mm under uniaxial
stretching with clamped ends. The deformed shapes are shown in
\Fref{fig:snapshots-actuators}, and the lift and rotations, measured
from pairs of points on the moving parts, in \Fref{fig:actuators}. At
the end of the section we combine cells in series, in a chain of pitch
cells and in the pitch--roll supercell of
\Sref{sec:notation-lattice-form} (\Fref{fig:series}).

\emph{Lift from two cuts.} Two parallel cuts of length $b=40$~mm, a
distance $\ell_s$ apart on a $182\times100$~mm sheet, are written
\kstr{(V40@5,0){mx}} for $\ell_s=10$~mm and \kstr{(V40@15,0){mx}} for
$\ell_s=30$~mm. As shown in \Fref{fig:snapshots-single}, the strip between the cuts
lifts as a single bump. At $\Delta/L=3.4\times10^{-3}$ its middle
lifts by 2.65~mm for $\ell_s=10$~mm and 2.34~mm for $\ell_s=30$~mm
[\Fref{fig:actuators}(a)]: the lift decreases as the cuts move apart, as
in Fig.~3(b) of Ref.~\cite{dias-sm-48-9087-2017}, where it falls from
about 3.3~mm at $\ell_s/L\approx0.05$ to about 3.0~mm at $0.15$ (read by
eye; that work does not give the cut length or the displacement of
these points, so only the trend can be compared).

\emph{Pitch: convex and concave cells.} The central result of
Ref.~\cite{dias-sm-48-9087-2017} is that the polygon formed by the tips
of neighboring cuts decides between lift and rotation. In the pitch
cell, an inner ribbon of length 95~mm and width $L_\parallel=32$~mm is
cut free except for two 4~mm ligaments at mid-length, through which two
edge cracks of length $L_c$ run from the free edges. These are the
proportions of the MoS$_2$ actuator of that work ($L=460$~\AA,
$W=152$~\AA, $L_c=47.5$~\AA, ribbon $240\times82$~\AA), scaled to
$W=60$~mm. The cell is concave when $(2L_c+L_\parallel)/W>1$. With
$L_c=18.75$~mm, $(2L_c+L_\parallel)/W=1.16$, and the string is
\kstr{(C(2,16;47.5,16;47.5,-16;2,-16)){mx};(K18.75@0){my}}; the convex
cell, with $L_c=8$~mm and $(2L_c+L_\parallel)/W=0.80$, differs only in
the crack, \kstr{K8@0} instead of \kstr{K18.75@0}. Remarkably, this single change
switches the motion [\Fref{fig:actuators}(b)]. The concave ribbon
rotates about the $y$ axis, by $37^\circ$ at $\Delta/L=0.01$ and
$61^\circ$ at 0.03, and levels off at $67^\circ$ from
$\Delta/L\approx0.05$; the run was stopped at $\Delta/L=0.062$. The
convex cell does not rotate, $|\theta_y|<0.1^\circ$, and only lifts, by
up to 6~mm; its run stopped at $\Delta/L=0.057$, where Newton's method
no longer converged. Fig.~4(b) of Ref.~\cite{dias-sm-48-9087-2017} shows
the same switch at $(2L_c+L_\parallel)/W=1$, and in the experiments of
Fig.~5(a) of that work the pitch actuator reaches about $60^\circ$, with
a similar trend. The
concave cell needs a fine mesh at the cuts. With elements of 0.8~mm
there, the ribbon follows a stiffer path, turning by at most $26^\circ$,
at $\Delta/L=0.041$, and then unwinding; with elements of 0.4~mm it
follows the path above, along which stretching the sheet takes less
work, 291 against 340~N\,mm up to $\Delta/L=0.055$. The exact angles
also depend on the dimensions and the material, which here take
representative values and can be refined for a specific material.

\emph{Roll.} The roll cell, traced from the schematic of Fig.~4(c) of
Ref.~\cite{dias-sm-48-9087-2017} and scaled to $150\times60$~mm, combines
edge cracks with a central gap, a long internal slit, short notches,
and a horizontal slit that meets the long slit in a T. Because its
cuts meet, they are written as 1~mm slots (the final \texttt{k1} of its
string). The central panel folds along the horizontal slit, and its two
halves rotate about the pull axis in opposite directions, by $54^\circ$
and $53^\circ$ at $\Delta/L=0.15$ [\Fref{fig:actuators}(c)], comparable to
the roll of about $60^\circ$ reported in Fig.~5(a) of that work.

\emph{Yaw.} In the yaw cell, an elliptical leaf hangs in a window from
two S-shaped strips anchored on opposite sides, and stretching pulls the
anchors apart, which loads the leaf by a couple. The leaf turns in its
own plane [\Fref{fig:actuators}(c)] while it is displaced by about
20~mm out of plane. The yaw angle stays small up to
$\Delta/L\approx0.07$ ($3.0^\circ$), then rises steeply, from $8.0^\circ$
at $\Delta/L=0.092$ to $10.1^\circ$ at 0.095, and reaches $12.9^\circ$ at
$\Delta/L=0.1$. Up to the steep rise the leaf stays flat, tilting by
less than $0.2^\circ$; at $\Delta/L=0.1$ it tilts by $4.7^\circ$. As in
Ref.~\cite{dias-sm-48-9087-2017}, where yaw needs a large stretch to
reach about $30^\circ$, it is the stiffest of the four motions, although
the onset here comes at a smaller stretch. The geometry matters: in a
first version without the two strips of the frame that join the clamped
ends, the leaf tumbled out of plane, its long axis tilting by $69^\circ$,
which is not yaw.

\emph{Cells in series.} Cells placed one after another along the pull
carry the same force, and the stretch is shared between them according
to their stiffness. Identical cells share it equally: three pitch
cells in a row,
\kstr{P125x200S0O0[(C(0,-30;0,-11.25)){my};(C(2,16;47.5,16;47.5,-16;2,-16)){mx}]N3E0}
on a $415\times60$~mm sheet, all rotate, and in the same direction, as
in the linear actuator of Fig.~1(a) of Ref.~\cite{dias-sm-48-9087-2017}.
The three ribbons turn by $51^\circ$, $54^\circ$ and $51^\circ$ at
$\Delta/L=0.03$ and by 66 to $68^\circ$ at 0.06 [\Fref{fig:series}(a)],
close to the single cell, although the chain is meshed as coarsely as
the single cell that followed the stiffer path.

Different cells in series behave differently. In the
$[\mathrm{A},\mathrm{B};\mathrm{B},\mathrm{A}]$ supercell of
\Sref{sec:notation-lattice-form} [\Fref{fig:supercell}(b)], each row
holds a pitch cell (A) and a roll cell (B) in series, and the two rows
work in parallel. The roll cells buckle first, at $\Dc=0.015$~mm, and
take up almost the whole stretch: at $\Delta=8.7$~mm, each roll cell is
stretched by 8.7~mm and each pitch cell by less than 0.01~mm. As the
roll cells open, the force carried by each row rises, from 0.18~N at
$\Delta/L=0.008$ to 0.62~N at $\Delta/L=0.071$. The pitch cells, which
tilt by about $1^\circ$ at $\Delta/L=0.036$ and $4^\circ$ at 0.06, then
start to tilt steeply, and reach $36^\circ$ to $37^\circ$ at
$\Delta/L=0.10$, while the roll cells reach $67^\circ$
[\Fref{fig:series}(b,c)]. The two rows, which are related by an
inversion through the center of the sheet, give the same curves. The
cells thus deploy in sequence within a single stretch, first B and then
A. Since the order is set by the force at which each cell deploys, and
this force by the geometry of its cuts, such a sequence can in
principle be programmed in the string, for instance through the length
of a crack; we leave the design of sequences for future work.

\emph{Design by editing the string.} In all of these examples, the
motion is selected by the geometry of the cuts, and the strings make
the relevant change explicit: the convex and concave pitch cells differ
by one number, the length of a crack, and the chain repeats the single
cell under a lattice header, with its cracks written as polyline cuts
from the edges, since a motif cannot hold cracks. Because each variant is a short
edit of a string, a family of designs can be generated and simulated
systematically, which is how the dependence on the proportions of the
sheet was mapped in \Sref{sec:single-cut}.

\section{Rotating squares: in-plane mechanism versus buckling}
\label{sec:rotating-squares}
The actuators above work by buckling out of plane. We turn next to a
pattern designed to open in plane, the rotating-squares pattern, in
which orthogonal
slits divide the sheet into square panels joined at their corners by
narrow hinges~\cite{grima2000rotating, cho2014fractal}. When the panels
rotate rigidly about point hinges, neighboring panels counter-rotate by
an angle $\theta$, and the sheet expands equally in both directions by
the strain
\begin{equation}
  \varepsilon_{\rm rigid}(\theta)=\cos\theta+\sin\theta-1 ,
  \label{eq:rs-rigid}
\end{equation}
which reaches its maximum, $\sqrt2-1\approx41\%$, at
$\theta=45^\circ$~\cite{grima2000rotating}. This in-plane mechanism is
the basis of the large expansions of fractal cuts~\cite{cho2014fractal}.
A real sheet, however, can also deform out of plane, and under uniaxial
stretching a thin sheet with cuts buckles at a small threshold
(\Sref{sec:single-cut}). Rotating squares therefore pose a question
that a purely in-plane model cannot answer: does a given sheet open by
rotating its panels in plane, or by tilting them out of plane?

\emph{Geometry and material.} We use the level-1 pattern of
Ref.~\cite{cho2014fractal}: a band of $8\times8$ square panels of side
$a=8$~mm, joined by hinges about 2~mm wide, written
\kstr{P8x16S1/2O0[H12@0,0;V12@0,1/2]N9E4} (\Sref{sec:notation-lattice-form}),
in a rubber with $E=2$~MPa and $\nu=0.49$. These are the panel size,
hinge width and material of the finite element calculations of that
work, which used a linear elastic material with geometric
nonlinearity; we use the St Venant--Kirchhoff law of
\Sref{sec:model-equations}, in plane stress where theirs was in plane
strain. We compare the kinematics, the relation between rotation and
strain. The band fills a
$72\times64$~mm sheet for the equal-biaxial and roller runs, and a
$120\times64$~mm sheet for the clamped runs, and solid pads of 4~mm or
more join it to the loaded ends. We measure the strain of the band from
the positions of the panel centers, and the rotation and tilt of each
panel from a rigid-body fit to the mesh nodes in its core (more than
1.2~mm inside the panel); averages exclude the outermost two rings of
panels.

\begin{figure*}
\centering
\includegraphics{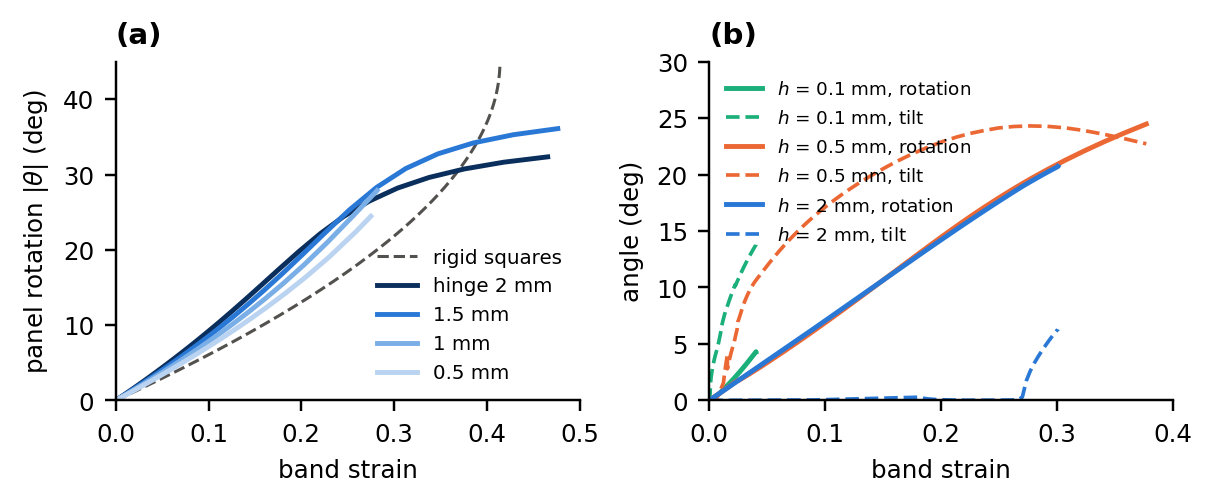}
\caption{Rotating squares. (a)~Panel rotation against the strain of
  the cut band under equal-biaxial stretching with the deflection
  suppressed, for four hinge widths, and the rigid mechanism
  \Eqref{eq:rs-rigid} (dashed). (b)~In-plane rotation (solid) and
  out-of-plane tilt (dashed) of the panels under uniaxial stretching
  with clamped ends, for three thicknesses; the runs for $h=0.1$ and
  2~mm stop at band strains of 0.04 and 0.30.}
\label{fig:rotating-squares}
\end{figure*}

\begin{figure*}
\centering
\includegraphics{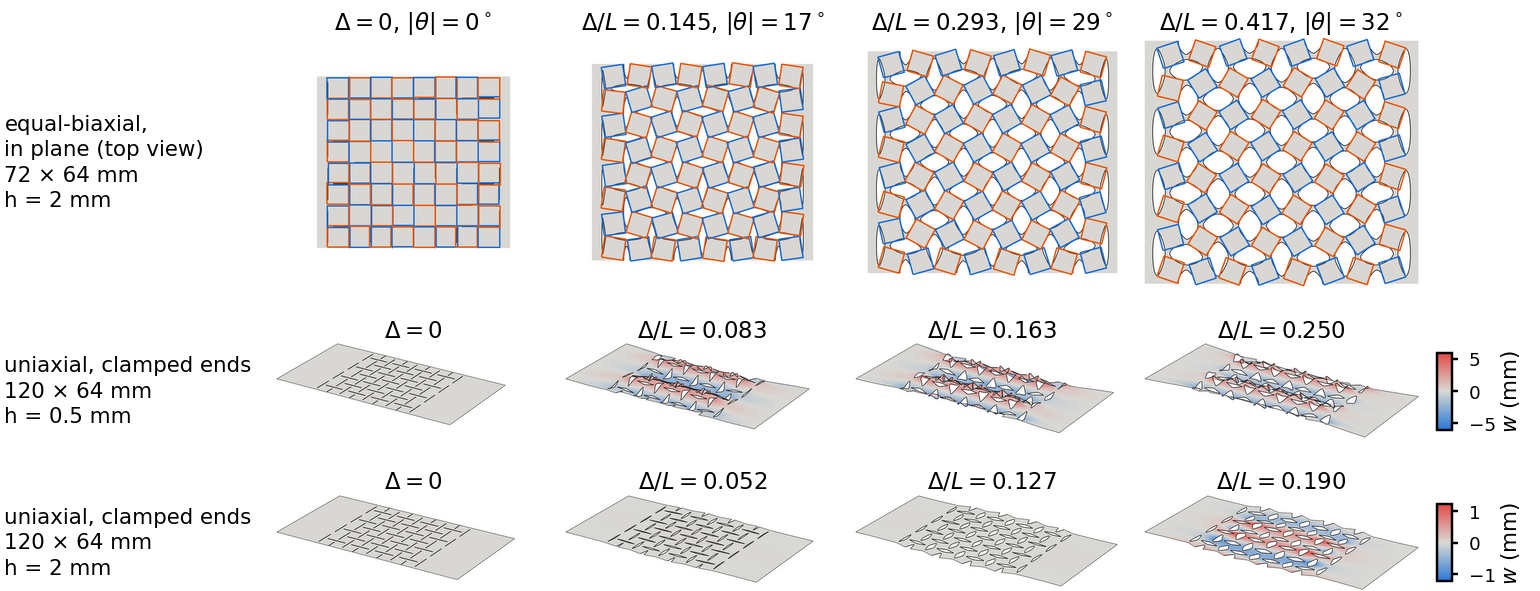}
\caption{Snapshots of rotating-squares kirigami, a band of $8\times8$
  square panels of side 8~mm with hinges about 2~mm wide, in a sheet of
  rubber ($E=2$~MPa, $\nu=0.49$). Top: equal-biaxial stretching with
  the deflection suppressed ($h=2$~mm), seen from above; the panels
  counter-rotate in plane and the slits open into pores. Each square
  outline is the panel's rigid-body fit: the rotation and translation
  that best match the displacements of the mesh nodes in its core (more
  than 1.2~mm inside the panel), applied to a square of side 8~mm. The
  two colors mark the two checkerboard sublattices, which turn in
  opposite directions, and $|\theta|$ above each frame is the mean
  rotation of the panels away from the edges of the band. Middle and bottom:
  uniaxial stretching with clamped ends, of sheets of thickness $h=0.5$
  and 2~mm. The end $x=0$ is held fixed and the end $x=L$ is pulled by
  $\Delta$ along $x$; neither end can move sideways or rotate, and the
  long edges are free. The panels of the 0.5~mm sheet tilt out of plane
  from the start, and those of the 2~mm sheet only near the end of the
  run. Each row shows the flat sheet
  ($\Delta=0$), the computed steps nearest to one third and two thirds
  of the largest applied displacement, and the last step; color is the
  out-of-plane displacement $w$, drawn to scale (color bars in mm).}
\label{fig:snapshots-rotating}
\end{figure*}

\emph{In-plane mechanism.} We first suppress the deflection and
stretch the sheet equally in both directions. As shown in the top row
of \Fref{fig:snapshots-rotating}, the sheet then opens by the
rotating-squares mechanism. The two checkerboard
sublattices of panels counter-rotate, every panel on one sublattice
turning clockwise and every panel on the other counterclockwise, and
the rotation is uniform across the band, with a spread of $0.3^\circ$
at the largest stretch. The band strains equally along the two
directions, 0.466 and 0.469 at the end of the run.
\Fref{fig:rotating-squares}(a) compares the rotation with the rigid
mechanism \Eqref{eq:rs-rigid}. With finite hinges, the band strains
less than rigid squares at the same rotation, by 31\% at $15^\circ$ for
2~mm hinges, because a hinge of finite width bends over its width
instead of acting as a point pivot, so that part of the rotation is
taken up by the hinges rather than by opening the pattern. Narrower hinges move
the curve toward the rigid mechanism: at $15^\circ$ the band strain is
69, 73, 78 and 85\% of the rigid value for hinges of 2, 1.5, 1 and
0.5~mm. Narrower hinges also make the sheet softer, with an initial
stiffness of 0.34, 0.24, 0.17 and 0.12~N/mm, and delay its stiffening:
the stiffness reaches three times its initial value at band strains of
0.18, 0.20 and 0.26 for the three widest hinges, and is not reached for
0.5~mm hinges, whose run stops at a band strain of 0.28, where Newton's
method no longer converges. At large rotations, the band strain of the
2~mm hinges exceeds the rigid value, 0.466 at $32^\circ$ against 0.38,
so that the panels and hinges themselves stretch, beyond the regime of
the mechanism~\cite{cho2014fractal}. Halving the element size at the
cuts changes the stiffness by 1\% and the rotation--strain relation by
less than 1\%.

\emph{Rotation or buckling?} Under clamped uniaxial stretching, the
sheet can follow either path, and the thickness decides which
[\Fref{fig:rotating-squares}(b) and \Fref{fig:snapshots-rotating}]. For
$h=2$~mm, the panels rotate in plane, with a tilt below $0.3^\circ$, up
to a band strain of 0.27, at which they have rotated by $19^\circ$; the
panels then tilt out of plane as well, by $6^\circ$ at a band strain of
0.30, where the run stops, with an in-plane rotation of $21^\circ$. The
linear buckling analysis of the clamped sheet gives a threshold
$\Dc=12.4$~mm, a band strain of 0.18; past it, the small tilt seeded by
the buckling mode decays, and the sheet stays on the in-plane path up
to a band strain of 0.27. For $h=0.5$~mm, the
panels tilt from the start: at a band strain of 0.05 they have tilted
by $12^\circ$ and rotated by only $3^\circ$, and the tilt saturates
near $24^\circ$ while the rotation keeps growing. For $h=0.1$~mm the
panels tilt by $14^\circ$ at a band strain of 0.04, where the run
stops. The computed thresholds, 0.031, 0.775 and 12.4~mm for $h=0.1$,
0.5 and 2~mm, follow $\Dc=3.10\,h^2$, with lengths in mm; as for the single cut, this
$h^2$ scaling is exact in the plate model (Appendix~\ref{app:single-cut}),
and the content of the comparison is the competition it sets with the
in-plane mechanism. A simple estimate shows why the crossover thickness
is comparable to the hinge width $w_h$. Rotating a panel in plane bends
its hinges in their own plane, with a rotational stiffness proportional
to $Eh\,w_h^3$~\cite{cho2014fractal}, while tilting it bends the hinges
out of plane, with a stiffness proportional to $Eh^3w_h$. The ratio of
the two, of order $(w_h/h)^2$, favors tilting when $h<w_h$, which is the
behavior of our sheets: with $w_h\approx2$~mm, the sheet of thickness
2~mm rotates in plane before it buckles, and the thinner sheets tilt.
For $h=2$~mm the thickness equals the hinge width, which is outside
the range of a plate theory, valid when the thickness is small compared
with the in-plane dimensions; this run shows the trend of the model
rather than a quantitative prediction for such a thick sheet.

\emph{Roller loading.} With rollers at the loaded ends, which leave the
ends free to move across the pull, the in-plane sheet stretches to a
band strain of 0.30 along the pull, where Newton's method no longer
converges, but expands by only 0.09 across it, where rigid squares
would expand equally in both directions. The 4~mm solid pads at the
loaded ends are uncut, so under tension they contract sideways rather
than expand, and they hold back the band where it joins them; a
uniaxial stress on the band itself would require the loaded edges to be
placed at the band. The same loading on a sheet of thickness 0.1~mm
stops at $\Delta=0.12$~mm, where Newton's method no longer converges.

\emph{Summary.} The engine reproduces the rotating-squares mechanism,
approaches the rigid-unit kinematics as the hinges narrow, and shows
that the competition with out-of-plane buckling is set by the ratio of
thickness to hinge width: only sheets about as thick as their hinges
open by the in-plane mechanism before they buckle. This finding is relevant for
applications that rely on in-plane rotation, such as the expandable
electrodes of Ref.~\cite{cho2014fractal}: the estimate above suggests
that their hinges should not be much wider than the sheet is thick.

\section{Multistable star pattern}
\label{sec:star}
The rotating squares open continuously. Kirigami can also be
multistable: with suitable hinges, a sheet snaps between states that
are stable without load. Yang \emph{et al.}~\cite{yang2023transformable}
designed such patterns as reconfigurable surfaces for electromagnetic
waves, whose response changes as the pattern opens. In their star
pattern, each square cell of side $l=14$~mm contains a four-pointed
star, with arms of opening angle $\beta=24^\circ$, and four diagonals
from the corners. Together these cut the cell into the star and eight
triangles, joined at their vertices by hinges of width $s$. Seen
kinematically, the cell cannot open without deforming the star and the
triangles. With thin hinges it nevertheless opens through a snap-through, and in the
open state pores appear between the stars and the triangles. Their simulations of a cell under displacement
loading at its four corners give a reaction force that drops below zero
and returns to positive values for $s/l=0.028$ and 0.039, the signature
of a second stable state; the smaller the hinges, the more likely the
cell is bistable~\cite{yang2023transformable}.

\emph{Geometry and material.} We use the string of \Sref{sec:corpus},
with the hinges of their prototype, $s=0.55$~mm ($s/l=0.039$), and
with the two other hinge widths of their simulations, $s/l=0.028$ and
0.050, for which the lengths of the cuts in the string are changed so
that every hinge has the new width. The cuts are
slots 0.2~mm wide, on a $3\times3$ sheet of $50\times42$~mm whose loaded
ends carry solid pads of 4~mm, as for the rotating squares. The sheet
is 2.3~mm thick, as theirs, in a rubber with $E=2$~MPa and $\nu=0.49$,
and we use the in-plane model of \Sref{sec:rotating-squares}. The
sheet is stretched equally in both directions, in 50 equal steps up to
$\Delta=25$~mm ($\Delta/L=0.5$), with the elements refined at the hinges
(\Sref{sec:model-mesh}).

Following Yang \emph{et al.}, who modeled the rubber as neo-Hookean, we
use the neo-Hookean membrane of \Eqref{eq:neo-hookean}. Each run takes
about 4~min on a laptop.

\begin{figure*}
\centering
\centering
\includegraphics{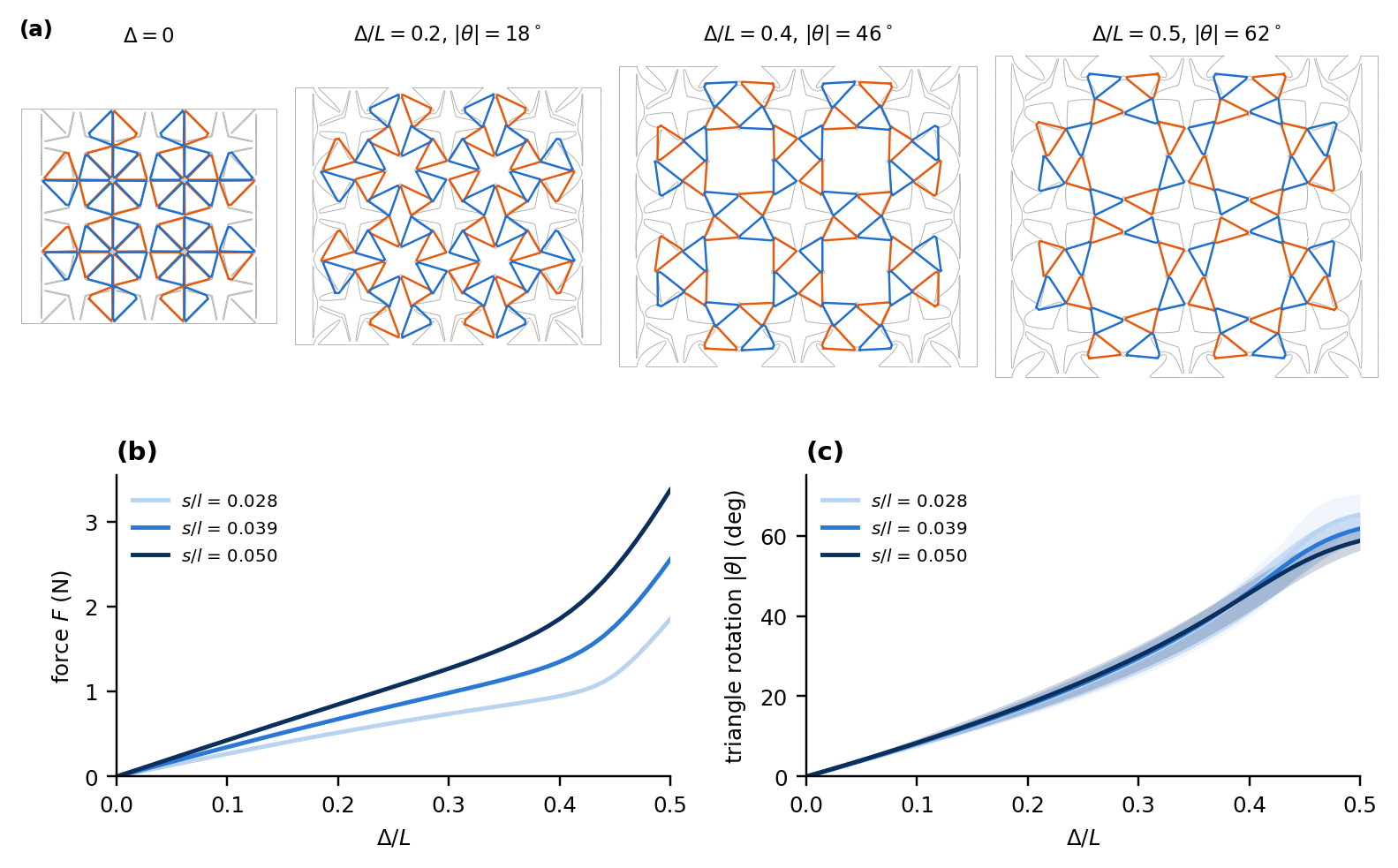}
\caption{Multistable star pattern of Ref.~\cite{yang2023transformable},
  $3\times3$ cells of side $l=14$~mm, stretched equally in both
  directions in plane with the neo-Hookean membrane. (a)~Sheet with
  hinges of $s/l=0.039$ seen from above, flat and at $\Delta/L=0.2$, 0.4
  and 0.5, drawn to the same scale. Gray lines are the cuts. Each
  triangle is drawn as its rigid-body fit, the rotation and translation
  that best match the displacements of its mesh nodes; orange triangles
  turn counterclockwise and blue ones clockwise, and $|\theta|$ is the
  mean rotation of the 32 triangles around the four inner cell corners.
  (b)~Force against the applied displacement for three hinge widths.
  (c)~Mean rotation of the same 32 triangles (lines) and its range over
  them (bands).}
\label{fig:star}
\end{figure*}

\emph{Results.} As can be seen in \Fref{fig:star}(a), the sheet opens
as a mechanism:
the eight triangles of each cell turn about their hinges, neighboring
triangles in opposite directions, while the stars of the inner cells
hardly turn, and pores open between the stars and the triangles. The rotation of the triangles is
set by the geometry rather than by the hinges
[\Fref{fig:star}(c)]: for all three hinge widths it is $17$--$18^\circ$
at $\Delta/L=0.2$ and $46^\circ$ at $\Delta/L=0.4$, and only at the
largest stretch do the curves separate, reaching $65^\circ$, $62^\circ$
and $59^\circ$ at $\Delta/L=0.5$ for $s/l=0.028$, 0.039 and 0.050.

The hinges instead set the force [\Fref{fig:star}(b)]. The initial
stiffness grows with the hinge width, from 0.055 to 0.070 and
0.086~N/mm. As the sheet opens, the stiffness falls, to 27\%, 13\% and
3\% below its initial value at $\Delta/L=0.35$, 0.29 and 0.22 for the
three widths, so the softening is strongest for the narrowest hinges,
as is the tendency to bistability in Ref.~\cite{yang2023transformable}.
In our runs of a finite sheet, without contact, the force stays
positive for all three widths, and it rises steeply beyond
$\Delta/L\approx0.4$, as the triangles approach their fully turned
positions.

\section{Kirigami shell}
\label{sec:shell}
All the sheets so far are flat before they are stretched. Rafsanjani
\emph{et al.}~\cite{rafsanjani2019popups} rolled a sheet with the
triangular pattern of \Sref{sec:corpus} into a cylinder and found that
the curvature changes how the cuts pop up. In a flat sheet all the
triangular features pop up together, while in the cylindrical shell
the pop-ups start at one end and spread along the shell as it is
stretched. In their experiment the shell has $n=8$ unit cells of width
$p_y=20.8$~mm around the circumference and 20 rows of height $H=12$~mm
along the axis, with $l=12$~mm and hinges of $\delta=0.75$~mm
($\delta/l=0.0625$), cut by laser into a PET sheet of thickness
$h=76.2~\mu$m ($E=4.33$~GPa, $\nu=0.4$); the two edges of the sheet
overlap and are glued, and the ends are glued to rigid caps. Their
simulations use a rolled unit cell, periodic along the axis and
around the circumference, and a super-cell of $20\times1$ unit cells
with clamped ends~\cite{rafsanjani2019popups}.

\emph{Model.} We mesh the closed lateral surface of a cylinder of
radius $R=np_y/(2\pi)=26.5$~mm, with the cuts of the same string,
wrapped around it, as slots 0.1~mm wide, the width of the laser cuts
of Ref.~\cite{rafsanjani2019popups}. Since the surface is closed, the
two glued edges of the sheet are ordinary neighboring elements, and
the interior penalty of \Eqref{eq:cip} acts across them as elsewhere.
The shell of \Sref{sec:model-equations} is extended to a curved
reference surface: the bending strain is measured from a natural
curvature $\eta\,\mbf{B}$, where $\mbf{B}$ is the curvature of the
cylinder, and the kink across an edge from $\eta$ times the kink of the
meshed surface. For $\eta=1$ the cylinder is stress free, as if it were
cut from a tube; for $\eta=0$ its natural shape is flat, and the
cylinder carries the bending prestress of a rolled sheet. A run
first rolls the sheet by lowering $\eta$ from 1 to 0 in five steps,
with the bottom ring held and the top ring free to move along the
axis, and then stretches the shell. As in the super-cells of
Ref.~\cite{rafsanjani2019popups}, the bottom ring is fixed, the top
ring is displaced by $\Delta$ along the axis and is free to move
radially and around the circumference, and neither ring may rotate,
a condition imposed weakly as in \Sref{sec:model-loading}. We run
shells of 4 and 8 rows, rather than 20, each with an uncut margin of
1.5~mm at both ends, with the elements refined at the tips of the
cuts (31\,000 and 61\,500 triangles); on the 4-row shell, refining to
51\,700 triangles changes the stress by less than 2\%. The 8-row run
has $4\times10^5$ unknowns and takes 52~min on a laptop.

\emph{Strain and stress.} The applied strain is
$\bar\varepsilon=\Delta/L_0$, with $\Delta$ measured from the rolled
state and $L_0$ the length of the rolled shell between the two rings,
and the nominal stress is $\sigma=F/(np_yh)$, where $F$ is the axial
force on the top ring, computed from the virtual work as in
\Sref{sec:model-loading}. These are the definitions of the
simulations of Ref.~\cite{rafsanjani2019popups}, which divide the
force by the cross-section $p_yh$ of a unit cell, so that $np_yh$ is
the cross-section of the shell wall. The experiment measures the
strain between markers on rows 3 and 18 of the 20 rows
instead~\cite{rafsanjani2019popups}.

\begin{figure*}
\centering
\includegraphics[width=17.8cm]{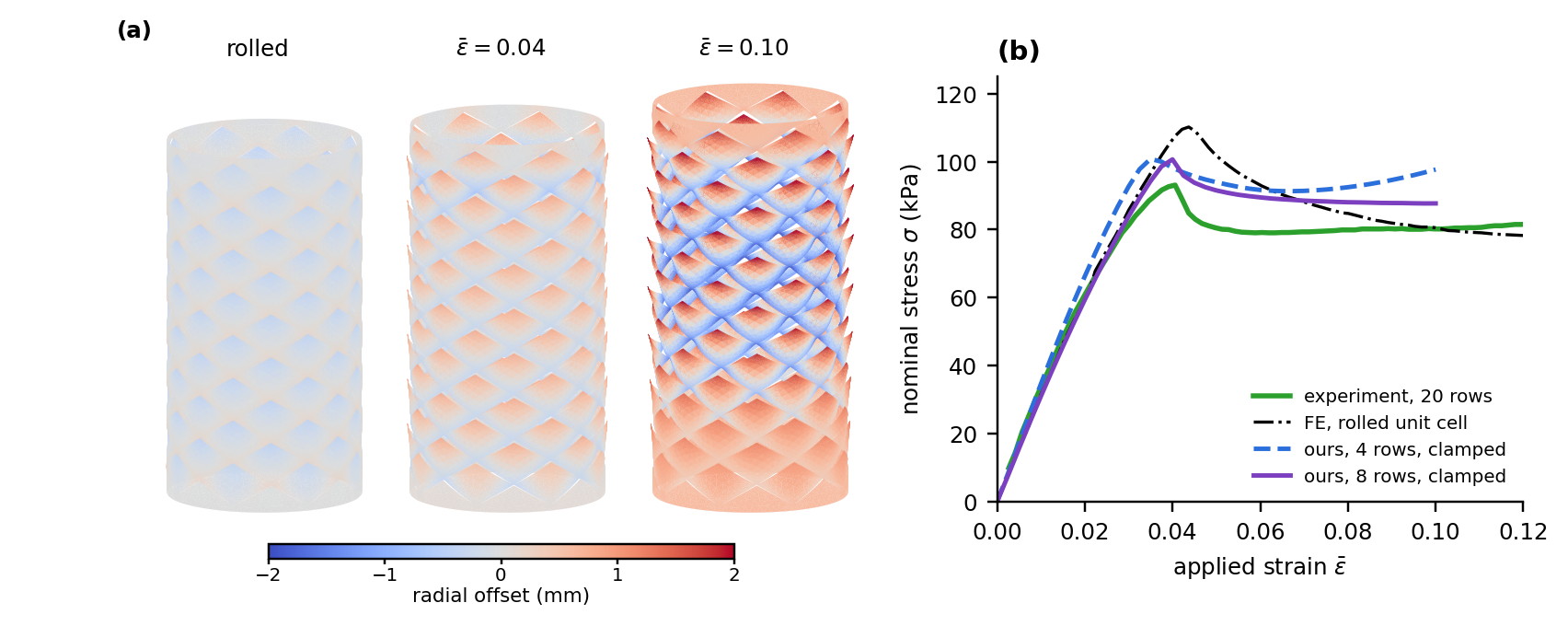}
\caption{Kirigami shell rolled from the triangular pattern of
  Ref.~\cite{rafsanjani2019popups}, $n=8$ unit cells around,
  $l=12$~mm, $\delta=0.75$~mm, PET of thickness $76.2~\mu$m.
  (a)~Shell of 8 rows with clamped ends, rolled and stretched to
  $\bar\varepsilon=0.04$ and 0.10, drawn to the same scale and colored
  by the distance from the mean radius. (b)~Nominal stress against
  the applied strain for shells of 4 and 8 rows with clamped ends,
  compared with the experiment (20 rows) and the simulation of a
  rolled unit cell, periodic along the axis and around the
  circumference, of Ref.~\cite{rafsanjani2019popups}. These two
  curves are digitized from Fig.~S17A of the Supporting Information of
  Ref.~\cite{rafsanjani2019popups} by sampling the pixel colors of
  each curve in the PDF, and are approximate; they are plotted as
  digitized, with their own definitions of strain (see text).}
\label{fig:shell}
\end{figure*}

\emph{Results.} We find that the stress rises linearly, reaches a
peak, drops as the cuts pop up, and levels off at a plateau
[\Fref{fig:shell}(b)], the trend reported in the experiments and
simulations of Ref.~\cite{rafsanjani2019popups}. In the 8-row shell
the pop-ups start in the rows next to the top end, toward which the
triangular features point, at $\bar\varepsilon\approx0.045$, and
spread down the shell as it is stretched [\Fref{fig:shell}(a)]; at
$\bar\varepsilon=0.10$ they have reached the third row from the
bottom. Rafsanjani \emph{et al.} observed the same order in their
experiments, where the pop-ups always start at the top
end~\cite{rafsanjani2019popups}. The popped region is a band of
whole rows: within a popped row the radial displacement is the same,
to within 2\%, in every $45^\circ$ sector around the shell, so the
pop-ups vary along the axis but not around it. The band grows rather
than the whole shell popping at once because a row softens as it
pops, which is the drop in stress after the peak: further stretching
is taken up mostly by the popped rows, and the front between popped
and unpopped rows moves one row at a time, as in other propagating
instabilities. The initial stiffness of the
8-row shell is $\sigma/\bar\varepsilon=3.1$~MPa, the stress peaks at
101~kPa at $\bar\varepsilon=0.040$, and after the peak it levels off
at 88~kPa. In the experiment the stiffness is 3.5~MPa and the
stress peaks at about 93~kPa at $\bar\varepsilon\approx0.040$ and
levels off near 80~kPa; the rolled unit cell of
Ref.~\cite{rafsanjani2019popups} peaks higher, at about 110~kPa at
$\bar\varepsilon\approx0.044$, and falls to about 80~kPa at
$\bar\varepsilon=0.10$ [\Fref{fig:shell}(b)]. Our clamped shells lie
between the two at the peak and above both on the plateau.

The ends matter in short shells. The 4-row shell peaks earlier, at
$\bar\varepsilon=0.035$, and its stress rises again beyond
$\bar\varepsilon\approx0.06$; doubling the number of rows moves the
peak to $\bar\varepsilon=0.040$ and removes the rise. In the 8-row
shell the end rows stay nearly round: at $\bar\varepsilon=0.10$ their
mean radial displacement is 0.2 and 0.6~mm, against 1.4--1.7~mm in
the popped rows. Our shells are shorter than the experimental one
and are clamped at both ends, so we compare only the trend; the aim
here is not to reproduce the experiment in detail but to show that
the same engine, with a curved reference surface, captures the
mechanism. In the present version the cylinder is built by a
separate driver from the cut pattern rather than from a string with
a cylindrical sheet, a natural extension of the notation of
\Sref{sec:notation-sheet}.

\section{Kirigami in a robotics simulator}
\label{sec:mujoco}
The validations above all use our FEniCSx engine, which is built for
accuracy: every run solves for the equilibrium of the sheet, from minutes to an hour on a laptop. Robot learning and
large design studies call for a different kind of simulator: one that
runs inside a robot scene, often faster than real time, and in many
copies at once. MuJoCo is widely used for this~\cite{todorov2012mujoco};
its versions for graphics processors, MJX and MuJoCo
Warp~\cite{mujocowarp}, train locomotion and manipulation policies on
a single GPU~\cite{zakka2025playground,zakka2026mjlab}. To make
KiriSMILES designs available there, for training a robot whose gripper
or skin is a kirigami sheet~\cite{yang2021grasping}, for a digital twin
of a kirigami device, or for testing many designs in parallel, the
platform exports the mesh of any design as a MuJoCo model. Since the
same design can then be run in both codes, our FEniCSx engine can also
measure how far a MuJoCo sheet can be trusted.

\emph{The sheet in MuJoCo.} The design's mesh, with the nodes along
every cut duplicated (Appendix~\ref{app:io}), becomes MuJoCo's
two-dimensional flex: each node is a body that moves but does not
rotate, and each triangle of the mesh is an element. MuJoCo offers
only linear (constant-strain) triangles for this, where our FEniCSx
engine uses quadratic elements. The stretching energy of each triangle is
that of a plane-stress membrane; the bending energy is a fixed
discrete operator on each pair of adjacent triangles. One end of the
sheet is fixed and the other is held by a grip that slides along the
pull, and a row of nodes outside each end, which moves with it, makes
the ends clamped rather than hinged. The model takes the physical $E$,
$\nu$ and $h$, in the same units as the FEniCSx engine, so that the
force on the grip can be compared directly with the FEniCSx force. MuJoCo integrates the
equations of motion and has no static solver, so we compute a
quasi-static pull by dynamic relaxation: at each load step of the
FEniCSx run, the sheet is integrated, with fictitious masses and
damping that do not change the equilibrium, until the net force on its
nodes is $10^{-3}$ of the force on the grip
(Appendix~\ref{app:mujoco}).

\emph{An uncut sheet.} On an uncut $120\times60$~mm PET sheet, we
imposed the fields computed by FEniCSx on MuJoCo~4.0.1 and compared
the stored energies, whose ratio is the ratio of the two codes'
stiffnesses for each deformation (Appendix~\ref{app:mujoco}).
Stretching agrees exactly, which also confirms that the two codes use
the same modulus, thickness and units. Bending agrees to 2\% for
$\nu=0$, but is 22\% too stiff for $\nu=0.38$, and twisting is 1.3 to
2 times too stiff: MuJoCo's bending energy has no counterpart of the
Poisson coupling of a Kirchhoff plate, and no choice of its inputs
corrects this.

\begin{figure*}
\centering
\includegraphics[width=17.8cm]{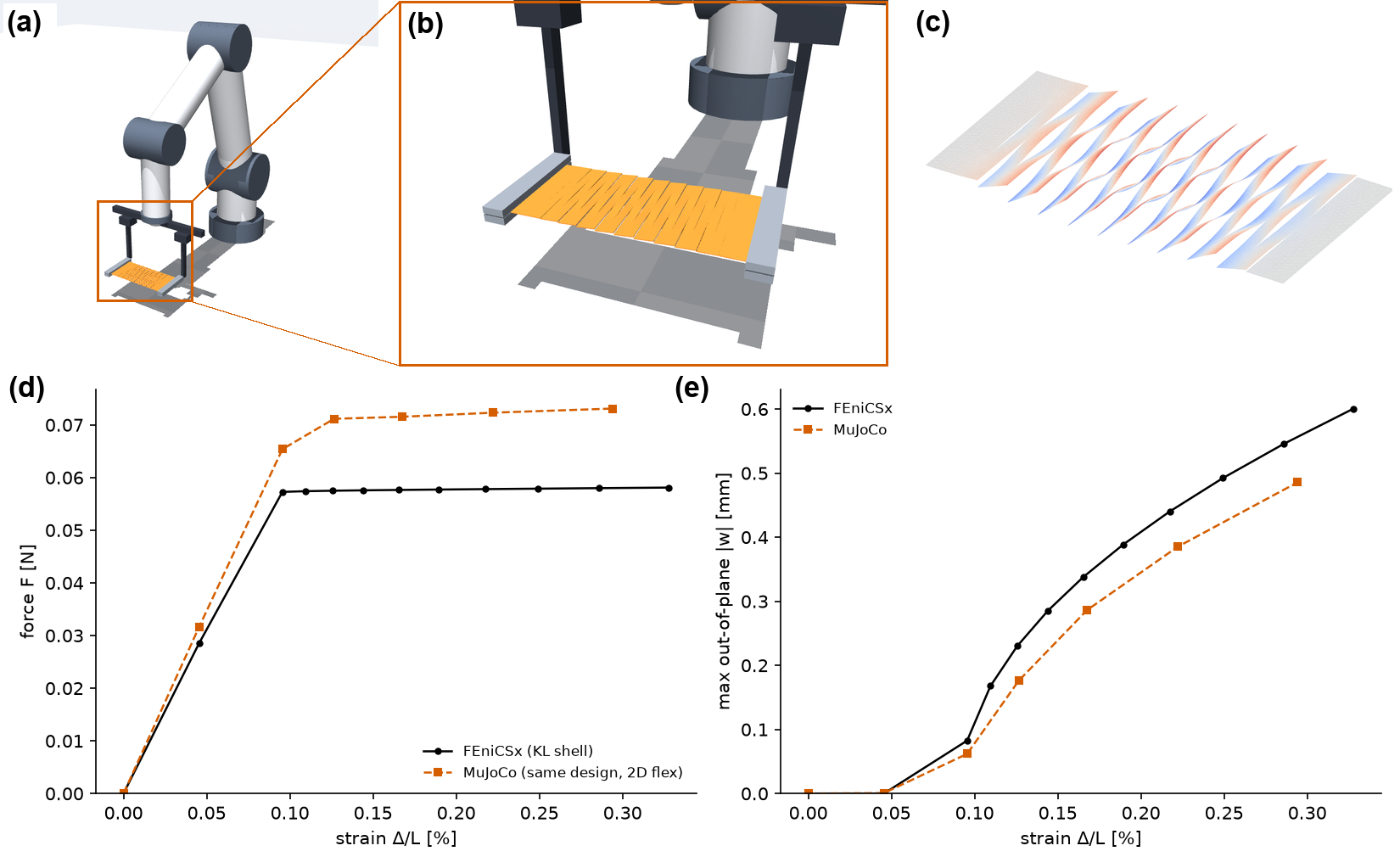}
\caption{The alternating pattern \kstr{P5x40S1/2O0[V36@0,0]N20E4} on a
  $120\times60$~mm PET sheet ($E=3.5$~GPa, $\nu=0.38$,
  $h=0.127$~mm), exported to MuJoCo~4.0.1. (a)~How such a sheet could
  sit on a robot: a six-axis arm holding a two-finger gripper with the
  sheet between its jaws (the arm is drawn for illustration and is not
  simulated). (b)~Close-up of the boxed region: the sheet in the MuJoCo
  scene at a pull of 0.35~mm (0.29\% strain). (c)~The same state,
  colored by the out-of-plane displacement (blue down, red up), with
  heights magnified ten times. (d)~Force and (e)~largest out-of-plane displacement
  against strain, from our FEniCSx engine (Kirchhoff--Love
  shell, quadratic elements) and from MuJoCo (2D flex, linear
  triangles, dynamic relaxation), for the load steps at which MuJoCo's
  relaxation converged.}
\label{fig:mujoco}
\end{figure*}

\emph{A kirigami sheet.} \Fref{fig:mujoco} shows the alternating
pattern of the workflow of \Fref{fig:pipeline},
\kstr{P5x40S1/2O0[V36@0,0]N20E4}, on the same PET sheet, exported to
MuJoCo and pulled by a two-finger gripper. The MuJoCo mesh has
11\,074 nodes, with elements of 1~mm at the cuts and 2~mm away from
them. Before buckling, MuJoCo's stiffness is 11\% higher than that of
FEniCSx, 0.581 against 0.523~N/mm. Most of this difference comes from
the elements rather than from the physics: solving the same linear
plane-stress problem with linear triangles gives a sheet 5\% stiffer
on the FEniCSx mesh, the cost of linear elements in the narrow
ligaments between the cuts, and 8\% stiffer on the coarser MuJoCo
mesh. Both codes buckle at the same strain, near the FEniCSx threshold
$\Dc=0.109$~mm (0.09\%). Past the threshold, the flaps between the
slits tilt alternately up and down along each column in both codes,
but the force in MuJoCo is 24 to 26\% higher, and the largest
deflection 13 to 25\% lower [\Fref{fig:mujoco}(d,e)]. After buckling,
the force is set by the out-of-plane rotation of the flaps, which
costs more in MuJoCo, as expected from its stiffer bending added to
its stiffer elements. Beyond a pull of 0.35~mm (0.29\%), the
relaxation no longer converged within 40\,000 iterations, and we
report only the converged steps. The soft rotation of the flaps between much stiffer ligaments
makes an explicit relaxation slow; following the sheet to large strain
would need far more iterations or a static solver. Each load step took
4 to 7~minutes on one laptop core, so for a static pull of a single
sheet MuJoCo is not faster than our FEniCSx engine.

\emph{Choosing between the two codes.} To summarize, the two codes differ in four ways:
MuJoCo has only linear triangles, which are stiffer than quadratic
elements; its bending lacks the Poisson coupling, so that bending is
too stiff for $\nu>0$ and twisting for any $\nu$; its nodes carry no
rotations, so that clamped ends need an extra row of nodes; and it
reaches equilibria only by relaxing a dynamic simulation. Within these
limits, MuJoCo reproduces the buckling strain and the pattern of
deflection of this design, and its force to about 10\% before buckling
and 25\% after it. MuJoCo is therefore the appropriate tool for what our FEniCSx engine
does not do, namely dynamics, contact with a robot, and many copies on
a GPU. The
FEniCSx engine remains the reference for forces and for large deformations, and can
serve to calibrate a MuJoCo sheet before it is used for training. A
flex element with the Poisson coupling of a Kirchhoff plate, together
with higher-order elements or a static solver, would close most of the
gap.

\section{Discussion and outlook}
\label{sec:conclusions}
\emph{Summary.} In this paper we have introduced KiriSMILES, a framework that describes kirigami cut
patterns as short strings and computes their mechanical response from
those strings. Borrowing the idea, though not the syntax, of the SMILES
notation for molecules, a string writes a pattern as pieces and their
symmetry operations, or as a motif on a lattice, in the same way that a
crystal is written as a Bravais lattice and a basis. Every string
converts into a definite pattern, which can be checked for validity,
given a canonical identity, and simulated. We wrote 20 published
designs as strings, from single slits to hierarchical cuts, kirigami
skins and shells, machine-learning grids, multistable metamaterials,
and precursors of 3D assemblies, in 7 to 674 characters each, and built an open simulation
engine on FEniCSx that takes a string, meshes it, and solves the
F\"oppl--von K\'arm\'an plate or the Kirchhoff--Love shell under
clamped, roller, biaxial, or in-plane loading. Designs can be imported
from and exported to laser-cut files, and their meshes exported for
other finite element codes and for the MuJoCo robotics simulator. With a job queue and a
store of results indexed by the identity of each design, they form a
platform that people and AI agents use in the same way, which in its
present version runs locally, on a researcher's own computer.

\emph{What the framework revealed.} We then used the framework to revisit a number of known results. For a single cut,
the engine recovers the critical force and the post-buckling scaling of
Ref.~\cite{dias-sm-48-9087-2017}. Because the same string can be varied
and rerun, it also maps the dependences that the scaling argument
leaves open. The critical force becomes independent of the sheet length
for $L/W\gtrsim2$, as the argument assumes. The prefactor of the
post-buckling scaling at the onset of buckling follows from a weakly
nonlinear analysis that needs only linear solves; for a sheet with the
proportions used in that work we find 0.70 for all cut lengths up to
$b/W=0.8$, a constant, as the argument predicts, whose value the
argument does not give. Further above the threshold the amplitude grows faster, as
the buckled region lengthens toward the clamped ends, so that at a
given stretch the prefactor depends on the length of the cut and of the
sheet. For the multi-cut actuators, the engine
reproduces the lift, pitch, roll, and yaw motions of
Ref.~\cite{dias-sm-48-9087-2017}, and the switch between lift and
rotation, which in the notation is the change of a single number. In
a supercell of pitch and roll cells, it shows that cells in series
deploy in sequence, in order of the force at which each deploys. For
rotating squares, it reproduces the in-plane mechanism and its approach
to rigid-unit kinematics as the hinges narrow, and shows that the
competition with out-of-plane buckling is set by the ratio of the sheet
thickness to the hinge width. Along the way, we found that in the plate
model the thickness enters only as a scale, so that collapses over
thickness test nothing beyond the model itself; tests of thickness
independence require experiments or atomistic simulations. For the
multistable star pattern, simulated with a neo-Hookean membrane as in
the original work, the rotation of the triangles is nearly independent
of the hinge width, while the softening of the force grows as the
hinges narrow. For the kirigami shell, the same shell model on a
curved reference surface shows the peak, drop, and plateau of the
stress, with pop-ups that start at one end and spread along the
shell. Finally, our FEniCSx engine served as a reference for the
MuJoCo export:
the same design run in both codes shows that MuJoCo's sheet stretches
exactly but bends without the Poisson coupling of a Kirchhoff plate,
so that on the alternating pattern it reproduces the buckling and the
shape of the flaps while overestimating the force after buckling by
about 25\%.

\emph{Limitations.} The present framework has, however, several limitations. The notation describes
flat, rectangular sheets with through-cuts; curved cuts are written as
polylines, graded and irregular patterns piece by piece, and sheets
with other outlines not at all. The engine uses a St Venant--Kirchhoff
material, with a neo-Hookean membrane as an option, and displacement
control with step
bisection, so it does not follow snapping or strongly stiffening
responses past the points where Newton's method fails, and the plate
model overestimates the deflection once rotations exceed about
$8^\circ$. It follows the branch selected by the first buckling mode
and does not test the stability of the equilibria it finds, and it does
not model contact, so that the lips of a cut, or parts of the sheet
that fold over one another, can pass through each other. Mesh
convergence was tested for the buckling analysis of the single cut
(Appendix~\ref{app:convergence}), the in-plane response of rotating
squares, and the 4-row shell; the concave pitch cell follows a stiffer
path on a coarse mesh, and the other nonlinear runs were not tested. Several of the multi-cut geometries were traced from schematics,
so our comparisons with Ref.~\cite{dias-sm-48-9087-2017} concern trends
rather than individual specimens. The cylindrical shell is built by a
separate driver rather than from a string. The MuJoCo comparison
covers one design, up to a strain of 0.3\%, where MuJoCo's relaxation
stopped converging. Arc-length continuation,
contact, hyperelastic bending, a compact form for curved cuts,
cylindrical sheets, and sheets of arbitrary outline are natural
extensions.

\emph{Outlook.} More broadly, the aim of KiriSMILES is to make kirigami designs and their
responses easy to share and to compare, in the way that line notations
and open databases have done for molecules and materials. Because every
design has a canonical identity, simulated or measured results can be
stored under it, so that a design computed once need not be computed
again. Because designs are strings, the models developed for molecular
strings can be applied to them, and because the strings are generated
and solved by the same open software, families of designs can be
explored systematically, as we did for the single cut. Building an open
data set of designs and responses, and using it for data-driven and
inverse design, is the subject of future work. The same ingredients
make the platform a candidate environment for agents that learn to
design, including by reinforcement learning: a design is a string
that an agent can edit, the validity check rejects invalid proposals
before any simulation, the simulated response can serve as a reward,
and the store of results avoids recomputing designs already visited. In origami, a recent pipeline
generates flat-foldable crease patterns with a large language model
and geometric solvers, and refines them by reinforcement learning with
a vision-language model as the judge~\cite{zahavy2026corigami}; for
kirigami, the reward would instead be the mechanical response computed
by the engine.
The cost of a nonlinear simulation, from minutes to an hour on a laptop, is the main
obstacle to the many episodes that reinforcement learning usually
needs; surrogate models trained on the stored results are one way
around it. The MuJoCo export is another, for tasks in which a robot
acts on a kirigami sheet: there, the sheet is simulated many times in
parallel, and our FEniCSx engine provides the reference against which
such a sheet is calibrated.

Although the present platform runs on a single computer, the ideas
behind it are meant to travel further. The Protein Data
Bank~\cite{berman-NAR-28-235-2000} and the Materials
Project~\cite{jain-APLMater-1-011002-2013} show what a shared, curated store of structures and properties
can do for a field once its entries have a common format and a common
identity. KiriSMILES offers both for kirigami. We hope that
institutions and consortia will build on it, and on its open source
code, toward a community service in which researchers and their agents
deposit designs, query what is known about them, and run simulations
on shared resources, so that kirigami can benefit from informatics as
chemistry and materials science have.

\begin{acknowledgments}
P.Z.H. thanks Abigail Plummer and Peter Yichen Chen for helpful
discussions.

\emph{Use of AI tools.} The software of this work was developed with
the help of Claude Code, a coding assistant built on the Claude models
of Anthropic (mainly Claude Opus~5.5, with some use of Claude
Fable~5.2), which also assisted in drafting and editing the
manuscript. The
author conceived the work, directed every step, and checked the
results. The code is covered by automated tests; every design in this
paper is converted from its string and back, and compared with the
geometry that was simulated (\Sref{sec:single-cut}); every number,
table, and figure is produced by scripts in the public repository,
which also contains the specifications that reproduce every
simulation; and every reference was checked against the
original publication. The figures are drawn by these plotting scripts,
not by image-generating tools. AI tools are not authors of this work,
and the author takes full responsibility for its content.
\end{acknowledgments}

\appendix
\section{Mesh convergence and penalty parameter}
\label{app:convergence}
We test the convergence of the engine on the single cut of
\Sref{sec:single-cut} ($b=80$~mm, $h=0.127$~mm, $182\times100$~mm
sheet), with the linear buckling analysis of the F\"oppl--von K\'arm\'an
plate. Table~\ref{tab:convergence} lists the threshold and the critical
force as the element size at the cut, $h_\mathrm{cut}$, and far from
it, $h_\mathrm{far}$, are reduced, and as the penalty parameter
$\alpha$ of \Eqref{eq:cip} is increased. Refining from
$h_\mathrm{cut}=0.8$ to $0.18$~mm, which multiplies the number of
unknowns of the deflection by ten, changes the critical force by less
than 1\%; the mesh used in \Sref{sec:single-cut},
$h_\mathrm{cut}=0.35$~mm, is within 0.22\% of the finest. On the same
mesh, doubling $\alpha$ changes the critical force by 0.3\% and
quadrupling it by 0.8\%. As expected of an interior penalty method,
a larger $\alpha$ enforces the continuity of the slope more strongly
and stiffens the plate slightly.

\begin{table}
\caption{Convergence of the single-cut buckling analysis. $N_w$ is the
  number of unknowns of the deflection; the change of $\Fc$ is relative
  to the finest mesh with $\alpha=10$.}
\label{tab:convergence}
\begin{ruledtabular}
\begin{tabular}{rrrrrrr}
$h_\mathrm{cut}$ (mm) & $h_\mathrm{far}$ (mm) & $\alpha$ & $N_w$ & $\Dc$ ($\mu$m) & $\Fc$ (N) & change \\
\hline
0.8  & 6 & 10 & 9404  & 2.928 & 0.3655 & $+0.84\%$ \\
0.5  & 4 & 10 & 21976 & 2.914 & 0.3634 & $+0.28\%$ \\
0.35 & 4 & 10 & 33536 & 2.913 & 0.3632 & $+0.22\%$ \\
0.25 & 3 & 10 & 62484 & 2.908 & 0.3625 & $+0.03\%$ \\
0.18 & 3 & 10 & 97640 & 2.908 & 0.3624 & $0$ \\
0.35 & 4 & 20 & 33536 & 2.921 & 0.3642 & $+0.50\%$ \\
0.35 & 4 & 40 & 33536 & 2.936 & 0.3661 & $+1.02\%$ \\
\end{tabular}
\end{ruledtabular}
\end{table}

\section{Comparison of the plate and shell models}
\label{app:fvk-kl}
The single cut is moderate enough for both models of
\Sref{sec:model-equations}, so we use it to compare them. We solved the
post-buckling problem of \Sref{sec:single-cut} ($b=80$~mm,
$h=0.127$~mm) with the F\"oppl--von K\'arm\'an plate
($h_\mathrm{cut}=0.35$~mm) and with the Kirchhoff--Love shell
($h_\mathrm{cut}=0.5$~mm), up to $\Delta=10$~mm ($\Delta/W=0.1$), and
compare the largest deflection $\dz$ of each (Table~\ref{tab:fvk-kl}).
Both runs start from the same buckling analysis of the plate
(\Sref{sec:model-analyses}), so the comparison concerns the nonlinear
response. The two models give the same deflection to within 1\% up to
$\dz\approx3$~mm, and to within 4\% up to $\dz\approx5.5$~mm, where the
lips of the cut tilt by about $8^\circ$. Beyond that the difference
grows quickly: the shell deflects 7\% less at $\Delta=1$~mm, 27\% less
at 5.4~mm, and 38\% less at 10~mm, where the plate predicts a deflection
of 23~mm against 14~mm for the shell. The difference grows with the
rotations, which the F\"oppl--von K\'arm\'an strain treats only to
leading order and the shell treats exactly. We therefore use the plate
for the single cut only up to moderate deflections, and the shell for
the larger rotations of \Sref{sec:actuators}.

\begin{table}
\caption{Largest deflection of the single cut computed with the
  F\"oppl--von K\'arm\'an (FvK) plate and the Kirchhoff--Love (KL)
  shell ($b=80$~mm, $h=0.127$~mm). The first six rows are from a shell
  run to $\Delta=0.5$~mm and the last four from a run to 10~mm, with the
  same mesh.}
\label{tab:fvk-kl}
\begin{ruledtabular}
\begin{tabular}{rrrr}
$\Delta$ (mm) & $\dz$, FvK (mm) & $\dz$, KL (mm) & difference \\
\hline
0.0117 & 0.674 & 0.674 & $0.0\%$ \\
0.0447 & 1.595 & 1.590 & $-0.3\%$ \\
0.1000 & 2.476 & 2.462 & $-0.6\%$ \\
0.1710 & 3.258 & 3.227 & $-0.9\%$ \\
0.2924 & 4.272 & 4.190 & $-1.9\%$ \\
0.5000 & 5.557 & 5.375 & $-3.3\%$ \\
1.020  & 7.77  & 7.23  & $-6.9\%$ \\
1.902  & 10.44 & 9.24  & $-11.5\%$ \\
5.366  & 17.08 & 12.46 & $-27.0\%$ \\
10.00  & 22.93 & 14.28 & $-37.7\%$ \\
\end{tabular}
\end{ruledtabular}
\end{table}

\section{Further analysis of the single cut}
\label{app:single-cut}
This appendix collects the analysis of the single cut summarized in
\Sref{sec:single-cut-results}: the role of the thickness, the dependence
of the critical force on the sheet length, the weakly nonlinear
analysis that gives the post-buckling prefactor at the threshold, and
the growth of the amplitude further above it.

\emph{What the thickness can and cannot test.} In the
F\"oppl--von K\'arm\'an model, the thickness enters only as a scale.
Rescaling the in-plane displacements by $h^2$ and the deflection by
$h$ makes the stretching energy, which scales as $Eh$, and the bending
energy, which scales as $Eh^3$, both proportional to $Eh^5$, so that
the whole problem becomes independent of $h$. The threshold therefore
scales exactly as $h^2$, and the post-buckled shape is exactly
self-similar: our runs at $h=0.127$, $0.15$ and $0.21$~mm give the same
$\dz/h$ at the same $\Delta/h^2$ to within 0.4\%, the accuracy of
interpolating between load steps. Any collapse over thickness in this
model is thus built in. Together with dimensional analysis, the scaling
also fixes the role of the overall size: the threshold must take the
form $\Dc=(h^2/W)\,G(b/W,L/W)$, and we verified that a sheet scaled down
from $W=100$ to $60$~mm gives the same $G$ to within 0.3\%. The
thickness independence claimed in Ref.~\cite{dias-sm-48-9087-2017} is
a statement about real sheets, which can only be tested against
experiments and atomistic simulations, as that work did. The
simulations can, however, test the shape function $G$, that is, the dependence
on the two aspect ratios $b/W$ and $L/W$, which the scaling argument
also predicts.

\emph{Cut length.} On the $182\times100$~mm sheet, the threshold
normalized by $h^2/b$ varies by a factor of 2.4 over the sweep, from 35
at $b/W=0.3$ to 14 at $0.8$, while the threshold normalized by
$Wh^2/b^2$, the combination of Eqs.~\eqref{eq:sc-lateral} and
\eqref{eq:sc-amplitude} given in \Eqref{eq:sc-threshold}, stays
between 10.3 and 11.6. As the next paragraph shows, however, this
agreement holds only near this aspect ratio of the sheet.

\begin{figure*}
\centering
\includegraphics{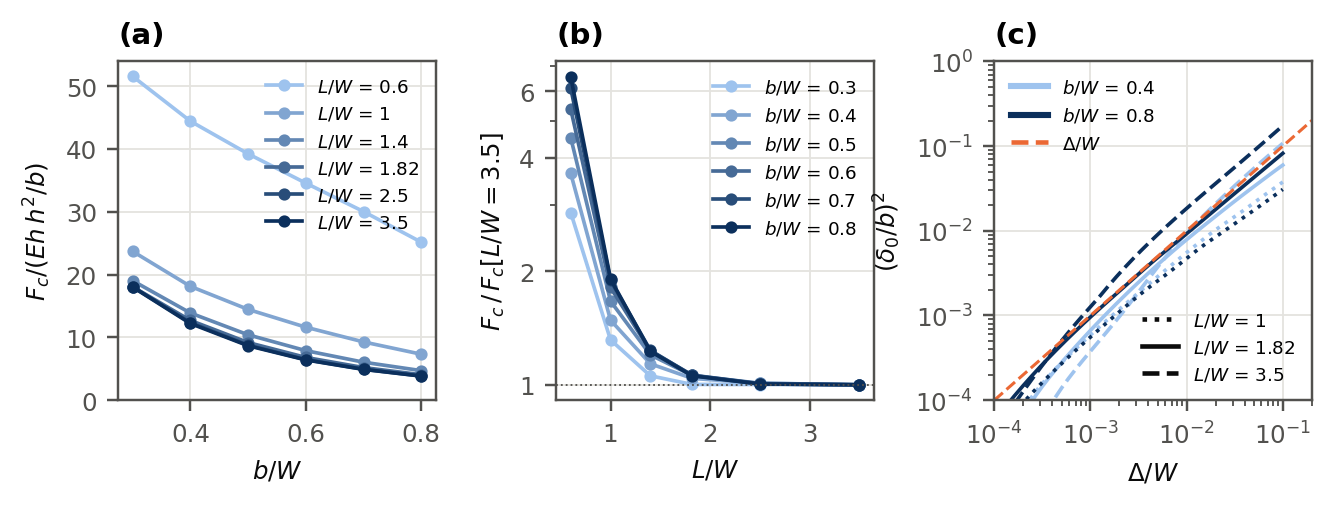}
\caption{Dependence of the single cut on the sheet proportions, for
  $W=100$~mm and $h=0.127$~mm. (a)~Critical force, normalized as in
  \Fref{fig:single-cut}(c), against $b/W$ for six sheet lengths.
  (b)~The same, divided by its value at $L/W=3.5$, against $L/W$: the
  critical force becomes independent of the sheet length for
  $L/W\gtrsim2$. (c)~Post-buckling amplitude for two cut lengths
  (colors) and three sheet lengths (line styles), with the scaling
  $(\dz/b)^2=\Delta/W$ (dashed); the amplitude grows with the sheet
  length.}
\label{fig:single-cut-shape}
\end{figure*}

\emph{Sheet length.} The scaling argument assumes that the sheet length
does not matter once $L/W\gtrsim1$, since by Saint-Venant's principle
the stress away from the cut approaches its average within a distance
of order $W$~\cite{dias-sm-48-9087-2017}. We tested this by varying $L/W$
from 0.6 to 3.5 for $b/W=0.3$ to $0.8$ (\Fref{fig:single-cut-shape}).
The critical force confirms the assumption
[\Fref{fig:single-cut-shape}(a,b)]. On short sheets, $L/W\le1$, the
clamped ends are within reach of the cut: at $L/W=0.6$ they raise the
critical force by a factor of 3 to 6.5, and the first two buckling modes
become nearly degenerate, with thresholds 1 to 9\% apart, against 43 to
62\% at $L/W=1.82$. From $L/W=1.82$ on, the critical force changes by at
most 6\%, and by at most 1\% between $L/W=2.5$ and $3.5$. The buckling threshold in displacement does not saturate in
the same way: on a longer sheet, more of the applied displacement goes
into stretching the uncut material, so that $\Dc$ keeps growing with
$L$, nearly in proportion for the shortest cuts. The force, and not the
displacement, is therefore the natural measure of the threshold, as in
the normalization of Ref.~\cite{dias-sm-48-9087-2017}, and the
near-constancy of $\Dc b^2/(Wh^2)$ on the $182\times100$~mm sheet should
be regarded as specific to that aspect ratio: at $L/W=3.5$ the same
quantity varies from 15.7 to 19.5.

\emph{Amplitude at the onset of buckling.} Just above the threshold,
the amplitude follows from a weakly nonlinear expansion about the flat
state, in the manner of Koiter's theory of initial post-buckling. Let
$\hat{\mbf{u}}$ and $\hat{\mbf{N}}$ be the in-plane displacement and
stress of the flat sheet for a unit applied displacement, and
$\phi_1$ the first buckling mode, normalized so that its largest value
is one (\Sref{sec:model-analyses}). We write the deflection as
$w=A\,\phi_1$, so that $A=\dz$ to leading order, and the in-plane
displacement as $\mbf{u}=\Delta\,\hat{\mbf{u}}+A^2\mbf{u}_2$. The
membrane strain of \Eqref{eq:fvk-strain} is then
$\Delta\,\hat{\bm{\varepsilon}}+A^2\mbf{e}_2$, with
\begin{equation}
  \mbf{e}_2=\tfrac12\left(\nabla\mbf{u}_2+\nabla\mbf{u}_2^{T}\right)
    +\tfrac12\nabla\phi_1\otimes\nabla\phi_1 ,
\end{equation}
and, up to a term that does not depend on $A$, the energy
\Eqref{eq:fvk-energy} becomes
\begin{equation}
  \Pi=\frac12A^2K_b\left(1-\frac{\Delta}{\Dc}\right)+\frac12A^4a_4 ,
  \label{eq:koiter-energy}
\end{equation}
with
\begin{equation}
  a_4=\min_{\mbf{u}_2}\int\mbf{N}(\mbf{e}_2):\mbf{e}_2\,dA .
  \label{eq:koiter-a4}
\end{equation}
Here $K_b$ is the bending form of \Eqref{eq:cip} evaluated on the mode,
twice its bending energy, and we used the eigenvalue problem
\Eqref{eq:buckling}, which gives
$\int\hat{\mbf{N}}:(\nabla\phi_1\otimes\nabla\phi_1)\,dA=-K_b/\Dc$. The
term linear in $\mbf{u}_2$ vanishes because $\hat{\mbf{N}}$ is in
equilibrium and $\mbf{u}_2$ vanishes at the clamped ends. The
coefficient $a_4$ is the membrane energy that remains after the
in-plane displacement $\mbf{u}_2$ has relaxed the strain
$\frac12\nabla\phi_1\otimes\nabla\phi_1$ produced by the slopes of the
mode; finding $\mbf{u}_2$ is a linear plane-stress problem, solved with
the same forms as the in-plane step. Minimizing
\Eqref{eq:koiter-energy} over $A$ gives \Eqref{eq:sc-koiter} with
\begin{equation}
  c=\frac{K_b}{2\,a_4\,h^2} .
  \label{eq:koiter-c}
\end{equation}
Since $K_b$ scales as $h^3$ and $a_4$ as $h$, the coefficient $c$ does
not depend on the thickness, in line with the self-similarity above; by
dimensional analysis it depends only on $b/W$, $L/W$ and $\nu$. The
symmetry of the plate under $w\to-w$ rules out a cubic term in
\Eqref{eq:koiter-energy}, so the buckling is a supercritical
pitchfork. For an Euler column with pinned ends the same calculation
gives $c=1/3$.

We computed $c$ for $b/W=0.3$ to 0.95 and $L/W=1$ to 5. As a check of
the calculation, $K_b$ evaluated from the bending form and from the
geometric stiffness agree to five digits. For $L/W=1.82$, the
proportions used in Ref.~\cite{dias-sm-48-9087-2017}, $c$ lies between 7.2 and 8.1 for
$b/W\le0.8$ and rises to 9.5 at $b/W=0.95$, and it changes little with
the sheet length: for $b/W=0.4$ it is 6.9, 7.4, 7.6, 7.8 and 7.9 at
$L/W=1$, 1.82, 2.5, 3.5 and 5. The prefactor at the threshold,
$\beta_1^{(0)}=c\,h^2W/(b^2\Dc)$, is 0.70 for $b/W=0.3$ to 0.8 at
$L/W=1.82$ (between 0.697 and 0.713), and falls to 0.64 at $b/W=0.9$
and 0.57 at 0.95. Its dependence on the sheet
length comes mostly from the threshold $\Dc$, which grows with $L$
because more of the applied displacement is taken up by the uncut
sheet: for $b/W=0.4$, $\beta_1^{(0)}=0.70$, 0.56, 0.42 and 0.31 at
$L/W=1.82$, 2.5, 3.5 and 5. At $L/W=3.5$ it rises from 0.40 at
$b/W=0.3$ to 0.57 at 0.85, so the independence of the cut length found
at $L/W=1.82$ belongs to that aspect ratio.

The nonlinear runs approach these values at the threshold
[\Fref{fig:single-cut}(d,e)]. We ran eight cut lengths, $b/W=0.4$ to
0.95, with $h=0.127$~mm on the $182\times100$~mm sheet, for $b/W=0.4$, 0.6, 0.8 and 0.9 also
$h=0.15$ and 0.21~mm, and four cut lengths on a sheet with $L/W=3.5$.
At $\Delta=1.3\,\Dc$, the ratio $\dz^2/[h^2(\Delta/\Dc-1)]$ of the
nonlinear runs exceeds $c$ by 0 to 4.3\%, and at $2\,\Dc$ it differs
from $c$ by at most 13\%; the three thicknesses give the same ratio to three digits. Since
the nonlinear solve and the expansion share only the buckling mode,
this agreement is also an independent check of the post-buckling
solver.

\emph{Above the onset.} Further above the threshold the ratio
$\dz^2/[h^2(\Delta/\Dc-1)]$ grows, and the growth depends on the
proportions of the sheet. On the $182\times100$~mm sheet it stays within 19\% of $c$ up to
$\Delta=100\,\Dc$ for $b/W\le0.6$, but reaches $1.4\,c$ for $b/W=0.8$
and $2.4\,c$ for $b/W=0.95$; on the sheet with $L/W=3.5$ it reaches 2.5
to $3.7\,c$ for the four cut lengths. A comparison at a given stretch
mixes this growth with the dependence of the threshold on the cut
length. At $\Delta/W=10^{-3}$, where the lips of the cut tilt by about
$5^\circ$ at most and the plate model is accurate
(Appendix~\ref{app:fvk-kl}), the stretch is 9, 15, 22, 29, 34, 36, 36
and 34 times the threshold for $b/W=0.4$ to 0.95 at $L/W=1.82$, and the
prefactor $\beta_1=(\dz/b)^2/[(\Delta-\Dc)/W]$ is 0.75, 0.80, 0.83,
0.88, 0.99, 1.07, 1.14 and 1.13. At
$L/W=3.5$ it is 0.46, 1.06, 1.32 and 1.50 for $b/W=0.4$, 0.7, 0.8 and
0.9. The apparent increase of the prefactor with the cut length at a
given stretch thus has two sources: long cuts are further above their
threshold, and their amplitude grows faster above it.

The growth is accompanied by a lengthening of the buckled region along
the pull. We measure its extent as the full width at half maximum of
the deflection along the center line of the sheet. For $b/W=0.8$ at
$L/W=1.82$, the extent is $0.56\,b$ in the buckling mode, $0.90\,b$ at
$\Delta=13\,\Dc$ and $1.15\,b$, half of the sheet length, at
$230\,\Dc$, after which it no longer changes. On the sheet with
$L/W=3.5$ it grows from $0.59\,b$ to $1.3\,b$ at $12\,\Dc$ and
$2.1\,b$, again half of the sheet length, at $190\,\Dc$. For
$b/W=0.4$ the extent saturates at about a quarter of the sheet length
for $L/W=1$, 1.82 and 3.5. The buckled region is thus confined to the
neighborhood of the cut only near the threshold; further above it the
clamped ends limit its extent, and the amplitude depends on the sheet
length. A longer bump is closer to a singly curved surface, which
stretches the sheet less for the same amplitude, consistent with the
faster growth; we have not derived the growth from this picture, and a
theory of the amplitude far above the threshold remains open.

\emph{Comparison with the scaling argument.} In the derivation of
\Sref{sec:single-cut-theory}, the cut length and the sheet width enter
only through $\Delta_\perp\sim b\Delta/W$ and $\Delta_\perp^{\rm c}\sim
h^2/b$, so that the argument predicts $(\dz/b)^2$ to be linear in the
stretch, with a prefactor that depends neither on $b/W$ nor, by
approximation~(ii), on $L/W$. At the threshold and at the aspect ratio
$L/W=1.82$ used in Ref.~\cite{dias-sm-48-9087-2017}, our simulations
confirm that the prefactor does not depend on the cut length, and give
its value, $\beta_1^{(0)}=0.70$. Its in-plane step
also holds: measured along the lips of the cut before buckling, the mean
compressive strain is between 0.52 and $0.54\,\Delta/W$ for all cut
lengths from $b/W=0.3$ to 0.95, so \Eqref{eq:sc-lateral} holds with a
constant prefactor. The one-dimensional edge model of
\Eqref{eq:sc-beam} gives the right form but not the value: evaluated
with the computed compression along the lips and the computed buckling
mode, its prefactor is 2.1 to 3.7 times smaller than $\beta_1^{(0)}$. In the edge
model the membrane cost of the buckle is the stretching of the edge
itself, whereas in the sheet it is the energy $a_4$ of the strain that
the in-plane displacement cannot relax. The argument does not, however,
contain the dependence on the sheet length and the growth above the
threshold described above. On logarithmic axes these appear only as
small offsets between the curves: on axes spanning three decades, as in
Fig.~2(d) of Ref.~\cite{dias-sm-48-9087-2017}, where the finite element
curves for different cut lengths are visibly offset from one another, a
factor of 1.5 in the prefactor shifts a curve by only 0.18 decades,
which is easily read as scatter about the predicted line.

\emph{Large deflections.} At larger stretch the plate model is no
longer reliable. Repeating the
run for $b=80$~mm and $h=0.127$~mm with the Kirchhoff--Love shell up to
$\Delta/W=0.1$ (Appendix~\ref{app:fvk-kl}) shows that the plate
overestimates the deflection once the lips of the cut tilt by more than
about $8^\circ$, at $\dz\approx5$~mm: the shell deflects 7\% less at
$\Delta/W=10^{-2}$ and 38\% less at $\Delta/W=0.1$. In the shell, $(\dz/b)^2/(\Delta/W)$ falls
from its maximum of 0.95 to 0.80 at $\Delta/W=10^{-2}$ and to 0.32 at
$\Delta/W=0.1$, so that \Eqref{eq:sc-fit} describes the amplitude only
for moderate deflections. Because of the self-similarity above, the collapse over thickness
is built into the plate model; the dependence on the proportions of the
sheet and on the distance from the threshold is the independent
result.

\emph{Sheet length and the post-buckled shape.} Unlike the critical
force, the post-buckling amplitude keeps depending on the sheet length
over the range we tested [\Fref{fig:single-cut-shape}(c)]. For
$h=0.127$~mm and $\Delta/W=10^{-2}$, the prefactor $(\dz/b)^2/(\Delta/W)$
is 0.55, 0.79 and 0.95 for $b/W=0.4$, and 0.48, 0.92 and 1.84 for
$b/W=0.8$, at $L/W=1$, 1.82 and 3.5. These are plate results, which at
this stretch overestimate $\dz^2$ by about 14\% for $b/W=0.8$ on the
$182\times100$~mm sheet, and by more where the deflection is larger;
the changes with $L/W$, by factors of two to four, are much larger than
this error, but the individual values are approximate. In all six runs the largest
deflection is at the middle of the cut, and none of $\Delta/W$,
$\Delta/L$ or the force collapses the three lengths. The reason can
be seen in the shape of the bump. At this stretch its extent along the
pull, measured at half its height, is about half of the sheet length
for $b/W=0.8$ and a quarter for $b/W=0.4$, at every length: the buckled
region has spread toward the clamped ends rather than staying within a
distance of order $W$ of the cut, as the in-plane stress does. The scaling \Eqref{eq:sc-scaling}
describes the growth of the amplitude with $\Delta$ on a sheet of given
proportions, but in our simulations its prefactor depends on $L/W$.
Whether this holds in experiments, where the clamps and the sheet are
not ideal, is an open question.

\section{Strings of the literature corpus}
\label{app:corpus}
The full KiriSMILES strings of the twenty designs of the literature
corpus (\Sref{sec:corpus}) are listed below, with their sheet size
$L\times W$ and length. Each string regenerates the pattern drawn in
\Fref{fig:corpus}; the list is generated from the corpus file of the
software repository.

\begin{enumerate}
\item \emph{single slit}~\cite{dias-sm-48-9087-2017}; $182\times100$~mm, 7 characters.\\
\kstr{V80@0,0}
\item \emph{two parallel slits}~\cite{dias-sm-48-9087-2017}; $182\times100$~mm, 13 characters.\\
\kstr{(V40@5,0){mx}}
\item \emph{lift cell with relief cuts}~\cite{dias-sm-48-9087-2017}; $100\times40$~mm, 387 characters.\\
\kstr{X(-31.56,-1.12;-31.56,1.13;-1.48,11.01;-1.48,9.01;-29.98,1.13;-29.98,-1.12;-1.48,-8.99;-1.48,-10.99);X(31.6,-1.12;31.6,1.13;2.05,11.01;2.05,9.01;30.02,1.13;30.02,-1.12;2.05,-8.99;2.05,-10.99);C(31.6,4.51;1.6,15.51);C(31.6,9;4.6,18);C(31.6,-4.49;1.6,-15.49);C(31.6,-8.99;4.6,-17.99);C(-4.56,-17.99;-31.56,-8.99);C(-1.56,-15.49;-31.56,-4.49);C(-1.56,15.51;-31.56,4.51);C(-31.56,9;-4.56,18)}
\item \emph{pitch actuator cell}~\cite{dias-sm-48-9087-2017}; $180\times60$~mm, 51 characters.\\
\kstr{(C(2,16;47.5,16;47.5,-16;2,-16)){mx};(K18.75@0){my}}
\item \emph{pitch actuator chain}~\cite{dias-sm-48-9087-2017}; $415\times60$~mm, 78 characters.\\
\kstr{P125x200S0O0[(C(0,-30;0,-11.25)){my};(C(2,16;47.5,16;47.5,-16;2,-16)){mx}]N3E0}
\item \emph{roll actuator cell}~\cite{dias-sm-48-9087-2017}; $150\times60$~mm, 106 characters.\\
\kstr{((K23.25@49){my};(K7.5@34.4){my};C(41.6,0;5,0);C(41.6,b+2.9;41.6,t-3.5);X(1.25,-2.9;5.5,0;1.25,2.9)){mx}k1}
\item \emph{yaw actuator cell}~\cite{dias-sm-48-9087-2017}; $150\times60$~mm, 92 characters.\\
\kstr{(+B(-24,t-2;-24,2;-16,14;-2,4)w3;K30@-31.5t){i};+E(14,8,20);X(-30,b+4;30,b+4;30,t-4;-30,t-4)}
\item \emph{parallel slits (staggered)}~\cite{shyu-NatMat-14-785-2015, blees2015graphene, isobe2016initial, lamoureux2015solar, yang2018multistable, dias-sm-48-9087-2017}; $120\times60$~mm, 25 characters.\\
\kstr{P5x40S1/2O0[V36@0,0]N20E4}
\item \emph{rotating squares (orthogonal slits)}~\cite{rafsanjani2017buckling, cho2014fractal, liu2021wallpaper}; $72\times64$~mm, 34 characters.\\
\kstr{P8x16S1/2O0[H12@0,0;V12@0,1/2]N9E4}
\item \emph{triangular cuts, kirigami skin}~\cite{rafsanjani-SR-3-7555-2018}; $164\times74$~mm, 61 characters.\\
\kstr{P2.25x7.794S1/2O0[C(0.351,0.608;2.25,3.897;0.351,7.186)]N64E1}
\item \emph{triangular cuts, kirigami shell (unrolled)}~\cite{rafsanjani2019popups}; $260\times166.28$~mm, 55 characters.\\
\kstr{P6x20.785S1/2O0[C(-5.625,-9.743;0,0;-5.625,9.743)]N41E2}
\item \emph{circular-arc cuts, kirigami skin (polyline approximation)}~\cite{rafsanjani-SR-3-7555-2018}; $164\times74$~mm, 132 characters.\\
\kstr{P2.25x7.794S1/2O0[C(0.351,0.608;1.138,1.212;1.741,1.998;2.121,2.914;2.25,3.897;2.121,4.88;1.741,5.796;1.138,6.583;0.351,7.186)]N64E1}
\item \emph{grid of rectangular cuts (ML design)}~\cite{hanakata-PRL-121-255304-2018, hanakata-PRR-2-042006-2020}; $120\times60$~mm, 54 characters.\\
\kstr{V20@-48,-16k2;V20@0,16k2;V20@48,-16k2;(V20@24,0k2){mx}}
\item \emph{hierarchical rotating squares, level 2 (alpha-alpha)}~\cite{cho2014fractal}; $112\times96$~mm, 93 characters.\\
\kstr{P32x32S0O0[(V28@0,0;(H14@9,0){mx};(V12@8,8){mx}{my};(H12@0,8){my};(H6@13,8){mx}{my})k0.5]N3E2}
\item \emph{rotating triangles (kagome, open state)}~\cite{grima2006rotating, liu2021wallpaper}; $120\times60$~mm, 86 characters.\\
\kstr{P8.66x10S1/2O2.5[X(3.724,2.15;0,4.3;-3.724,2.15;-3.724,-2.15;0,-4.3;3.724,-2.15)]N11E1}
\item \emph{multistable star pattern (3 x 3 cells)}~\cite{yang2023transformable}; $50\times42$~mm, 342 characters.\\
\kstr{((C(-0.63,6.33;-1.63,1.63;-6.33,0.63);C(-0.63,20.33;-1.63,15.63;-6.33,14.63);C(-0.63,7.67;-1.63,12.37;-6.33,13.37)){mx}{my}{t14x3};(D13.52@7,7;A13.52@7,7){mx}{my};(C(2.22,16.22;7,21;11.78,16.22);C(16.22,2.22;21,7;16.22,11.78);C(16.22,16.22;21,21)){mx}{my};(H11.96@0,7){my}{t14x3};(V11.96@7,0;V11.96@21,0;V11.96@7,14;V11.96@21,14){mx}{my})k0.2}
\item \emph{graded rotating squares (one instance)}~\cite{choi2019programming, dang2021theorem}; $120\times60$~mm, 674 characters.\\
\kstr{V14@-32,-22;V14@-32,-6;V14@-32,10;K11.67@-32t;H13.5@-24,-22;H13.5@-24,-6;H13.5@-24,10;H13.5@-24,26;K6.75@-24;V13.5@-24,-14;V13.5@-24,2;V13.5@-24,18;H13@-16,-14;H13@-16,2;H13@-16,18;V13@-16,-22;V13@-16,-6;V13@-16,10;K10.83@-16t;H12.5@-8,-22;H12.5@-8,-6;H12.5@-8,10;H12.5@-8,26;K6.25@-8;V12.5@-8,-14;V12.5@-8,2;V12.5@-8,18;H12@0,-14;H12@0,2;H12@0,18;V12@0,-22;V12@0,-6;V12@0,10;K10@0t;H11.5@8,-22;H11.5@8,-6;H11.5@8,10;H11.5@8,26;K5.75@8;V11.5@8,-14;V11.5@8,2;V11.5@8,18;H11@16,-14;H11@16,2;H11@16,18;V11@16,-22;V11@16,-6;V11@16,10;K9.17@16t;H10.5@24,-22;H10.5@24,-6;H10.5@24,10;H10.5@24,26;K5.25@24;V10.5@24,-14;V10.5@24,2;V10.5@24,18;V10@32,-22;V10@32,-6;V10@32,10;K8.33@32t}
\item \emph{random link pattern (one realization)}~\cite{chen2020topology}; $120\times60$~mm, 602 characters.\\
\kstr{(V14@-32,-21;V14@-32,-7;V12@-32,10;K10@-32t;H14@-25,-22;H14@-23,-6;H14@-23,10;H12@-24,26;K8@-24;V14@-24,-13;V14@-24,1;V12@-24,18;H14@-17,-14;H12@-16,2;H12@-16,18;V12@-16,-22;V12@-16,-6;V12@-16,10;K10@-16t;H14@-7,-22;H12@-8,-6;H14@-7,10;H14@-9,26;K6@-8;V16@-8,-14;V14@-8,1;V14@-8,17;H12@0,-14;H16@0,2;H12@0,18;V12@0,-22;V14@0,-7;V12@0,10;K12@0t;H12@8,-22;H12@8,-6;H14@7,10;H12@8,26;K6@8;V14@8,-13;V14@8,1;V12@8,18;H14@17,-14;H14@15,2;H14@15,18;V14@16,-21;V12@16,-6;V12@16,10;K12@16t;H14@25,-22;H16@24,-6;H16@24,10;H12@24,26;K6@24;V14@24,-13;V12@24,2;V12@24,18;V12@32,-22;V12@32,-6;V12@32,10;K10@32t)k0.5}
\item \emph{cross-cut square (3D pyramid precursor)}~\cite{zhang2015rogers}; $40\times40$~mm, 26 characters.\\
\kstr{H33.5@0,0;K16.5@0;K16.5@0t}
\item \emph{second-order cross cuts (3D precursor)}~\cite{zhang2015rogers}; $40\times40$~mm, 90 characters.\\
\kstr{(H33.3@0,0;K16.4@0;K16.4@0t;(H16.2@10,10){mx}{my};(V16.1@10,0){mx};(K8@10;K8@10t){mx})k0.6}
\end{enumerate}

\section{Full grammar}
\label{app:grammar}
The grammar of KiriSMILES is given below in extended Backus--Naur
form. Braces denote repetition (zero or more times), brackets an
optional part, and the vertical bar alternatives. Spaces are ignored,
and a string that starts with \texttt{P} is read as a lattice.
{\footnotesize
\begin{verbatim}
string    = lattice | freeform

freeform  = item { ";" item }
item      = group | slit | cut | crack | hole | solid
          | ellipse | strip
group     = "(" freeform ")" { op } [ kerf ]
op        = "{mx}" | "{my}" | "{i}"
          | "{t" number "x" integer "}"
slit      = dir number "@" number "," y [ kerf ]
dir       = "H" | "V" | "D" | "A" | "R" integer ":"
cut       = "C" points [ kerf ]
crack     = "K" number "@" number [ "b" | "t" ] [ kerf ]
hole      = "X" points
solid     = "+" points
ellipse   = "+E(" number "," number "," number ")"
            [ "@" number "," y ]
strip     = "+B" points "w" number     (four points)
points    = "(" number "," y { ";" number "," y } ")"
y         = number
          | ( "b" | "t" ) [ ( "+" | "-" ) number ]
kerf      = "k" number

lattice   = "P" number "x" number "S" fraction "O" number
            "[" motifitem { ";" motifitem } "]"
            "N" integer "E" number
motifitem = dir number "@" fraction "," fraction
          | item          (no cracks, no b/t)
fraction  = integer [ "/" integer ]
number    = [ "+" | "-" ] digits [ "." digits ]
\end{verbatim}
}
\noindent In a motif, a slit is placed in fractions of the cell and
any other item in mm from the lattice point. Numbers in the lattice
header are unsigned, lengths, kerfs and cell sizes must be positive, and
lattice fractions take denominators up to 24.

\section{Import and export of designs and meshes}
\label{app:io}
\emph{Cut files.} Every string can be exported as an SVG or DXF file
for a laser cutter, or as an STL model for 3D printing, and an SVG or
DXF file can be imported as a string. The importer reads lines,
polylines, rectangles, circles, ellipses, arcs and B\'ezier curves, in
the usual units and with the transformations of SVG, and joins
segments that meet end to end into polylines. The outline of the sheet
is the closed rectangle around the drawing, or the sheet size is given.
Open curves become cuts and closed curves holes; a closed curve that
lies wholly inside a hole is an island and becomes a solid, while
curves that merely overlap, such as crossing slots, remain holes.
Curves are replaced by polylines within a chosen tolerance, 0.01~mm by
default, coordinates are written to 0.001~mm, and the importer reports
how far the geometry of the resulting string lies from the file. Every
design of this paper without solids, exported to SVG or DXF and
imported back, returns the same pieces to within $5\times10^{-4}$~mm.
A cut file, which by itself hides the structure of a pattern
(\Sref{sec:notation-principles}), thus receives the identity of a
string. The importer writes the pieces as a free-form string;
recognizing that they repeat on a lattice, and writing the compact
lattice form, is left for future work.

\emph{Meshes.} The mesh can be exported exactly as the engine uses it,
in the formats of gmsh, Abaqus, Nastran, VTK, and XDMF, as linear
triangles in millimeters. The nodes along every cut are already
duplicated, so that the two lips of a cut are free edges in any code
that reads the file; for the pitch cell, the free boundary of the
exported mesh is 1047~mm long, the outline of the sheet plus both lips
of every cut. The gmsh file also keeps the cut lines as a group. The
same design can then be simulated with other codes, commercial ones
included, and the results compared on the same discretization, which
addresses the difficulty of comparing studies raised in
\Sref{sec:model-why}.

\section{MuJoCo model and its comparison with FEniCSx}
\label{app:mujoco}
\emph{Export.} The exporter writes the design's mesh as an MJCF file,
MuJoCo's model format. Each node is a body with three slide joints and
no rotation, and the triangles form a flex with \texttt{dim="2"} and
\texttt{elastic2d="both"}, which gives it both a membrane and a
bending energy; contact is switched off, as in our FEniCSx engine. Because the
nodes carry no rotation, the clamp is made by a strip of ghost nodes
one element outside each end, joined to the sheet by triangles and
moving with the end, which holds the slope there at zero. The nodes of
the end $x=0$ and its ghosts are fixed, and those of the end $x=L$ and
its ghosts belong to a grip body that slides along $x$; the force on
the pulled end is the reaction on this joint. The flex takes the
physical $E$, $\nu$ and $h$ directly. All MuJoCo results in this paper
were computed with MuJoCo~4.0.1.

\emph{Dynamic relaxation.} At each load value of the FEniCSx run, the
grip is moved and the free nodes are integrated explicitly, with a
time step of $10^{-4}$~s, until the net force on them falls below
$10^{-3}$ of the force on the grip. Two devices make this affordable.
In selective mass scaling, each node is given just enough inertia in
each direction, from the diagonal of MuJoCo's stiffness matrix, for the
time step to be stable; the masses do not affect the equilibrium, and
they are refreshed as the sheet stiffens. In kinetic damping, all
velocities are set to zero whenever the kinetic energy passes a
maximum. Past the linear buckling load, a sheet that is still flat is
started on the buckled branch with the predictor of the FEniCSx engine,
$w=\tfrac12\sqrt{\ell(\Delta-\Dc)}\,\phi_1$
(\Sref{sec:model-analyses}), and the relaxation then finds MuJoCo's own
equilibrium. For the alternating pattern of \Sref{sec:mujoco}, the
converged steps took 15\,000 to 27\,000 iterations.

\emph{An uncut sheet.} To separate the formulation of MuJoCo's flex
from the effects of the cuts, we compared the two codes on an uncut
$120\times60$~mm PET sheet ($E=3.5$~GPa, $h=0.127$~mm) clamped at both
ends, on the same mesh. Our FEniCSx engine computed three fields: the
plane-stress displacement under stretching, the first buckling mode
under compression, and the twist of the sheet by a rotation of one
clamped end. Each field was imposed on MuJoCo~4.0.1 and its energy
compared with the FEniCSx energy. At small amplitude both energies are
quadratic, so their ratio is the ratio of the two codes' stiffnesses
for that deformation (Table~\ref{tab:mujoco}); for the buckling mode
it is the ratio of the bending energies, and hence of the buckling
loads, since the membrane prestress is the same in both codes. Because
the fields are imposed rather than relaxed in MuJoCo, the ratios are
upper bounds. Stretching agrees exactly. The buckling load agrees to
2\% for $\nu=0$ but is 22\% higher for $\nu=0.38$, and the torsional
stiffness is 1.3 to 2 times too high. MuJoCo's bending energy, a fixed
discrete operator of the mean curvature, has no counterpart of the
Poisson coupling of a Kirchhoff plate. Neither the anticlastic bending
of a strip with free edges nor its twisting is therefore reproduced,
and no choice of the inputs corrects this. Neither code changes the thickness as the sheet
stretches; both are thin-plate models with a fixed $h$.

\begin{table}
\caption{MuJoCo~4.0.1 against our FEniCSx engine on an uncut
$120\times60$~mm PET sheet ($E=3.5$~GPa, $h=0.127$~mm), clamped at both
ends: ratio of the stiffnesses for three deformations, from the energy
of the FEniCSx field in each code on the same mesh.}
\label{tab:mujoco}
\begin{ruledtabular}
\begin{tabular}{lcc}
 & $\nu=0$ & $\nu=0.38$ \\
\hline
Stretching (in-plane stiffness) & 1.000 & 1.000 \\
Bending (compressive buckling load) & 0.98 & 1.22 \\
Twisting (torsional stiffness) & 1.28 & 1.97 \\
\end{tabular}
\end{ruledtabular}
\end{table}

\emph{Linear stiffness of the kirigami sheet.} For the alternating
pattern of \Sref{sec:mujoco}, we solved the linear plane-stress
problem of the clamped sheet with linear triangles, independently of
both codes, to separate the discretization from the rest. The force
per unit pull is 0.523~N/mm in the FEniCSx engine (quadratic elements, 19\,310
vertices, elements of 0.6~mm at the cuts and 3~mm away from them),
0.550~N/mm with linear triangles on the same mesh, 0.565~N/mm with
linear triangles on the MuJoCo mesh (11\,074 nodes, 1 and 2~mm), and
0.581~N/mm in MuJoCo at the first load step. Of the 11\% difference
between MuJoCo and FEniCSx, 5\% is due to the order of the
elements, 3\% to the coarser mesh, and the remaining 3\% to the ghost
clamp and the tolerance of the relaxation.

\section{Software and data availability}
\label{app:software}
The software is open source and available at
\url{https://github.com/phanakata/kirismiles}; the version described
in this paper is the release tagged \texttt{v0.2.0}. The repository contains
the parser, the validity check and the geometry key of the notation;
the simulation engine; the command-line and Python interfaces, the
web application and the server of \Sref{sec:model-server}; the corpus
of \Sref{sec:corpus} as a data file; the MuJoCo exporter and the
scripts of \Sref{sec:mujoco}; and the scripts that produce the runs
and figures of this paper. The engine runs in the official
DOLFINx~0.9 container, and the MuJoCo comparison used MuJoCo~4.0.1.

\bibliography{kirismiles}

\end{document}